\documentclass[11pt]{article}

\usepackage[margin=1in]{geometry}
\usepackage{microtype}
\usepackage{xcolor}

\usepackage{enumitem}
\usepackage{graphicx}
\usepackage{fancybox}
\usepackage{comment}
\usepackage{xcolor}
\usepackage{nameref}
\usepackage{bbm}
\usepackage{lmodern, tikz}
\usetikzlibrary{arrows.meta,calc,positioning}

\definecolor{ForestGreen}{rgb}{0.1333,0.5451,0.1333}
\definecolor{DarkRed}{rgb}{0.8,0,0}
\definecolor{Red}{rgb}{1,0,0}
\definecolor{ink}{HTML}{233647}
\definecolor{terminalblue}{HTML}{23628C}
\definecolor{exposeorange}{HTML}{CF5C22}
\definecolor{weakgray}{HTML}{CAD1D8}
\usepackage[linktocpage=true,
colorlinks,
linkcolor=ForestGreen,citecolor=ForestGreen,
bookmarks,bookmarksopen,bookmarksnumbered]
{hyperref}

\usepackage{amsmath}
\usepackage{amssymb}
\usepackage{amsthm}
\usepackage{mathtools}
\usepackage{bm}

\usepackage{algorithm}
\usepackage[noend]{algpseudocode}

\usepackage{subfig}

\usepackage{thm-restate}

\usepackage{float}
\usepackage{cleveref}

\def\setof#1{\left\{#1  \right\}}

\newcommand{\nnz}{\operatorname{nnz}}

\renewcommand{\Pr}{\operatorname{Pr}}

\newcommand{\Reff}{\textnormal{R}^{\textnormal{eff}}}
\newcommand{\hatReff}{\hat{\textnormal{R}}^{\textnormal{eff}}}

\newcommand{\SC}{\operatorname{SC}}

\def\ceil#1{\left\lceil #1 \right\rceil}

\def\rbrack#1{\left( #1 \right)}

\newcommand\vecone{\boldsymbol{1}}

\renewcommand{\deg}{\textnormal{deg}}
\newcommand{\ddeg}{\textbf{deg}}

\newcommand\poly{\;\textnormal{poly}}

\newcommand\R{\mathbb{R}}

\newcommand{\Ex}[1]{{}\mathop{\mathbb{E}}_{#1}}

\newcommand{\polylog}{\text{ polylog }}

\newcommand{\eps}{\varepsilon}

\newcommand{\pe}{\preceq}

\newcommand{\supp}{\mathrm{supp}}

\newcommand{\vone}{\mathbf{1}}

\renewcommand{\hat}{\widehat}
\renewcommand{\tilde}{\widetilde}

\newcommand{\cA}{\mathcal{A}}

\newcommand{\cG}{\mathcal{G}}

\newcommand{\Htil}{\tilde{H}}

\newcommand{\Otil}{\tilde{O}}

\newcommand{\Rtil}{\tilde{R}}
\newcommand{\Ktil}{\tilde{K}}

\newcommand{\Hhat}{\hat{H}}
\newcommand{\Khat}{\hat{K}}

\renewcommand{\epsilon}{\ensuremath\varepsilon}

\renewcommand{\phi}{\ensuremath{\varphi}}

\renewcommand\AA{\boldsymbol{\mathrm{{A}}}}
\newcommand\BB{\boldsymbol{\mathrm{{B}}}}

\newcommand\II{\boldsymbol{\mathrm{{I}}}}

\newcommand\KK{\boldsymbol{\mathrm{{K}}}}
\newcommand\MM{\boldsymbol{\mathrm{{M}}}}

\newcommand\LL{\boldsymbol{\mathrm{{L}}}}

\newcommand\PPi{\boldsymbol{\mathrm{{\Pi}}}}

\renewcommand\aa{\boldsymbol{\mathrm{a}}}
\newcommand\bb{\boldsymbol{\mathrm{b}}}

\newcommand\dd{\boldsymbol{\mathrm{d}}}

\newcommand\hh{\boldsymbol{\mathrm{h}}}

\newcommand\xx{\boldsymbol{\mathrm{x}}}

\newcommand{\conout}{\mathnormal{c}_{\textnormal{out}}}
\newtheorem{theorem}{Theorem}[section]

\newtheorem{lemma}[theorem]{Lemma}

\newtheorem{proposition}[theorem]{Proposition}

\newtheorem{fact}[theorem]{Fact}

\newtheorem{definition}[theorem]{Definition}
\newtheorem{remark}[theorem]{Remark}

\newtheorem*{theorem*}{Theorem}

\newtheorem*{corollary*}{Corollary}
\newtheorem*{conjecture*}{Conjecture}
\newtheorem*{lemma*}{Lemma}
\newtheorem*{thm*}{Theorem}
\newtheorem*{prop*}{Proposition}
\newtheorem*{obs*}{Observation}
\newtheorem*{definition*}{Definition}

\newtheorem*{remark*}{Remark}
\newtheorem*{rec*}{Recommendation}

\usepackage[bottom]{footmisc}

\usepackage[backend=biber, isbn=false, style=alphabetic, backref=true, doi=true, url=false, eprint=false, maxcitenames=10, mincitenames=3, maxbibnames=10, minbibnames=6, minalphanames=3, maxalphanames=5, defernumbers=true]{biblatex}

\usepackage{makecell}
\usepackage{booktabs}
\usepackage{array}
\usepackage{tablefootnote}

\newcommand{\E}{\mathbb E}

\Crefname{fact}{Fact}{Facts}    % used by \Cref

\title{Incremental All-Pairs Effective Resistance in Almost-Linear Time}
\author{
  Gramoz Goranci \\
  \small University of Vienna \\
  \small \texttt{gramoz.goranci@univie.ac.at}
  \and
  Rasmus Kyng\thanks{The research leading to these results has received funding from the starting grant “A New Paradigm for Flow and Cut Algorithms” (no. TMSGI2 218022).} \\
  \small ETH Zurich \\
  \small \texttt{kyng@inf.ethz.ch}
  \and
  Maximilian Probst Gutenberg\footnotemark[1] \\
  \small ETH Zurich \\
  \small \texttt{maximilian.probst@inf.ethz.ch}
  \and
  Yibin Zhao\thanks{This work was done in part while the author was visiting the Simons Institute for the Theory of Computing.} \\
  \small University of Toronto \\
  \small \texttt{ybzhao@cs.toronto.edu}
  \and
  Gernot Z\"ocklein\footnotemark[1] \\
  \small ETH Zurich \\
  \small \texttt{gernot.zoecklein@inf.ethz.ch}
}

\date{\today}

\begin{document}
\maketitle

\begin{abstract}
We study the problem of maintaining $(1\pm\epsilon)$-approximate effective resistances between all pairs of vertices in a graph undergoing edge insertions. We present the first algorithm that achieves subpolynomial amortized update and query time for any $\epsilon \geq 1/\mathrm{polylog}(n)$, vastly improving upon the previous $n^{2/3+o(1)}$ bound [STOC'2019, FOCS'2020]. The algorithm is randomized and correct with high probability against an oblivious adversary.

Our main contribution resolves the \emph{recourse bottleneck} in recursively maintaining approximate Schur complements onto terminal sets of geometrically decreasing size. Prior work [STOC'2019, FOCS'2020] maintains these Schur complements under terminal insertions, but the recourse upon such insertions is polynomial in the size-reduction factor $k$. In contrast, subpolynomial time requires recourse that is independent of $k$. 

We resolve this recourse obstruction by introducing \emph{terminal-robust} Schur complements, for which any additional terminal insertion changes only $\widetilde{O}(1)$ edges in expectation. We show that every terminal set can be augmented to become terminal-robust while at most doubling in size. To efficiently maintain such augmentations we need two technical ingredients:
\begin{enumerate}
    \item a stochastic multiplicative weights framework that constructs and maintains these terminal-robustness augmentations using only sparse gradient estimates, and
    \item a random-walk data structure that supplies these estimates by querying leverage degrees in implicitly represented Schur complements.
\end{enumerate}

More generally, our data structure estimates the energy of any sparse demand. We believe these results are a significant step toward fast fully-dynamic Laplacian solvers, a potential route to almost-linear-time algorithms for generalized minimum-cost flow and work-efficient parallel algorithms for minimum-cost flow.

\end{abstract}

\pagebreak

\tableofcontents

\pagebreak

\section{Introduction}
\label{sec:intro}
 
Laplacian solvers compute electrical flows in graphs, and they have become a cornerstone of modern graph algorithms: fast Laplacian solvers have led to breakthroughs for maximum flow~\cite{ChristianoKMST11, Madry13, Madry16}, minimum-cost flow~\cite{DaitchS08, CohenMSV17}, sampling random spanning trees~\cite{KelnerM09, DurfeeKPRS17}, and graph sparsification~\cite{SpielmanS08}, among many others, a development known as the \emph{Laplacian paradigm}~\cite{Teng10, Vishnoi13}.
 
Let $G = (V, E, c)$ be an undirected graph with $n$ vertices, $m$ edges, positive edge capacities $c$, and Laplacian $L_G := \sum_{(u,v) \in E} c_{(u,v)} (\vecone_u - \vecone_v)(\vecone_u - \vecone_v)^\top$. Given a demand vector $d \in \mathbb{R}^V$ whose entries sum to zero, a \emph{Laplacian system} asks for a vector $x$ with $L_G x = d$. If we view every edge $e$ as a resistor with resistance $1/c_e$ and inject $d(v)$ units of current at every vertex $v$, then $x = L_G^\dagger d$ are the resulting vertex potentials, and the induced currents form the \emph{electrical flow} routing $d$. It is the flow of minimum energy $\sum_e f(e)^2/c_e$ that routes $d$, and its energy is $d^\top L_G^\dagger d$. For $d = \vecone_s - \vecone_t$, this energy is the \emph{effective resistance} $\Reff(s,t)$, a fundamental measure of how well $s$ and $t$ are connected that captures commute times of random walks~\cite{ChandraRRST89} and the importance of edges for spectral sparsification~\cite{SpielmanS08}. In this paper, we study \emph{dynamic Laplacian solvers}: data structures that answer queries such as the energy $d^\top L_G^\dagger d$ of a given demand $d$, or the effective resistance between two given vertices, while $G$ undergoes updates.
 
\paragraph{Static Laplacian Solvers.}
Spielman and Teng~\cite{SpielmanT04} showed that Laplacian systems can be solved to high accuracy in nearly-linear time, and a long line of work has since made Laplacian solvers faster and simpler~\cite{KoutisMP10, KoutisMP11, KelnerOSZ13, CohenKMPPRX14, kyng2016approximate}. Central to these developments are spectral sparsifiers: every graph can be approximated by a reweighted subgraph with only $\Otil(n/\epsilon^2)$ edges that preserves the energy of every demand up to a $(1\pm\epsilon)$ factor~\cite{SpielmanT11, SpielmanS08, BatsonSS12}. Combined with the Johnson--Lindenstrauss lemma, $O(\log n/\epsilon^2)$ Laplacian solves even yield $(1\pm\epsilon)$-approximations of all-pairs effective resistances~\cite{SpielmanS08}.
 
\paragraph{Network Flows via Laplacian Solvers.}
Daitch and Spielman~\cite{DaitchS08} showed that interior point methods (IPMs) for min-cost flow, and even for lossy generalized flow, can be implemented with Laplacian solvers, which gives $\Otil(m^{3/2})$-time algorithms. Subsequent work sped up IPMs by \emph{dynamizing} them, i.e., by maintaining approximate solutions to their linear systems across iterations instead of solving each system from scratch~\cite{CohenLS19, BrandLNPSSSW20, BrandLLSSSW21}. In this way, Gao, Liu, and Peng~\cite{GaoLP23} obtained the first maximum flow algorithm that is faster than the Goldberg--Rao bound~\cite{GoldbergR98} on sparse graphs, essentially by reducing to dynamically maintained Schur complements (see below); see also~\cite{BrandGJLLPS22, AxiotisMV21}. However, these algorithms run only in $m^{3/2 - \delta}$ time, for some very small $\delta$, essentially due to the fact that the data structures incur large polynomial update times. Also crucially for this application, the dynamic Laplacian solvers need multiplicative accuracy of $(1\pm 1/\polylog{n})$. Min-cost flow can now be solved in almost-linear time~\cite{ChenKLPGS22, BrandCKLPGSS23}, but these algorithms use minimum-ratio cycles instead of electrical flows and are not known to extend to generalized flows, for which the fastest algorithms on sparse graphs still take time roughly $m^{3/2}$~\cite{DaitchS08, LeeS14, JiangKLS25}. Additionally, these algorithms seem hard to parallelize, whereas the Laplacian solver based IPMs can be implemented with parallel depth $n^{1/2}$. An almost-linear time algorithm for generalized min-cost flow, as well as parallel algorithms for min-cost flow, thus remain important open problems, and fast dynamic Laplacian solvers are a natural route towards it. We make a first contribution towards this problem by showing that in the incremental setting, the relevant data structure can be implemented with subpolynomial, instead of polynomial, update time.
 
\paragraph{Dynamic Laplacian Solvers.}
Durfee, Gao, Goranci, and Peng~\cite{DurfeeGGP19} gave the first dynamic Laplacian solvers with sublinear update and query times on general graphs, following earlier work on planar and separable graphs~\cite{GoranciHP17, GoranciHP18}. Their key tool is the \emph{Schur complement} $\SC(G,T)$ onto a set of terminals $T \subseteq V$: the graph on $T$ obtained by eliminating all other vertices from $L_G$ via Gaussian elimination, which preserves the energy $d^\top L_G^\dagger d$ of every demand $d$ supported on $T$. Durfee et al.\ maintain a spectral approximation of $\SC(G,T)$ for a sublinear-size terminal set $T$ under edge updates and terminal insertions, and they answer a query by adding the support of its demand to $T$. Chen et al.~\cite{ChenGHPS20} maintain a hierarchy of such Schur complements, obtaining $n^{2/3+o(1)}\epsilon^{-O(1)}$ amortized time per operation for all-pairs effective resistances. The bottleneck is \emph{recourse}: inserting a single terminal may change polynomially many edges of a Schur complement, and these changes compound over the levels of the hierarchy.

\paragraph{Our Contribution.}
We show how to maintain a hierarchy of sparsified Schur complements in which every level has recourse only $\poly(\log n, 1/\epsilon)$ per update it receives, independently of how much it shrinks the graph, so that the hierarchy has only subpolynomial overhead. To this end, we introduce \emph{terminal-robust} Schur complements: we enlarge the terminal set by a few carefully chosen auxiliary terminals such that inserting any further terminal changes the Schur complement by only $\Otil(1)$ leverage-score mass in expectation, which a spectral sparsifier can absorb with few edge changes (see \Cref{sec:overview}). Our hierarchy supports terminal and edge insertions, which suffices for incremental graphs. Extending it to fully dynamic graphs, as IPMs would require, needs a better understanding of how leverage scores move under edge deletions, which can increase effective resistances. Our main result is the following.
 
\begin{theorem}\label{thm:main}
    Let $G = (V, E, c)$ be an initially empty graph on $n$ vertices that undergoes edge insertions with polynomially bounded capacity ratio, and let $0 < \epsilon < 1/2$. There is a data structure that supports the following operations:
    \begin{itemize}
        \item $\textsc{InsertEdge}(u, v, c)$: inserts an edge $(u,v)$ with capacity $c$ into $G$.
        \item $\textsc{Query}(\dd)$: given a demand vector $\dd \in \mathbb{R}^V$ with $\dd^{\top} \vecone = 0$ and $\Otil(1)$ nonzero entries, returns an estimate $\widehat{\mathcal{E}}(\dd) \in (1 \pm \epsilon) \cdot \dd^\top \LL_G^\dagger \dd$.\footnote{Technically, if $G$ has more than one connected component, we additionally require that $\dd^{\top} \vecone_C = 0$ for every connected component $C$.}
    \end{itemize}
    For a sequence of $O(m)$ interleaved edge insertions and query calls, the algorithm takes total time $O(m \cdot (1/\epsilon)^{O(\sqrt{\log n}\,\log\log n)})$. For $m$ polynomially bounded, the data structure is correct with high probability against an oblivious adversary.
\end{theorem}
 
For $d = \vecone_s - \vecone_t$, \Cref{thm:main} yields $(1\pm\epsilon)$-approximate effective resistances between arbitrary pairs of vertices in $n^{o(1)}$ amortized time per operation whenever $\epsilon \geq 1/\log^{O(1)} n$. To the best of our knowledge, no data structure with subpolynomial update and query times was previously known for all-pairs effective resistances in general graphs, even under edge insertions only and with worse approximation factors; for a single fixed pair of vertices, incremental effective resistances can be maintained via the thresholded $\ell_p$-norm flow framework of~\cite{BrandCKLPGSS24}.

\paragraph{Spectral Graph Theory in other Computational Models.}
Spectral graph algorithms have also been extensively studied in
other computational models, such as streaming (e.g. \cite{kelner2013spectral, cohen2020online, kapralov2017single, kapralov2020fast, cohen2026nearly}), distributed algorithms \cite{forster2022minor}, and local graph algorithms \cite{andersen2006local, peng2021local}.

\section{Technical Overview}
\label{sec:overview}
 
In this overview, we focus on maintaining approximate effective resistances; the same techniques apply to estimating $d^\top L_G^\dagger d$ for any demand $d$ with polylogarithmically many nonzero entries. For convenience, we suppress polynomial dependence on $\epsilon^{-1}$ until we discuss the final hierarchy.
 
\paragraph{Incremental ER via Schur Complements.}
Our starting point is the vertex sparsification framework of~\cite{DurfeeGGP19,ChenGHPS20}. Since the Schur complement $\SC(G,T)$ preserves effective resistances between the terminals in $T$, we can answer a query for $\Reff(s,t)$ by inserting $s$ and $t$ into $T$ and solving on $\SC(G,T)$. Edge insertions are simple as well: once the endpoints of a new edge $e$ belong to $T$, we have $\SC(G+e,T)=\SC(G,T)+e$. Hence, over an update phase, it suffices to maintain a Schur complement of the graph $G_0$ present at the start of the phase under terminal insertions, and to add new edges explicitly.
 
For a size reduction parameter $k>1$, we use the random-walk construction of~\cite{DurfeeGGP19} with a \emph{$k$-hitting set} $T$ of size $\Otil(m/k)$~\cite{GaoLP23}: every non-terminal has degree at most $k$, a random walk visits only $k$ distinct vertices in expectation before reaching $T$, and if every non-terminal $u$ launches $\deg(u)$ walks, then every non-terminal is visited by only $\Otil(k^2)$ of them in expectation. Every edge launches $\Otil(1)$ pairs of walks that stop at $T$, each pair contributes an edge to an approximate Schur complement $G_T\approx\SC(G,T)$, and inserting a terminal truncates all walks at their first visit to it. Over a phase of $\Otil(m/k)$ operations, this takes $\Otil(m\poly(k))$ time. Since $G_T$ still has $\Otil(m)$ edges, one also maintains a spectral sparsifier $\widetilde G_T$ of $G_T$ with $\Otil(m/k)$ edges~\cite{AbrahamDKKP16}, on which queries take time $\Otil(m/k)$, and balancing the two terms gives sublinear time. To reach subpolynomial time, one would like to recurse on $\widetilde G_T$. Chen et al.~\cite{ChenGHPS20} do so, but every level multiplies the number of updates the next level receives by a polynomial in $k$, which limits them to a very shallow hierarchy, achieving only $n^{2/3+o(1)}$ time per operation.
 
\paragraph{The Obstacle: High Schur Complement Recourse.}
Every change to the sparsified Schur complement $\widetilde G_T$ becomes an update to the next level, so we must bound the \emph{recourse}, i.e., the number of changes to $\widetilde G_T$. Reducing the graph by a factor of $k$ per level requires $L\approx\log_k m$ levels, and recourse $r$ per level amplifies the update count by $r^L=m^{\log_k r}$. In order for the recourse at the final level to be bounded by $n^{o(1)}$, we thus need  $r=k^{o(1)}$, ideally even $r=\Otil(1)$. The work per update may still depend polynomially on $k$, since it does not multiply over the levels of the hierarchy.
 
However, inserting a terminal can change $\text{poly}(k)$ edges of $G_T$, and more importantly, edge sparsification cannot always compress these changes. Recall that an edge $e=(u,v)$ of a graph $H$ has \emph{leverage score} $\tau_H(e):=c_e\Reff_H(u,v)$, and that resistance sampling retains $e$ with probability $\min\{1,\rho\tau_H(e)\}$, for a polylogarithmic oversampling factor $\rho$, to obtain a spectral sparsifier~\cite{SpielmanS08}. Thus, a terminal incident to $\Omega(k)$ edges of constant leverage forces $\Omega(k)$ new sampled edges in expectation, and this can recur at every terminal insertion, even if an oracle supplies the exact Schur complement after every insertion. As all known algorithms that efficiently compute approximate Schur complements employ leverage score sampling, this seems like a difficult issue to overcome.
 
\begin{figure}[!tbp]
    \centering
    \includegraphics[width=\linewidth]{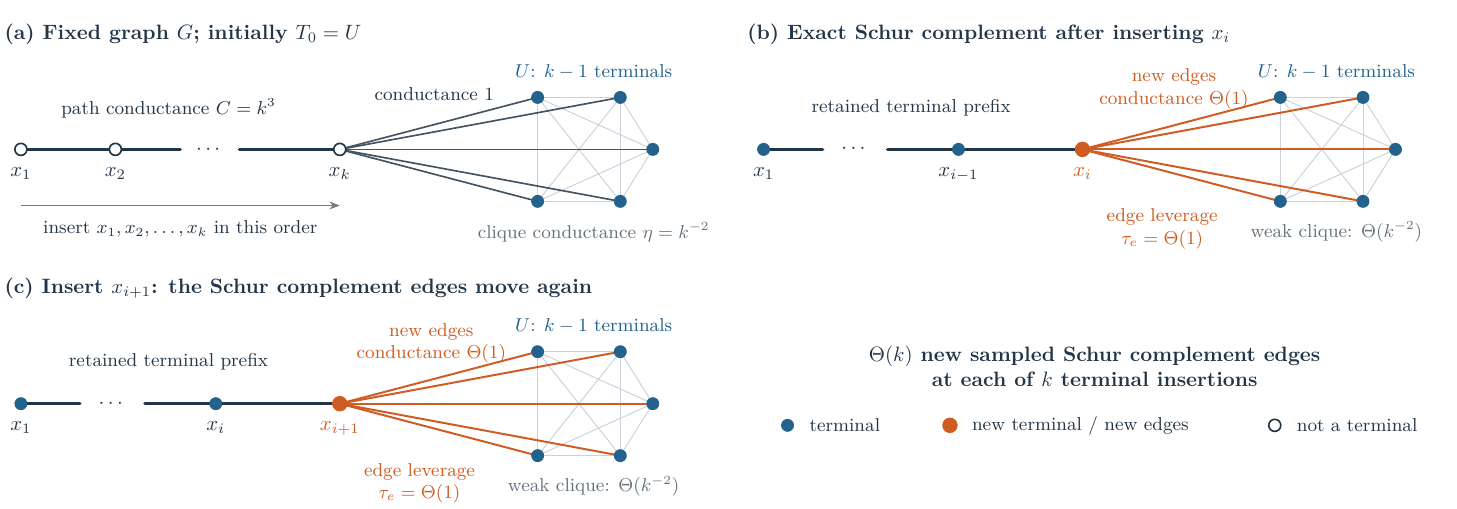}
    \caption{A recurring obstruction to low recourse under resistance sampling. The fixed graph consists of a high-conductance path attached to a weak terminal clique. After inserting $x_i$, the exact Schur complement has $k-1$ edges from $x_i$ to $U$, each of constant leverage. Inserting $x_{i+1}$ replaces these edges by $k-1$ edges incident to $x_{i+1}$, again of constant leverage. This happens at each of $k$ terminal insertions, although $U$ is a $k$-hitting set of size $\Theta(m/k)$.}
    \label{fig:recurring-schur-recourse}
\end{figure}
 
To illustrate this issue further, consider the graph in \Cref{fig:recurring-schur-recourse}. For an integer $k\geq 2$, take a path $x_1,\ldots,x_k$ whose edges have conductance $C=k^3$, connect $x_k$ by unit-conductance edges to every vertex of a terminal set $U=\{t_1,\ldots,t_{k-1}\}$, and add a complete graph on $U$ with conductance $\eta=k^{-2}$ on each edge. This graph has $m=\Theta(k^2)$ edges, and $U$ is already a $k$-hitting set of size $\Theta(m/k)$: there are only $k$ nonterminal vertices, their maximum combinatorial degree is $k$, and their total combinatorial degree is $O(k)$. Now insert $x_1,\ldots,x_k$ as terminals in this order, and write $T_i=U\cup\{x_1,\ldots,x_i\}$. After inserting $x_i$, the Schur complement $\SC(G,T_i)$ contains an edge from $x_i$ to every vertex of $U$, each with conductance and effective resistance $\Theta(1)$, and hence with leverage score $\Theta(1)$.\footnote{Writing $r_i=(k-i)/C$, the conductance of $x_it$ is $(1+(k-1)r_i)^{-1}$, while $\Reff_G(x_i,t)=r_i+(1+\eta)/(1+(k-1)\eta)$. Both are bounded above and below by positive constants, uniformly in $i$ and $k$.} At the next insertion, these edges disappear and are replaced by edges incident to $x_{i+1}$, again with constant leverage scores. Consequently, resistance sampling introduces $\Omega(k)$ new edges at each of $k$ consecutive insertions, producing $\Omega(k^2)$ recourse over just $\Theta(m/k) = \Theta(k)$ requests.\footnote{This example concerns sampling and reweighting edges of the current Schur complement. It does not rule out approximate representations that retain edges absent from the current exact Schur complement.}
 
Thus, even perfect Schur complement maintenance does not give low recourse after perfect resistance sampling, and the previously studied hitting-set property of terminal sets cannot by itself prevent successive new terminals from each exposing $\Omega(k)$ leverage mass. This marks exactly the current frontier: current data structures maintain a partial Gaussian elimination, but they must stop short of further eliminations, because they cannot sparsify on the go.
 
\paragraph{The Resolution: Terminal-Robust Schur Complements.}
The example identifies the quantity we need to control. For a terminal $v\in T$, define its \emph{leverage degree} in the exact Schur complement by
\[
    \ell_T^G(v):=\sum_{e=(v,w)\in\SC(G,T)}c_e\Reff_G(v,w),
\]
where we use that Schur complements preserve effective resistances, so we can write $\Reff_{\SC(G, T)}(v,w) = \Reff_G(v, w)$. As discussed, it bounds the expected number of sampled edges incident to $v$ up to a polylogarithmic factor. Thus, the expected recourse of exposing a new terminal $v$ is governed by its \emph{insertion cost}, defined as $f_T(v):=\ell_{T\cup\{v\}}^G(v)$ for $v\notin T$ and $f_T(v):=0$ for $v\in T$, rather than by the number of changed walks. In the example, $f_{T_{i-1}}(x_i)=\Theta(k)$ at every insertion.
 
Our key insight is that we are free to choose auxiliary terminals: $T$ must contain the requested vertices and remain small, but auxiliary terminals may be inserted and later removed at our disposal. In the example, a single auxiliary terminal suffices: once $x_k$ is a terminal, every inserted vertex $x_i$ is adjacent in the Schur complement only to $x_{i-1}$ and $x_k$, via bridges, so its insertion cost is at most $2$. In general, we call the Schur complement onto a random terminal set $T$ \emph{terminal-robust} if $\E_T[f_T(v)]=O(1)$ for every fixed vertex $v$, i.e., if inserting any fixed vertex exposes only constant leverage mass in expectation. We show how to compute and maintain terminal-robust Schur complements, which yields our main structural result.
 
\begin{restatable}{theorem}{terminalRobustSC}\label{thm:dynamicterminals}
    Let $G=(V,E,c)$ be a graph with $n$ vertices, $m$ edges, and quasipolynomially bounded capacity ratio, let $k>1$, and let $v_1,\ldots,v_q$ be an oblivious sequence of $q=\Otil(m/k)$ terminal requests. There is an algorithm that maintains sets $T^{(0)},T^{(1)},\ldots,T^{(q)}\subseteq V$, where $T^{(t)}$ is computed upon the arrival of $v_t$, such that
    \begin{enumerate}
        \item $T^{(0)}$ is a $k$-hitting set, $|T^{(t)}|=\Otil(m/k)$, and $T^{(0)}\cup\{v_1,\ldots,v_t\}\subseteq T^{(t)}$ for all $t$,
        \item the total expected leverage degree of all changes is bounded by
        \[
            \E\left[\sum_{t=1}^{q}\left(\sum_{v\in T^{(t)}\setminus T^{(t-1)}}\ell_{T^{(t)}}^G(v)\;+\sum_{v\in T^{(t-1)}\setminus T^{(t)}}\ell_{T^{(t-1)}}^G(v)\right)\right]\leq\Otil(m/k),
        \]
        \item and the total recourse is bounded by $\sum_{t=1}^{q}|T^{(t)}\Delta T^{(t-1)}|\leq\Otil(m/k)$.
    \end{enumerate}
    The algorithm uses $\Otil(m\poly(k))$ total time and is correct with high probability.
\end{restatable}
 
Here, both directions of change are important: inserting a terminal exposes its incident edges, and removing an auxiliary terminal $v$ creates fill edges among its neighbors, whose total leverage is at most $\ell^G_T(v)$ by the triangle inequality for effective resistances. Combined with an edge sampling procedure that charges recourse to this mass, \Cref{thm:dynamicterminals} yields $\Otil(m/k)$ expected changes to the sparsified Schur complement over a phase of $\Otil(m/k)$ requests, which crucially separates the recourse passed to the next level from the size reduction parameter $k$.
 
\paragraph{Initializing a Terminal-Robust Schur Complement.}
Our starting point is Foster's identity: the leverage degrees of a connected graph on $a$ vertices sum to $2(a-1)$. Fix a nonempty base set $S_0$ of size $r$ and any distribution $p$ on the vertex set $V$, sample $X_1,\ldots,X_r$ independently from $p$, and set $Q=S_0\cup\{X_1,\ldots,X_r\}$. Then $|Q|\leq 2r$ and
\[
    \E_Q\Big[\sum_{v\in V}p(v)f_Q(v)\Big]\leq 4.
\]
To see this, draw one more sample $X_0\sim p$, let $A=S_0\cup\{X_0,\ldots,X_r\}$, and let $Q_{-i}$ omit only the sample $X_i$. Every nonzero cost $f_{Q_{-i}}(X_i)$ is a distinct vertex's leverage degree in the common graph $\SC(G,A)$, so
\[
    \sum_{i=0}^r f_{Q_{-i}}(X_i)\leq\sum_{v\in A}\ell_A^G(v)\leq 2(|A|-1)\leq 4r.
\]
All $r+1$ terms on the left-hand side have the same expectation by symmetry, and since $X_0$ is independent of $Q_{-0}=Q$, this expectation is exactly the quantity we want to bound, which is thus at most $4r/(r+1)\leq 4$.
 
So for \emph{every} distribution on possible requests, some small terminal set has constant average insertion cost with respect to the insertion distribution $p$. Consequently, by a minimax argument, a distribution over terminal sets with constant expected insertion cost for every fixed vertex must exist, i.e., a terminal-robust Schur complement. We make this argument constructive using the Multiplicative Weights Method (MWU): in each round, we find a set $Q_i$ with constant average cost under the current distribution on vertices, and we increase the weights of vertices with large insertion cost. The resulting sets satisfy $\frac1s\sum_{i=1}^s f_{Q_i}(v)=O(1)$ for every $v\in V$, and we choose our final terminal set $T$ uniformly at random among them.
 
To bound the \emph{width} of multiplicative weights, we choose $S_0$ to be a $k$-hitting set of size $\Otil(m/k)$. Let $q^G(x):=\ell^G(x)-2$ denote the \emph{excess} of a vertex $x$, where $\ell^G:=\ell^G_V$. Crucially, we observe that eliminating a vertex redistributes its excess to its neighbors in proportion to conductance, and iterating this gives, for every $U\subseteq V$ and $v\in U$,
\begin{equation}\label{eq:overview_transport}
    \ell_U^G(v)=\ell^G(v)+\sum_{x\notin U}\Pr_x[\tau_v<\tau_{U\setminus\{v\}}]\,q^G(x),
\end{equation}
where $\tau_A$ is the time at which a random walk in $G$ first hits $A$, and we let $\Pr_x[\cdot]$ be the probability measure for a standard random walk with starting vertex $x$. Since $|q^G(x)| \leq \deg(x)$, leverage degree in $\SC(G, U)$ can only grow through walks that visit $v$, and the hitting-set property caps their total weight, so $f_Q(v)\leq\Otil(k^2)$ for all $Q\supseteq S_0$. Hence, $\Otil(k^4)$ rounds suffice, and since we can afford to estimate all costs in every round, initialization takes $\Otil(m\poly(k))$ time.
 
\paragraph{Maintaining Terminal-Robustness Under Insertions.}
Adding new vertices to $T$ deteriorates the initialization guarantees: after $t$ insertions, we can only bound the expected insertion cost of another vertex by $O(t)$. We thus additionally show how to implement a batch procedure that takes a set $B$ of requested vertices and computes, in time $\Otil(|B|\poly(k))$, a set of repair vertices $D\supseteq B$ with $|D|\leq 2|B|$ such that $\E[f_{T\cup D}(v)]=O(1)$ for every fixed $v$. Thus, while $T \cup B$ may not be a good terminal set anymore, $T \cup D$ is for some $D \supseteq B$ containing just a few auxiliary vertices.

Its key ingredient is a batch analogue of Foster's identity: for any nonempty $Q$ and nonempty $F\subseteq V\setminus Q$,
\[
    \sum_{x\in F}\left[\ell_{Q\cup F}^G(x)-\ell_{Q\cup\{x\}}^G(x)\right]_+\leq 2(|F|-1),
\]
where $[a]_+=\max\{a,0\}$. It holds because conductances between terminals only decrease as further terminals are added, so any increase stems from edges within $F$, whose leverage scores are at most those in $\SC(G,F)$. The same sampling and symmetry argument from before then yields an average-cost oracle for a second multiplicative-weights procedure, whose payoff is the increase $f_{Q\cup D}(v)-f_Q(v)$ in insertion cost, averaged over all sets $Q_1,\ldots,Q_s$ of the initialization. This makes $D$ independent of which $Q_i$ was chosen as $T$.
 
To stay within the batch time bound, we replace full feedback vectors by sparse random estimates. Applying~\eqref{eq:overview_transport} to $\SC(G,Q\cup D\cup\{v\})$ gives, for $v\notin Q\cup D$,
\[
    f_{Q\cup D}(v)-f_Q(v)=\sum_{x\in D}\Pr_x[\tau_v<\tau_Q]\,\big(2-\ell^G_{Q\cup D\cup\{v\}}(x)\big),
\]
so we start a random walk from every $x\in D$ until it hits a random set $Q_i$, and we charge $2-\ell^G_{Q_i\cup D\cup\{v\}}(x)$ to every vertex $v$ that it visits in that walk. Each walk discovers in expectation only $\Otil(k)$ vertices, and we show that a stochastic variant of multiplicative weights tolerates such feedback as long as its conditional second moment is suitably bounded. The second moment bounds follow again from the $k$-hitting set property of our base terminal set $S_0$.
 
Finally, we maintain batches of geometrically increasing sizes, so that only logarithmically many batch sets coexist and a batch of size $2^j$ is rebuilt only once every $2^j$ requests. The inequality $\ell_{\bigcup_i T_i\cup\{v\}}^G(v)\leq\sum_i\ell_{T_i\cup\{v\}}^G(v)$, which again follows from the monotonicity of conductances, controls insertion costs of their union and yields \Cref{thm:dynamicterminals}; see \Cref{sec:stable_terminals} for further details.
 
\paragraph{Leverage-Degree Queries Against an Adaptive Adversary.} 
The batch procedure needs estimates of $\ell_U^G(v)$ for many sets $U\supseteq S_0$ and vertices $v$. During initialization we were able to compute these quantities by explicitly reading them off a full approximate Schur complement $G_U \approx \SC(G, U)$. However, computing an approximate Schur complement requires at least $\Omega(m)$ work, which we cannot afford in our batch update procedure, as the batch size $|B|$ is generally much smaller than $m$. While it is not too difficult to use existing ideas to construct a data structure that circumvents this issue, such standard approaches do not work for our algorithm. The issue is that multiplicative weights chooses its queries based on previous answers, so we need a data structure that additionally works against an \emph{adaptive adversary}, even though the overall algorithm only faces an oblivious one.

%We preprocess $G$ once and access $U$ only through a membership oracle. 

A first idea to resolve this issue would be to directly estimate $\ell^G_U(v)$ by uniformly sampling the terms of~\eqref{eq:overview_transport} upon query, and reweight sampled terms to make the estimator unbiased. Unfortunately, while this trivially gives an unbiased estimator, its magnitude may be $\Omega(n)$, leading to too large of a variance for our purposes. As a remedy, we instead show how to implement an importance sampled estimator with much smaller variance. The idea here is that while the sum consists of $\Omega(n)$ many terms, due to the hitting set property of our initial set, we know it must be bounded by $\Otil(k^2)$. Thus, most vertices do not significantly contribute to the sum. It remains to show how to (approximately) identify such vertices. To this end, let $K=(L_{V\setminus S_0,V\setminus S_0})^{-1}$, and compute potentials $a$ satisfying $a=K \deg_G$ with one Laplacian solve. For the case  $U=S_0\cup\{v\}$, identity~\eqref{eq:overview_transport} becomes
\[
    \ell_U^G(v)=2+\frac{1}{K_{vv}}\sum_{x\notin S_0}K_{vx}q^G(x).
\]
Perfect importance sampling would thus sample an index $x$ with probability proportional to $K_{vx} q^G(x)$, and reweight the estimator accordingly to keep it unbiased. While we do not have access to this exact distribution, we instead show how to sample from an auxiliary distribution which is easier to compute. We show how, using a \emph{Doob transform} of the standard random walk, one can efficiently sample an $x$ with probability $K_{vx}\deg_x/a_v$: from a vertex $y$ with weighted degree $d_y$, it moves to $x$ with probability $\frac{c_{yx}}{d_y}\cdot\frac{a_x}{a_y}$ and is absorbed with probability $\frac{\deg_y}{d_ya_y}$, and its last vertex before absorption has exactly the desired distribution. The hitting-set bounds give $a_v/K_{vv}\leq\Otil(k^2)$, which bounds the magnitude of the estimator $\frac{a_v}{K_{vv}}\cdot\frac{q^G(x)}{\deg_x}$, and hence also its variance.

For general $U$, we only count a sample if the walk has avoided $U\setminus\{v\}$ since its last visit to $v$, which a single bit tracks along the walk, and a reversal argument shows that this recovers exactly the hitting probabilities in~\eqref{eq:overview_transport}. The walk visits only $\Otil(k^2)$ distinct vertices with high probability. Hence, after $\Otil(m\poly(k,\epsilon^{-1}))$ preprocessing, each query takes $\Otil(\poly(k,\epsilon^{-1}))$ time, and fresh samples for each query give high-probability guarantees for polynomially many adaptive queries; see \Cref{sec:lev_deg_query}.
 
\paragraph{From Terminal-Robustness to a Sparsification Hierarchy.}
It remains to turn low leverage mass into low recourse. Existing dynamic spectral sparsifiers~\cite{AbrahamDKKP16,BernsteinvdBGNSSS22} sample with resistance estimates whose changes are not controlled by our guarantee, so we instead sample with fixed resistance upper estimates computed at the start of each phase. Since Schur complements preserve resistances, these estimates also apply to every edge later exposed in a Schur complement. When a terminal $v$ is inserted, all new edges of $G_T$ stem from walks truncated at $v$, so they are incident to $v$ and have expected leverage mass $O(f_T(v))$. Thus, \Cref{thm:dynamicterminals} bounds the total sampling mass of inserted edges, and every sampled deletion is charged to an earlier sampled insertion or to the initial sparsifier, which has $\Otil(|T|)$ edges by Foster's identity.
 
This is where we use the monotonicity of our updates: in the original graph, effective resistances only decrease over time, so the initial estimates remain valid throughout the full update sequence. While lower levels receive both insertions and deletions, every level spectrally approximates a Schur complement of the current original graph after every complete batch of updates. As effective resistances in the Schur complement equal those of the full graph, the original effective resistances thus remain over-estimates across all levels of the hierarchy. Edge updates are handled explicitly on terminals of the initial graph $G_0$, using $\SC(G_0+G_I-G_D,T)=\SC(G_0,T)+G_I-G_D$ when all inserted edges $G_I$ and deleted edges $G_D$ have both endpoints in $T$, so \Cref{thm:dynamicterminals} is only ever applied to $G_0$. Each level is rebuilt once its update budget is exhausted, and since its input depends only on the requests and on the randomness of the levels above it, every level faces only an oblivious adversary.
 
Altogether, we reduce a graph with $m$ edges to an approximate Schur complement with $\Otil(m/k)$ edges using $\Otil(m\poly(k))$ work, while passing only $\Otil(m/k)$ expected changes to the next level over a phase of $\Otil(m/k)$ requests. We use $L=O(\sqrt{\log n})$ levels with error $O(\epsilon/L)$ each and choose $k=(L/\epsilon)^{CL}$ for a sufficiently large constant $C$. The graphs shrink to subpolynomial size, and both the growth of the update count and the work per induced update are subpolynomial whenever $\epsilon^{-1}=\log^{O(1)}n$. Upon receiving a query, we can promote its support to terminals at every level and compute an exact answer on the final graph, which contains only $n^{o(1)}$ many vertices and edges; see \Cref{sec:hierarchy}. Under edge deletions, effective resistances can increase and invalidate the fixed estimates, so extending the hierarchy to fully dynamic graphs would additionally require controlling how leverage scores move under deletions.

\section{Preliminaries}

\paragraph{Notation.}
We will deal with undirected capacitated multi-graphs, denoted usually by $G = (V, E, c)$. We let $\deg(v) = |\setof{e \in E: v \in e}|$ denote the combinatorial degree of a vertex, and $d_v = \sum_{e \ni v} c_e$ its capacitated degree. We let $\LL_G$ denote the graph Laplacian associated with $G$. We will, as is standard, let $m$ denote the number of edges in a graph, and by $n$ its number of vertices. For a real number $x \in \R$, we use the notation $[x]_+ := \max(x, 0)$. For a subset $S \subseteq V$, we denote by $\Bar{S} = V \setminus S$. For two sets $A, B \subseteq V$, we denote the symmetric difference of the sets as $A \Delta B := (A \setminus B) \cup (B \setminus A)$.

Let $N$ denote the number of vertices in the original input graph.
Throughout the paper, ``with high probability'' means with probability at least $1 - N^{-c}$ for any fixed constant $c>1$.
This convention applies to data structures and subroutines on smaller graphs.
The notation $\Otil(\cdot)$ also hides factors polynomial in $\log N$.

\paragraph{Connectivity.} We assume throughout that everywhere we are dealing exclusively with connected graphs. It is easy to see that all definitions and all algorithmic techniques make sense on disconnected graphs by considering each connected component separately. Or, we may simply assume our initial graph is connected, as initially adding an auxiliary spanning tree of very small conductance does not significantly change the effective resistance estimates. 

\paragraph{Spectral Sparsification.} Next, we give basic definitions and facts used in spectral sparsification. We say that a matrix $\AA$ is positive semi-definite (PSD) when $\forall \xx, \xx^\top \AA \xx \geq 0$. We define for symmetric matrices $\AA, \BB$ of the same dimensions, the shorthand $\AA \preceq \BB$ to mean that $\BB - \AA$ is PSD, which allows us to relate matrices to each other. To say that two graphs $H, G$ are spectrally comparable, we extend the above shorthand to write $H \preceq G$ to mean $\LL_H \preceq \LL_G$.

We define the \emph{effective resistance} between vertices $u,v \in V$ by $\Reff(u,v) := (\vecone_u - \vecone_v)^{\top} \LL_G^{\dag} (\vecone_u - \vecone_v)$, that is, the electrical energy necessary to send one unit of flow from $u$ to $v$. The \emph{leverage score} of an edge $e = (u,v)$ is then defined by $\tau_e := c_e \cdot \Reff(u, v)$. The following theorem is a well-known and widely used sampling theorem by Spielman and Srivastava.

% \begin{theorem}[See \cite{SpielmanS08}]\label{thm:spielman-srivastava}
%      Let $H$ be obtained by sampling edges of $G$ independently with probability $p_e \geq c \tau_e \log n / \epsilon^2$ for some $\epsilon>1 / \sqrt{n}$ and a sufficiently large constant $c>0$, and rescaling the weight of each sampled edge by $1 / p_{\mathrm{e}}$. Then with high probability,
% $$
% (1-\epsilon) G \preceq H \preceq(1+\epsilon) G.
% $$
% \end{theorem}

\begin{theorem}[See \cite{SpielmanS08}] \label{thm:spielman-srivastava}
     Let $H$ be obtained by sampling edges of $G$ independently with probability $p_e \geq \min \setof{1, c \tilde{\tau}_e \log \frac{n}{\delta} / \epsilon^2}$ for some $\epsilon>1 / \sqrt{n}$, a sufficiently large constant $c>0$ and a leverage score over-estimation $\tilde{\tau}$, and rescaling the weight of each sampled edge by $1 / p_{\mathrm{e}}$. Then with probability $1-\delta$,
$$
(1-\epsilon) G \preceq H \preceq(1+\epsilon) G.
$$
\end{theorem}

Further, Spielman and Srivastava observed that as effective resistances induce a metric, the Johnson-Lindenstrauss Lemma can be applied, yielding an oracle for effective resistances that requires few static Laplacian solves, which allows us to turn the above sampling lemma into an efficient algorithm.

\begin{theorem}[See \cite{SpielmanS08}]\label{thm:resistance_oracle}
Let $G = (V, E, c)$ be an (undirected) graph with (quasi-)polynomially bounded capacity ratio. Let $\epsilon > 0$. Then there exists a data-structure that for any pair $u, v \in V$ can return an estimate $\hatReff(u, v) \in (1 \pm \epsilon) \Reff(u, v)$. The query time is $\Otil(\epsilon^{-2})$, and the initialization time is $\Otil(m \epsilon^{-2})$. The algorithm is correct with high probability. 
\end{theorem}

\paragraph{Schur Complement.} 

\begin{definition}[Schur-Complement]\label{def:sc}
Let $G = (V, E, c)$ be a capacitated undirected graph. Let $S \subseteq V$. Then the Schur-complement of $G$ upon the set $S$ is defined to be the graph $\SC(G, S)$ with graph Laplacian
$$
\LL_{\SC(G, S)} = \LL_{SS} - \LL_{S \Bar{S}} \LL_{\Bar{S} \Bar{S}}^{-1} \LL_{\Bar{S} S}.
$$
\end{definition}
We will also often write $G_S$ to denote the graph $\SC(G, S)$. The following facts about Schur complements are standard.

\begin{fact}\label{fact:schurComplementPreservesQuadraticform}
    Let $G$ be a graph and $G_S$ the Schur-complement of $G$ upon the set $S$. Then, 
    \begin{enumerate}
        \item for any demand $\dd \in \R^V$ with support only on $S$, we have $\dd^{\top} \LL_G^{\dag} \dd = \dd_{|S}^{\top} \LL_{G_S}^{\dag} \dd_{|S}$. Thus, for demands that are supported on the set $S$, the electrical energy required to route those demands in $G_S$ is equal to $G$. \label{fact:sc_energy_preserve}
        \item Effective resistances between vertices in $S$ are preserved in $G_S$, i.e., for all $u,v \in S \subseteq V$, the effective resistance in $G_S$ between $u$ and $v$ is the same as in the original graph $G$.
        \item For any vertices $u,v\in S$, the conductance of edge edges $(u,v)$ is monotonically increased in the Schur complement: $c^{G}(u,v)\leq  c^{G_S}(u,v)$. \label{fact:sc_increase}
        \item Let $S \subseteq T \subseteq V$. Then $\SC(G, S) = \SC(\SC(G, T), S)$. \label{fact:sc_associative}
    \end{enumerate}
\end{fact}

\paragraph{Leverage Degree} We next introduce one of the central definitions of this work, the \emph{leverage degree} of a vertex $v \in V$, defined as the sum of the leverage score of all edges adjacent to $v$. This quantity has been studied before in different contexts; in particular, as the expected degree of a uniformly random spanning tree (and applied algorithmically, e.g., to count forests in graphs \cite{Annan_1994}), and, more recently in combinatorics, in relation to a discrete curvature on graphs \cite{devriendt2022discrete, devriendt2026graphs} and measuring the variance of distributions of nodes in a graph \cite{graph_covariance}. However, we are not aware of it having received much use in the graph algorithms literature. 
%We believe it is a quantity that may be worth to deserve more investigations in the context of spectral graph theory. 

%The leverage degree of a vertex is simply defined as the sum of the leverage scores of all adjacent edges.

\begin{definition}[Leverage Degree]Let $G = (V, E, c)$ be a graph and $v \in V$. Then we define the leverage degree of vertex $v$ by $\ell^G(v) := \sum_{e = (v, w) \in E} \tau_e$ and given additional terminal set $T$ define by $\ell^G_T(v)$ the leverage degree of $v$ in the Schur-complement $G_T$.
\end{definition}
We additionally define the \emph{excess} of a vertex $v$ by $q^G(v) := \ell^G(v) - 2$, and for given terminal set $T$ by $q^G_T(v) := \ell^G_T(v) - 2$. For $G$ being a tree, a vertex $v$ has $q^G(v) < 0$ if and only if it is a leaf, and intuitively, a lower quantity means that $v$ is closer to being a leaf in the uniform spanning tree.\footnote{In \cite{devriendt2022discrete}, the quantities $-q^G(v)/2$ are interpreted as the resistance curvature.}

The following facts are well known.

\begin{fact}\label{lma:foster}
We have the following facts:
    \begin{enumerate}
        \item Let $T$ be a random uniform spanning tree of $G$ sampled proportional to its capacity $c(T) = \prod_{e \in T} c(e)$. Then $\ell^G(v) = \E[\deg_T(v)]$.
        \item $\forall v \in V, \ell^G(v) \leq \deg(v)$.
        \item $\sum_{v \in V} \ell^G(v) = 2(|V|-1)$ (Foster's Identity). \label{fact:foster}
    \end{enumerate}
\end{fact}

Finally, we state the following lemma about how the excess of vertices changes when performing Gaussian elimination. 
\begin{lemma}\label{lma:excess_transport}
Let $G = (V, E, c)$. Then $    q^G_{V \setminus \setof{v}}(u) = q^G(u) + q^G(v) \frac{c_{uv}}{d_v}$.
\end{lemma}
%\mprobst{Just add the two sources as citations? What is the significance of our new proof?}

This statement says that the excess of the remaining vertices after eliminating a vertex $v$ evolves exactly as the right hand side in Gaussian elimination. In \Cref{lma:lev_transport} we connect this expression to terminal-free random walks. 

The first proof of this statement seems to have been discovered by Fiedler in \cite{Fiedler1961}, although written in the graph theory and Schur-complement language above it appears to have been first written down in \cite[Proposition $12$]{graph_covariance}. For completeness and intuition, we provide an alternative proof based on uniform spanning trees in \Cref{sec:excess_transport_proof}. 

\paragraph{Random Walks \& Hitting Sets}
Given a capacitated undirected graph $G = (V, E, c)$, we define the standard random walk in $G$ with transition probabilities $P(u, v) = \frac{c_{uv}}{d_u}$. For fixed starting vertex $v \in V$, we define by $(u^v_t)_t$ the random walk starting at $v$ where $u^v_t$ is the $t$-th vertex visited (vertices might be visited multiple times). When $v$ is clear from context, we sometimes omit the superscript. 

Given a set $S \subseteq V$, define the hitting time of $S$ by 
$$\tau_S := \inf \setof{t: u_t \in S}.$$
For a starting vertex $v \in V$ and two disjoint sets $S, T$, we then denote by 
$$p_v(\tau_S < \tau_T)$$
the probability that a random walk starting at $v$ hits the set $S$ before the set $T$. 

Using random walks, we can re-interpret \Cref{lma:excess_transport} as follows.
\begin{lemma}\label{lma:lev_transport}
    Let $G = (V, E, c)$, $T \subseteq V$. Then
    $$
    q^G_T = q^G_{|T} - \LL_{T, V \setminus T} \LL_{V \setminus T, V \setminus T}^{-1} q^G_{|V \setminus T}. 
    $$
    Equivalently, for every $v \in T$
    \begin{equation}        
    q_T^G(v) = q^G(v) + \sum_{u \in V \setminus T} q^G(u) p_u(\tau_v < \tau_{T \setminus \setof{v}}). \label{eq:levdeg_block}
    \end{equation}
\end{lemma}
\begin{proof}
    Follows immediately by repeatedly applying \Cref{lma:excess_transport}.
\end{proof}

%The following perspective on grounded Laplacian systems and random walk hitting probabilities will be used extensively in this paper.
%\begin{lemma}
 %   Let $G$ be a graph and $S \subseteq V$. Let $\beta \in \R^{\Bar{S}}$, and let $v \in S$. Then
  %  $$
   % \sum_{u \in \Bar{S}} \beta_u p_u(\tau_v < \tau_S) = - \LL_{S, \Bar{S}} \LL_{\Bar{S}, \Bar{S}}^{-1} \beta = \sum_{u \sim v: u \in \Bar{S}} c_{uv} (\LL_{\Bar{S}, \Bar{S}}^{-1} \beta)(u).
   % $$
%\end{lemma}

Let $T \subseteq V$, and $v\notin T$. We introduce another central quantity of this paper:
\begin{equation}
 \Gamma_T(v)=\sum_{u \notin T}\deg(u)
       p_u(\tau_v<\tau_T).
 \label{r:eq:congestion-def}
\end{equation}
This quantity was already well studied in the (dynamic) Schur-omplement literature \cite{DurfeeGGP19, forster2022minor, GaoLP23}. It should be interpreted as a measure of congestion of a vertex $v$. If one starts, for every vertex $u \not \in T$, exactly $\deg(u)$ many random walks and stops them once they hit the set $T$, then the quantity $\Gamma_T(v)$ is equal to the expected number of walks that visit $v$. 

The next definition introduces sets that uniformly bound this random walk congestion. 

\begin{definition}[Random-Walk Hitting Set]\label{def:hittingSet}
Given graph $G=(V,E,c)$, we say that $T$ is an $\alpha$-hitting set of $G$ if 
\begin{enumerate}
    \item for every vertex $v \in V \setminus T$,
    \[
        \E_v\!\left[\left|\{u_0,u_1,\ldots,u_{\tau_T-1}\}\right|\right]
        \leq \alpha,
    \]i.e., the expected number of \emph{distinct} vertices visited from a walk starting at $v$ before reaching $T$ is bounded by $\alpha$,
    \item for every vertex $v \in V \setminus T$ we have that $\Gamma_T(v) \leq \Otil(\alpha^2)$, and
    \item for every vertex $v \in V \setminus T$, $\deg(v) \leq \alpha$.
\end{enumerate}
\end{definition}
%\begin{remark}\label{rmk:hitting_set}
%We remark that the condition $\Gamma_T(v) \leq \Otil(\alpha^2)$ for every $v \in V \setminus T$ can also be written in an algebraic way as
%$$
%\LL_{V \setminus T, V \setminus T}^{-1} \deg_{V \setminus T} \leq \Otil(\alpha^2) \cdot \vecone.
%$$
%\end{remark}

The next lemma will be used extensively throughout this paper. For a hitting set $T$ and $v \not \in T$, it provides us with an upper bound on $\ell^G_U(v)$ for \emph{every} super-set $U \supseteq T$. This will be used extensively in \Cref{sec:stable_terminals} to bound the width of certain MWU instances.

\begin{lemma}\label{lma:k_bound_ld}
    Let $G$ be a graph and let $T$ be an $\alpha$-hitting set. Then for every $U \supseteq T$ and every $v \in U \setminus T$, we have that 
    $$
    \ell^G_U(v) \leq \Otil(\alpha^2).
    $$
\end{lemma}
\begin{proof}
From \Cref{lma:lev_transport}, we have that
\begin{align*}
& q_U^G(v) = q^G(v) + \sum_{u \in V \setminus U} q^G(u) p_u(\tau_v < \tau_{U \setminus \setof{v}}) 
 \leq \deg(v) + \sum_{u \in V \setminus T} \deg(u) p_u(\tau_v < \tau_{U \setminus \setof{v}}) \\
 & \leq \deg(v) + \sum_{u \in V \setminus T} \deg(u) p_u(\tau_v < \tau_T) \leq \alpha + \Otil(\alpha^2) = \Otil(\alpha^2).
\end{align*}
\end{proof}

\begin{lemma}[Lemma $4.6$, Appendix $A.1$, Lemma $5.10$ in \cite{GaoLP23}]\label{lma:alg_hitting_set}
    Let $G = (V, E, c)$ be a graph with (quasi-)polynomially bounded integer capacities. Then for any $k > 0$, there is an algorithm that computes a $k$-hitting set $T$ of $G$ of size $|T| = \Otil(m / k)$ in time $\Otil(m \poly(k))$. The algorithm is correct with high probability. 
\end{lemma}

\paragraph{SDD Solver}
\begin{theorem}[{\cite{spielman2014nearly}}]
\label{thm:sdd_solver}
Let $\MM\in\R^{n\times n}$ be a full-rank symmetric diagonally
dominant matrix. Given $\bb\in\R^n$ and $\epsilon\in(0,1/2]$, there is an algorithm that computes $\aa\in\R^n$ satisfying 
\[
    \|\aa-\MM^{-1}\bb\|_{\MM}
    \leq \epsilon\|\MM^{-1}\bb\|_{\MM},
\]
where $\|\xx\|_{\MM}=\sqrt{\xx^\top \MM \xx}$.
The algorithm takes time
$\Otil(\nnz(\MM)\log(1/\epsilon))$.
\end{theorem}

%\begin{remark}
 %   If $G$ is a graph with (quasi-)polynomially bounded capacity ratio and $S \subseteq V$, then the SDD matrix $\LL_{S, S}$ has (quasi-)polynomially bounded condition number. 
%\end{remark}

\paragraph{Concentration Inequalities.} We use standard Chernoff bounds.

\begin{theorem}\label{thm:hoeffding}
    Let $X_1, X_2, \ldots, X_n$ be independent random variables that almost surely satisfy $|X_i| \leq R$. Let $X = n^{-1}\sum_{i=1}^n X_i$ and $\mu = \E{X}$. Then for all $t > 0$,
    $$
    \Pr[|X - \mu| > t] \leq 2 \exp\left(- \frac{n t^2}{2R^2}\right).
    $$
\end{theorem}
%In particular, to get high probability constant-factor multiplicative concentration around the mean $\mu \geq 1$, it suffices to have $n = \Otil(\epsilon^{-2} R^2)$ many samples. Thus, in order to get an additive error of $O(1)$ with high probability, it suffices to have $n = \Otil(R^2)$ many samples. 

We will also need the following Freedman's inequality for martingale concentration.
\begin{theorem}[Freedman's inequality~\cite{freedman}]\label{thm:freedman}
    Let $X_1, X_2, \ldots, X_n$ be random variables adapted to a filtration $\mathcal F_0, \mathcal F_1, \ldots, \mathcal F_n$ that satisfy $\E[X_i \mid \mathcal F_{i-1}]=0$ and $|X_i|\leq R$. Let $S_j=\sum_{i=1}^j X_i$ and $V_j=\sum_{i=1}^j\E[X_i^2 \mid \mathcal F_{i-1}]$. Then for all $s,v>0$,
    \[ 
    \Pr\left[\exists\,j\leq n: S_j\geq s \text{ and } V_j\leq v\right]
    \leq \exp\left(-\frac{s^2}{2(v+Rs/3)}\right).
    \]
\end{theorem}

%\begin{lemma}[(Matrix) Bernstein %\cite{tropp2012user}]
%\label{lma:bernstein}
%Let $X_1,\ldots,X_n$ be independent random symmetric matrices
%in $\mathbb R^{d \times d}$ satisfying, for every $i$,
%\[
 %   \E[X_i]=0,
  %  \qquad
  %  \|X_i\|_2\le R \quad\text{almost surely},
%\]
%where $R>0$ and $\|\cdot\|_2$ denotes the spectral norm. Define
%%   \sigma^2
  %  :=\left\|\sum_{i=1}^n \E[X_i^2]\right\|_2.
%\]
%Then, for every $t>0$,
%\[
 %   \Pr\left[
  %      \left\|\sum_{i=1}^n X_i\right\|_2\ge t
   % \right]
    %\le
    %2d\exp\left(
     %   -\frac{t^2}{2\sigma^2+\frac{2}{3}Rt}
    %\right).
%\]
%\end{lemma}

\section{Maintaining a Terminal Robust Set}\label{sec:stable_terminals}
Our main insight and technical contribution is to introduce the following notion of a terminal set that facilitates low-recourse spectral sparsification of dense approximate Schur complements, and to show how to compute it very efficiently. In \Cref{sec:hierarchy}, we show how careful combination of existing techniques can reduce the problem of our main \Cref{thm:main} to this problem. 

%\mprobst{That is quite a stretch, nothing is straightforward :) ... how about, we show that existing techniques can reduce the problem of our main theorem to this problem...}

\terminalRobustSC*

We will prove this theorem as follows. First, we will start by showing how we can initially compute a set $T$ which is not only a $k$-hitting set, but furthermore has the property of bounding the expected insertion cost of any vertex by $O(1)$. To be precise, we define, for any terminal set $T$, the cost function
$$
f_T(v) = \begin{cases}
    \ell^G_{T\cup\setof{v}}(v), & v\notin T,\\
    0, & v\in T.
\end{cases}.
$$
So, for a vertex $v \in T$, we naturally set the insertion cost to $0$, while for any other vertex, the insertion cost is given by the leverage degree of $v$ in the graph $\SC(G, T \cup \setof{v})$. Our terminal set then initially satisfies for every $v \in V$ that
\begin{equation}
\E[f_T(v)] = O(1). \label{eq:lev_insertion_bound}
\end{equation}
This already seems like a very useful statement. Unfortunately, new vertex insertions can deteriorate this property. To be precise, a direct worst-case bound for the terminal set  $T \cup \setof{v_1, v_2, \ldots, v_t}$ is only
$$
\E [f_{T \cup \setof{v_1, v_2, \ldots, v_t}}(v)] = O(t),
$$
which would only yield a bound of $\Otil((m/k)^2)$ in leverage degree insertion mass instead of our goal of $\Otil(m/k)$.

Thus, our next algorithmic task will be to show how, given the initial set $T$ and a batch of new insertions $v_1, v_2, \ldots, v_t$, we can construct a new set $T'$ containing $T$ and $v_1, v_2, \ldots, v_t$, and which preserves the bound from \Cref{eq:lev_insertion_bound}. This of course is trivial by setting $T' = V$, so we further require that $|T' \setminus T| \leq \Otil(t)$, i.e., that the amount by which $|T'|$ is larger than $|T|$ is (roughly) proportional to the size of the update $B$.

We then conclude by showing how to combine the initialization guarantee together with a procedure that can handle single batches of vertices, as described above, to prove the full \Cref{thm:dynamicterminals}. We will do this by employing rather standard batching scheme ideas from the dynamic graph algorithms literature, although we will require one more structural insight about the composability of terminal sets (\Cref{lma:batch_terminal_composability}). 

Having outlined our proof strategy, we finish this section by formally stating the single batch theorem, which we will prove in \Cref{sec:init_terminal} and \Cref{sec:update_batch_terminal}. Using the theorem below, we show how to prove \Cref{thm:dynamicterminals} in \Cref{sec:reduction_batch}.

\begin{theorem}\label{thm:batch_terminals}
    Let $G = (V, E, c)$ be a graph with (quasi-)polynomially bounded capacity ratio. Then, there exists an algorithm that computes a $k$-hitting set $T \subseteq V$ with $|T| = \Otil(m/k)$ such that for every $v \in V$:
    $$
    \E [f_T(v)] = O(1).
    $$
    Furthermore, the data structure supports an operation: 
    $$\textsc{InsertVertices}(B),$$ where $B \subseteq V$. A call to this operation produces a new set $B \subseteq D \subseteq V$ satisfying
    \begin{enumerate}
        \item $|D| \leq 2 \cdot |B|$, and 
        \item For every $v \in V$: 
        $\E[f_{T \cup D}(v)] = O(1)$.
    \end{enumerate}
    The algorithm takes initialization time $\Otil(m \cdot \poly(k))$, and each call to $\textsc{InsertVertices}(B)$ runs in time $\Otil(|B| \poly(k))$. The algorithm is correct with high probability.
\end{theorem}
We emphasize that the batches in the above data structure are decoupled. That is, over multiple calls to $\textsc{InsertVertices}$ with batches $B_1, B_2, \ldots, B_k$, the sets $D_1, D_2, \ldots, D_k$ produced by the individual calls to the data structure \emph{do not satisfy} that $\E[f_{T \cup D_1 \cup D_2 \cup \ldots \cup D_k}(v)] = O(1)$. We show in \Cref{sec:reduction_batch} that the weaker single batch guarantee from the above theorem suffices for our purposes.

\subsection{Initialization}\label{sec:init_terminal}
In this section, we show how to initialize the data structure from \Cref{thm:batch_terminals}. The main idea is to use the Multiplicative Weights Update framework to turn a collection of terminal sets $(Q_i)$ that are each good with respect to some specific distribution into a collection that is good in the worst-case. We will prove the following theorem:

%To start, remember that we defined, for a nonempty terminal set $Q \subseteq V$:
%$$
%f_Q(v):=
%\begin{cases}
    %\ell^G_{Q\cup\setof{v}}(v), & v\notin Q,\\
    %0, & v\in Q.
%\end{cases}\gernot{already exists above}
%$$
%One should interpret $f_Q(v)$ as the cost of inserting $v$ into $Q$, where a vertex that is already a terminal has cost zero. 

\begin{theorem}\label{thm:init_terminals}
    We can compute a sequence of sets $(Q_1,Q_2,\ldots,Q_s)$ where $s=\Otil(k^4)$ such that for every $v\in V$,
    $$
    \frac1s\sum_{i=1}^s f_{Q_i}(v)\leq O(1).
    $$
    With high probability, the sets all contain a common $k$-hitting set $S_0$ and satisfy $|Q_i|\leq 2|S_0|=\Otil(m/k)$. The algorithm takes time $\Otil(m \cdot \poly(k))$.
\end{theorem}
Note that, in particular, choosing a uniformly random index $I\in\setof{1,\ldots,s}$ independently after constructing the sequence gives
$$
\E[f_{Q_I}(v)]=\frac1s\sum_{i=1}^s f_{Q_i}(v)=O(1),
$$
which is the initialization guarantee from \Cref{thm:batch_terminals}. 

We state the theorem in terms of the sequence $(Q_1, Q_2, \ldots, Q_s)$ because the implementation of the $\textsc{InsertVertices}(B)$ operation will internally use all of these sets, not just the sampled set $Q_I$ (this is in order to guarantee independence of the produced update set $T' \setminus T$ from the initially computed base-line set $T$).

We will prove the statement using the Multiplicative Weights Update method (MWU), which we summarize in the theorem below.

\begin{lemma}[Multiplicative Weights \cite{arora2012multiplicative}]
\label{lma:standard-mwu}
Let $V$ be a set of $n$ coordinates, let $T\geq1$, and let $\rho>0$.
Initialize $w_0(v)=1$ for every $v\in V$.
In each round $t$, define
\[
    p_t(v):=\frac{w_{t-1}(v)}{\sum_u w_{t-1}(u)},
\]
and choose a feedback vector $g_t\in\mathbb R^V$ satisfying
\[
    |g_t(v)|\leq\rho\quad\text{for every }v,
    \qquad
    \sum_v p_t(v)g_t(v)\leq\alpha.
\]
For $0<\eta\leq1/(2\rho)$, update
\[
    w_t(v):=w_{t-1}(v)\exp\bigl(\eta g_t(v)\bigr).
\]
Then, simultaneously for every $v\in V$,
\[
    \frac1T\sum_{t=1}^T g_t(v)
    \leq
    \alpha+\eta\rho^2+\frac{\log n}{\eta T}.
\]
\end{lemma}
The quantity $\rho$ in the above theorem usually is referred to as the \emph{width} of the MWU instance, and the quantity $\alpha$ as the oracle guarantee. Choosing $\eta = \Theta(1/\rho^2)$ and $T = \Theta(\rho^2 \log n)$ yields a bound of $\frac1T\sum_{t=1}^T g_t(v) \leq \alpha + O(1)$.

Before we formally prove the theorem, let us briefly sketch how the MWU application will work. First, we will construct a hitting set $S_0$ of size $|S_0| = \Otil(m/k)$ using \Cref{lma:alg_hitting_set}. Next, we show that given any distribution $p_t$ on the vertex set $V$, we can, with high probability, find a set $S_0 \subseteq Q_t$ that satisfies $|Q_t| \leq 2 |S_0|$ as well as 
$$
\sum_{v \in V} p_t(v) f_{Q_t}(v) \leq 8.
$$
This is precisely the oracle guarantee one needs in an MWU. Then, to bound the number of iterations, we need to also show that the \emph{width} of the MWU is bounded, which in this case is given by a bound on $|f_{Q}(v)|$, for every $v$ and every possible terminal set $Q \supseteq S_0$. Fortunately, here we can simply use \Cref{lma:k_bound_ld}, which bounds the width as $\rho = \Otil(k^2)$ because of the $k$-hitting set property of $S_0$. Finally, in order to implement the MWU update of the probability vector, we also need to compute (estimates of) the values $f_{Q_t}(v)$ for every $v \in V$. To do this, we use the data structure from \Cref{thm:levdeg}.\footnote{For the initialization, a leverage degree query data structure that works against an oblivious adversary would actually be fine. However, in \Cref{sec:update_batch_terminal} we will see why we need a data structure that works against adaptive adversaries.} 

\paragraph{Average Case Guarantee \& Bound on Width.}
We now formally treat the claims. First, we construct a nonempty $k$-hitting set $S_0$ of size $\Otil(m/k)$ using \Cref{lma:alg_hitting_set}, and initialize the data structure from \Cref{thm:levdeg} with $S_0$. Let $\rho$ be chosen large enough from \Cref{lma:k_bound_ld}, so that
\begin{equation}\label{eq:init_width}
    0\leq f_Q(v)\leq \rho=\Otil(k^2)
    \qquad\text{for every }Q\supseteq S_0\text{ and }v\in V.
\end{equation}
We use the leverage-degree oracle (\Cref{thm:levdeg}) with accuracy $\epsilon =1/10\rho \leq 1$,\footnote{In this section, we only require accuracy of factor $2$, however, in \Cref{sec:update_batch_terminal}, we will need this higher accuracy. Fortunately, the accuracy introduces only $\Otil(\poly(k))$ factors in the runtime of the oracle.} so that a query for $v\notin Q$ returns
\begin{equation}\label{eq:init_oracle}
    f_Q(v)\leq\hat f_Q(v)\leq2f_Q(v).
\end{equation}

Next, the following lemma supplies the average-cost guarantee that we will need for any current MWU distribution. 

\begin{lemma}\label{lma:init_average}
    Let $S\neq\emptyset$, let $r=|S|$, and let $p$ be any probability distribution on $V$. Sample $X_1,\ldots,X_r$ independently from $p$ and put $Q=S\cup\setof{X_1,\ldots,X_r}$. Then $|Q|\leq2r$ and
    $$
    \E_Q\left[\sum_{v\in V}p(v)f_Q(v)\right]\leq4.
    $$
\end{lemma}
\begin{proof}
    Draw one additional independent sample $X_0\sim p$ and let
    $$
    A=S\cup\setof{X_0,X_1,\ldots,X_r},\qquad
    Q_{-i}=S\cup\setof{X_j:0\leq j\leq r,\ j\neq i}.
    $$
    If $X_i$ belongs to $S$ or appears among the other samples, then $f_{Q_{-i}}(X_i)=0$. Otherwise, inserting $X_i$ gives the common terminal set $A$, so $f_{Q_{-i}}(X_i)=\ell^G_A(X_i)$. Every vertex is counted at most once. By Foster's identity (\Cref{lma:foster}),
    $$
    \sum_{i=0}^r f_{Q_{-i}}(X_i)
    \leq\sum_{v\in A}\ell^G_A(v)
    =2(|A|-1)\leq4r.
    $$
    The $r+1$ terms have the same expectation by symmetry. Also, $X_0$ is independent of $Q_{-0}$, whose distribution is that of $Q$. Hence
    $$
    \E_Q\left[\sum_vp(v)f_Q(v)\right]
    =\E[f_{Q_{-0}}(X_0)]
    \leq\frac{4r}{r+1}\leq4.
    $$
\end{proof}
\begin{remark}\label{rmk:general_mwu}
    Note that the above lemma is remarkably general, as the proof of it only needed that $\sum_{v \in A} \ell_A^G(v) \leq O(|A|)$. Thus, for any function $f$ on the vertex set $A$ of a graph that always satisfies $\sum_v f(v) = \Otil(|A|)$ one could prove a similar lemma.
\end{remark}

%\mprobst{Why not use expectation in the MWU, i.e. some stochastic MWU. } \gernot{I found it that there are too many expectations but lets talk abt this}
\begin{lemma}\label{lma:mwu_candidate}
    Given a $k$-hitting set $S_0$ and a probability distribution $p$ on $V$, we can w.h.p compute a set $Q \supseteq S_0$ satisfying $|Q| \leq 2 |S_0|$ and estimates $f_Q(v) \leq \hat{f}_Q(v) \leq 2 f_Q(v)$ such that
    $$
    \sum_{v \in V} p(v) \hat{f}_Q(v) \leq 16.
    $$
\end{lemma}
\begin{proof}
    Independently sample sets $Q_1, Q_2, \ldots, Q_i$, with $i = O(\log n)$, as specified in \Cref{lma:init_average}. By an application of Markov's inequality as well as a Chernoff bound, there will, with high probability, exist an index $j \in [i]$ for which
    $$
    \sum_{v \in V} p(v) f_{Q_j}(v) \leq 8.
    $$
    We simply use the leverage degree oracle from \Cref{thm:levdeg} to compute estimates $\hat{f}_{Q_j}(v)$ for every $v \in V$ which satisfy $f_{Q_j}(v) \leq \hat{f}_{Q_j}(v) \leq 2 f_{Q_j}(v)$, and then return the set $Q_I$, where
    $$
    I := \arg \min_{j \in [i]} \sum_{v \in V} p(v) \hat{f}_{Q_j}(v).
    $$
    The runtime of the algorithm is dominated by $O(\log n)$ initialization and $O(n \log n)$ query calls of the data structure from \Cref{thm:levdeg}, which we can bound by $\Otil(m \cdot \poly(k))$.
\end{proof}
We will use the above theorem as our MWU oracle. 

\paragraph{The MWU algorithm.}
\begin{algorithm}[t]
\caption{Initialization MWU}
\begin{algorithmic}[1]\label{alg:init_mwu}
\Require Initial terminal set $S_0$
\Ensure Retained candidate sets $Q_1,\ldots,Q_s$

\State Initialize $w_0(v)\gets 1$ for every $v\in V$.
\State Choose $\eta=\Theta(\rho^{-2})$ with a sufficiently small constant.
\State Set $s=O(\rho^2\log n)=\Otil(k^4)$.

\For{$i=1,\ldots,s$}
    \State Let
    \[
        p_i(v)\gets
        \frac{w_{i-1}(v)}
        {\sum_{u\in V} w_{i-1}(u)}.
    \]
\State Use \Cref{lma:mwu_candidate} with distribution $p_i$ to get a set $Q_i$ and estimates $\hat f_{Q_i}(v)$.
    \For{$v\in V$}
        \If{$v\in Q_i$}
            \State $z_i(v)\gets 0$.
        \Else
            \State $z_i(v)\gets \hat f_{Q_i}(v)$.
        \EndIf
    \State $w_i(v)\gets
        w_{i-1}(v)\cdot \exp(\eta z_i(v)\bigr).$
    \EndFor
\EndFor

\State \Return $(Q_1,\ldots,Q_s)$.
\end{algorithmic}
\end{algorithm}

\paragraph{Proof of \Cref{thm:init_terminals}.}
We show that \Cref{alg:init_mwu} implements \Cref{thm:init_terminals} correctly. Note that the run-time is clearly dominated by $s = \Otil(k^4)$ many calls to \Cref{lma:mwu_candidate}, each of which costs $\Otil(m \poly(k))$, so that indeed the total run-time of the initialization procedure can be bounded by $\Otil(m \poly(k))$. 

It remains to show correctness. To do so, we want to apply the standard MWU correctness guarantees from \Cref{lma:standard-mwu}. As we have already argued before, we have that $|z_i(v)| = 0$ for $v \in S_0$, and for $v \not \in S_0$, we have that $|z_i(v)| \leq \hat{f}_i(v) \leq 2 \ell^G_{Q_i \cup \setof{v}}(v) \leq 2 \rho$ by \Cref{lma:k_bound_ld}. Together with the guarantees from \Cref{lma:init_average}, we thus have parameter bounds of $\rho = \Otil(k^2)$ and $\alpha = O(1)$ in \Cref{lma:standard-mwu}, from which it follows that, by choosing $\eta=\Theta(\rho^{-2})$ and $s = O(\rho^2 \log n)$ it holds for every fixed $v \in V$ that
\begin{align*}
    \frac1s\sum_{i=1}^s f_{Q_i}(v)
    &\leq\frac1s\sum_{i=1}^s z_i(v)\\
    &\leq 16+18\eta \rho^2+\frac{\log n}{\eta s}
    =O(1).
\end{align*}
This finishes the proof of \Cref{thm:init_terminals}.

\subsection{Single Batch Update}\label{sec:update_batch_terminal}
In this section, we will prove the second part of \Cref{thm:batch_terminals}. That is, we show how to implement the $\textsc{InsertVertices}(B)$ operation from the theorem. Formally, we prove the following theorem.

\begin{theorem}
\label{thm:stable_single_batch}
Let $S_0$ be a $k$-hitting set, and let $Q_1,\ldots,Q_s \supseteq S_0$, where $s=\Otil(\poly(k))$. Assume access to the leverage-degree query data structure from
\Cref{thm:levdeg}, initialized with respect to $S_0$.

Then, given a set $B\subseteq V$, there is a randomized algorithm that in time $\Otil\bigl(|B|\poly(k)\bigr)$ returns a set $D\subseteq V$ such that
\[
    B \subseteq D,
    \qquad
    |D|\leq 2|B|,
\]
and, for every fixed vertex $v\in V$,
\[
    \E\left[
        \frac1s\sum_{i=1}^s f_{Q_i\cup D}(v)
    \right]
    \leq
    \frac1s\sum_{i=1}^s f_{Q_i}(v)
    +O(1).
\]
The expectation is only over the randomness used by the batch algorithm.
\end{theorem}
Similar to before, we will sample the set $D$ from a distribution computed by an application of the MWU framework. That is, we will actually compute sets $D_1, D_2, \ldots, D_l$, all satisfying $B \subseteq D_j$ and $|D_j| \leq 2 |B|$, such that \begin{align}    
\frac{1}{l}\sum_{j=1}^l \frac{1}{s} \sum_{i=1}^s f_{Q_i \cup D_j}(v) \leq \frac{1}{s} \sum_{i=1}^s f_{Q_i}(v) + O(1), \label{eq:goal1_batch}
\end{align}
and our final output $D$ will simply be $D_J$, where $J$ is a uniformly random index from the set $\setof{1, 2, \ldots, l}$.

So let us start by specifying what exactly the cost vector of the given MWU is. For a set $D \subseteq V$, we define the vector 
\[
    g_Q(v; D)
    =
    \begin{cases}
        f_{Q\cup D}(v)-f_Q(v), & v\notin Q\cup D,\\
        0, & v\in Q\cup D,
    \end{cases},
\]
i.e., we will pay $0$ for a vertex $v$ which already is contained in $Q \cup D$, and we pay its difference to the old terminal set otherwise. Note that $f_{Q \cup D}(v) - f_Q(v)$ may be negative; this is intended. We can now re-write our goal from \Cref{eq:goal1_batch} as
\begin{align}
\frac{1}{l} \sum_{j=1}^l \bar{g}_{D_j}(v) \leq O(1), \quad \text{where } \bar{g}_{D}(v) := \frac{1}{s}\sum_{i=1}^s g_{Q_i}(v; D).
\label{eq:goal2_batch}
\end{align}

Note that for any set $D$ and any of the $Q_i$, we automatically have that $|g_{Q_i}(v; D)| \leq \rho = \Otil(k^2)$, again due to the fact that $S_0 \subseteq Q_i$ and \Cref{lma:k_bound_ld}. So any set $D$ automatically gives us a low-width MWU feedback vector $\bar{g}_{D}$. In order to apply MWU, it thus suffices to show how to compute, for any distribution $p$ on $V$, a terminal set $D$ satisfying
$$
\sum_{v \in V} p(v) \bar{g}_D(v) \leq O(1).
$$
We will show how to implement such an oracle in \Cref{lma:mwu_candidate_batch}. This will be enough to in principle solve the batch-update problem. However, in order to also implement the MWU efficiently in total time $\Otil(|B|\poly(k))$, we will have to solve an additional problem: in order to even compute (an approximation of) the feedback vector $\bar{g}_D$, we need to compute estimates of $f_{Q_i \cup D}(v)$ for \emph{every} vertex in $V$, which would already yield a running time of $\Omega(|V|)$ per iteration, way larger than our final goal of $\Otil(|B| \poly(k))$. 

We will solve this issue by computing sparse random feedback vectors, show that they have small variance independent of $|B|$, and then show that this suffices to implement a slightly adapted MWU version (\Cref{lma:stochastic-mwu}) efficiently.

\paragraph{Average Case Guarantee \& Bound on Width.}
%\mprobst{$E$ is edges; can we find another name? $A, C, Z$?}
We start with the following lemma, which shows that after adding a set of size $|F|$, the total increase in leverage mass averaged over all vertices in $F$ is at most $2(|F|-1)$.

\begin{lemma}
\label{lem:positive-increment}
Let $Q\neq\emptyset$ and let $F\subseteq V\setminus Q$ be nonempty. Then
\[
    \sum_{x\in F}
    \left[
        \ell^G_{Q\cup F}(x)-\ell^G_{Q\cup\{x\}}(x)
    \right]_+
    \le 2(|F|-1).
\]
\end{lemma}
\begin{proof}
    We have
    \begin{align*}
        & \sum_{x\in F}
    \left[
        \ell^G_{Q\cup F}(x)-\ell^G_{Q\cup\{x\}}(x)
    \right]_+ \\
    & = \sum_{x \in F}\left[
        \sum_{v \in Q \cup F} c^{\SC(G, Q \cup F)}(x, v) \Reff(x, v) - \sum_{v \in Q } c^{\SC(G, Q \cup \setof{x})}(x, v) \Reff(x, v)\right]_+ \\
        & \leq \sum_{x \in F} \sum_{v \in F} c^{\SC(G, Q \cup F)}(x, v) \Reff(x, v) \\
        & \leq \sum_{x \in F} \sum_{v \in F} c^{\SC(G, F)}(x, v) \Reff(x, v) = \sum_{x \in F} \ell_F^G(x) = 2(|F|-1),
    \end{align*}
    where the first and second inequality follow from standard facts for Schur complements (see \Cref{fact:schurComplementPreservesQuadraticform}), and the last equality was Foster's identity (\Cref{fact:foster} in \Cref{lma:foster}).
\end{proof}
This lemma will power this section just as Foster's Identity powered the initialization MWU. 

Using this lemma, we can now prove the following.
\begin{lemma}
\label{lma:batch-average}
Let $Q\neq\emptyset$, let $S\subseteq V$ with $|S|=r\ge 1$, and let
$p$ be any probability distribution on $V$. Sample
$X_1,\ldots,X_r\stackrel{\mathrm{i.i.d.}}{\sim}p$ and let $D := S\cup\{X_1,\ldots,X_r\}$.
Then we have
\[
    \E_D\left[\sum_{v\in V}p(v) [g_Q(v;D)]_+\right]
    \le 4.
\]
\end{lemma}
\begin{proof}
    Draw one additional independent sample $X_0\sim p$ and let
    $$
    A=Q\cup S\cup\setof{X_0,X_1,\ldots,X_r},\qquad
    D_{-i}=S\cup\setof{X_j:0\leq j\leq r,\ j\neq i}.
    $$
    If $X_i$ belongs to $Q\cup D_{-i}$, then $g_Q(X_i;D_{-i})=0$. Otherwise,
    adding $X_i$ gives the common terminal set $A$, and hence
    $$
    g_Q(X_i;D_{-i})
    =
    \ell^G_A(X_i)-\ell^G_{Q\cup\setof{X_i}}(X_i).
    $$
    Moreover, every vertex is counted at most once among the nonzero terms.
    Therefore, letting $F=A\setminus Q$, \Cref{lem:positive-increment} gives
    $$
    \sum_{i=0}^r [g_Q(X_i;D_{-i})]_+
    \leq
    \sum_{x\in F}
    \left[
        \ell^G_{Q\cup F}(x)-\ell^G_{Q\cup\setof{x}}(x)
    \right]_+
    \leq
    2(|F|-1)
    \leq 4r.
    $$

    The $r+1$ terms have the same expectation by symmetry. Also, $X_0$ is
    independent of $D_{-0}$, whose distribution is that of $D$. Hence
    $$
    \E_D\left[\sum_{v\in V}p(v)[g_Q(v;D)]_+\right]
    =
    \E\left[[g_Q(X_0;D_{-0})]_+\right]
    \leq
    \frac{4r}{r+1}
    \leq4.
    $$
\end{proof}

This is the batch analogue to \Cref{lma:init_average} from the initialization. 

We next show how to turn this expectation statement into an algorithm that computes a good set with high probability. As in \Cref{lma:mwu_candidate}, this will be done by sampling $O(\log n)$ terminal sets and computing an approximate best one by using the approximate leverage degree data structure from \Cref{thm:levdeg}. However, we cannot afford to compute estimates to $g_Q(D; v)$ for every $v \in V$ as this would take time at least $\Omega(|V|)$, much larger than the budget of $\Otil(|B| \poly(k))$ that we are allowed to afford. We overcome this issue by using additional random sampling to estimate the sum.

\begin{lemma}\label{lma:mwu_candidate_batch}
    Given any $B \subseteq V$ and any distribution $p$ on $V$, we can compute in time $\Otil(|B|+\poly(k))$ w.h.p a set $D$ satisfying $B \subseteq D$, $|D| \leq 2|B|$, such that 
    $$
    \sum_{v \in V} p(v) \left( \frac{1}{s} \sum_{i=1}^s g_{Q_i}(v; D)\right) \leq O(1).
    $$
\end{lemma}
\begin{proof}
Remember that $\bar g_D(v) =\frac1s\sum_{i=1}^s g_{Q_i}(v;D)$.
\Cref{lma:batch-average} gives
\[
    \E_D\!\left[\sum_v p(v)[g_Q(v;D)]_+\right]\le 4
\]
for every fixed $Q$. Averaging over $Q_1,\ldots,Q_s$ and using
$[\bar g_D(v)]_+\le s^{-1}\sum_i[g_{Q_i}(v;D)]_+$ yields
\[
    \E_D\!\left[\sum_v p(v)[\bar g_D(v)]_+\right]\le 4.
\]
Since $\sum_v p(v) \bar g_D(v) \le\sum_v p(v)[\bar g_D(v)]_+$, Markov's inequality gives
$\Pr[\sum_v p(v)\bar g_D(v) \le 8]\ge1/2$. 

We therefore generate $R=\Theta(\log n)$ independent candidates
$D_1,\ldots,D_R$, each obtained by adding $|B|$ independent samples
from $p$ to $B$. Thus $B\subseteq D_j$ and $|D_j|\le2|B|$, and w.h.p. at
least one candidate satisfies $\sum_v p(v)\bar g_{D_j}(v) \le8$.

It remains to identify such a candidate in time $\Otil(\poly(k))$, and, in particular without scanning all $\Omega(n)$ vertices. To do so, let us for each $D_j$ draw $\gamma=\Theta(\rho^2\log n)$ fresh samples $v_1,\ldots,v_{\gamma}\sim p$, where $|\bar g_D(v)|\le\rho=\Otil(k^2)$, and estimate
\[
    \sum_v p(v)\bar g_{D_j}(v)=\E_{v\sim p}[\bar g_{D_j}(v)]
\]
We compute, for every sample $v_l$ and every $Q_i$, an estimate $\hat{g}_{Q_i}(v_l;D_j)$ by setting
$$
\hat{g}_{Q_i}(v_l;D_j) = \begin{cases}
        \hat{\ell}^G_{Q_i\cup D_j \cup \setof{v_l}}(v_l)-\hat{\ell}^G_{Q_i \cup \setof{v_l}}(v_l), & v_l \notin Q_i \cup D_j,\\
        0, & v_l \in Q_i \cup D_j,
    \end{cases},
$$
where the estimates $\hat{\ell}^G_{Q_i\cup D_j \cup \setof{v_l}}(v_l)$ and $\hat{\ell}^G_{Q_i \cup \setof{v_l}}(v_l)$ are obtained from the leverage degree query data structure (\Cref{thm:levdeg}) with error $\epsilon = 1/(10 \rho)$. As all queried leverage degrees can be bounded by $\rho$, we can thus conclude that $|\hat{g}_{Q_i}(v_l;D_j) - g_{Q_i}(v_l;D_j)| \leq 1/5$. 

We then let our estimators be
$$
\frac{1}{\gamma} \sum_{k = 1}^{\gamma} \frac{1}{s}\sum_{i=1}^s \hat{g}_{Q_i}(v_k; D_j).
$$

The estimators satisfy $|\E[\frac{1}{\gamma} \sum_{k = 1}^{\gamma} \frac{1}{s}\sum_{i=1}^s \hat{g}_{Q_i}(v_k; D_j)] - \sum_v p(v)\bar g_{D_j}(v)| \leq 1/5$. 

As $\frac{1}{\gamma} \sum_{k = 1}^{\gamma} \frac{1}{s}\sum_{i=1}^s \hat{g}_{Q_i}(v_k; D_j)$ consists of the average of $\gamma = \Theta(\rho^2 \log n)$ independent random variables that have absolute value bounded by $\rho$, we can apply Hoeffding's Inequality (\Cref{thm:hoeffding}) to conclude that $|\frac{1}{\gamma} \sum_{k = 1}^{\gamma} \frac{1}{s}\sum_{i=1}^s \hat{g}_{Q_i}(v_k; D_j) - \sum_v p(v)\bar g_{D_j}(v)| \leq 1/2$ with high probability. 

We can then simply return the candidate with minimum estimated value. The total work is dominated by sampling the sets $D_j$, which can be done in time $\Otil(|B|)$, as well as $\Otil(\poly(k))$ many calls to the leverage degree query data structure at accuracy $1/\Otil(k^2)$, the cost of which we can bound by $\Otil(\poly(k))$. 
\end{proof}

\paragraph{Stochastic MWU}
We have just shown how to implement the required oracle call of an MWU in time $\Otil(|B|\poly(k))$. Additionally, we know that the width of the MWU is bounded by $\rho = \Otil(k^2)$. However, note that just from this we do not yet have an algorithm that runs in time $\Otil(|B|\poly(k))$, as we still need in principle to compute the distribution $p_t$ used in the next round, and naively we need to update the sampling probability of every single vertex $v \in V$. 

Thus, to overcome this issue, we will compute sparse approximations of the gradients $\bar{g}_D(v)$ for every vertex $v \in V$, which will allow us to maintain an implicit representation of the distribution $p_t$ in just $\Otil(\poly(k))$ time per iteration. We state a version of the Multiplicative Weights Update framework which also allows such stochastic gradients.

\begin{lemma}[Stochastic Multiplicative Weights]
\label{lma:stochastic-mwu}
Let $V$ be a set of $n$ coordinates and let $T\ge1$.  Initialize
$w_0(v)=1$ for every $v\in V$.  At the beginning of round $t$, let
\[
    p_t(v)=\frac{w_{t-1}(v)}{\sum_u w_{t-1}(u)}.
\]
Choose a (stochastic) feedback vector $g_t\in\mathbb R^V$ satisfying
\[
    |g_t(v)|\leq\rho\quad\text{for every }v,
    \qquad
    \sum_v p_t(v)g_t(v)\leq\alpha.
\]

Let $\mathcal G_{t}$ contain all the random choices made before iteration $t$ as well as the random choices made to determine $g_t$. For every $v$, suppose the
algorithm generates (conditional on $\cG_{t}$) independent random variables
$Y_{t,1}(v),\ldots,Y_{t,N_t}(v)$ satisfying
\begin{align}
    |Y_{t,i}(v)|&\le \rho,
    \label{eq:stochastic-mwu-feedback-width}\\
    \left|
        \E\left[\sum_{i=1}^{N_t} Y_{t,i}(v)\mid \cG_t\right]-g_t(v)
    \right|&\le\delta,
    \label{eq:stochastic-mwu-bias}\\
    \sum_{i=1}^{N_t}\E[Y_{t,i}(v)^2\mid \cG_t]&\le \nu.
    \label{eq:stochastic-mwu-second}
\end{align}
Importantly, no independence between different coordinates $v$ is required.  For $\eta\le \frac{1}{2(\rho+\delta)}$ update 
\begin{equation}
    w_t(v)
    =
    w_{t-1}(v)
    \exp\left(\eta\sum_{i=1}^{N_t}Y_{t,i}(v)\right).
    \label{eq:stochastic-mwu-update}
\end{equation}
Then, for every $\gamma > 0$, with probability at least $1-\gamma$ for every fixed $v\in V$ simultaneously:
\begin{equation}
    \frac1T\sum_{t=1}^Tg_t(v)
    \le
    \alpha+2\delta
    +\eta\left(2\nu+(\rho+\delta)^2\right)
    +\frac{2\log(2n / \gamma)}{\eta T}.
    \label{eq:stochastic-mwu-conclusion}
\end{equation}
\end{lemma}

The above lemma follows from the standard MWU analysis together with classical martingale concentration arguments. The important feature for our application is that the error bound has no explicit dependence on \(N_t\), the number of random variables generated in each round. Instead, for fixed width and bias bounds, it depends on a bound on their total conditional second moment,
$\sum_{i=1}^{N_t}
\mathbb E[Y_{t,i}(v)^2\mid\mathcal G_t]$. Stochastic versions of mirror descent (of which MWU is a special case) with high probability guarantees can for example be found in \cite{stochastic_mirror_descent}. For completeness, we give a full proof of the lemma in \Cref{sec:mwu_proof}.

\paragraph{Sampling Stochastic Gradients}

We next show how to efficiently sample stochastic gradients that we can use inside the stochastic MWU framework. Our starting position is the formula, for $v \not \in Q_i \cup D$:
\begin{equation}\label{eq:batch_walk_identity}
    g_{Q_i}(D;v)
    =\sum_{x\in D}p_x(\tau_v<\tau_{Q_i})
        \left(2-\ell^G_{Q_i\cup D \cup\setof{v}}(x)\right)
\end{equation}
which follows directly from \Cref{eq:levdeg_block} in \Cref{lma:lev_transport}. Fix an MWU iteration $t$ and its candidate $D_t$. An (approximately) unbiased estimator of $\bar{g}_{D_t}(v)$ suggests itself as follows. First, recall that
\[
\bar g_{D_t}(v)=\frac1s\sum_{i=1}^s g_{Q_i}(D_t;v).
\]
For every $x \in D_t$, we start by independently sampling a uniformly random index $i_x \sim \textnormal{Unif}(\setof{1, 2, \ldots, s})$. Next, we start a standard random walk from $x$ until it first hits the set $Q_{i_x}$. Now define the random variables %\mprobst{Why not use $q$ here?}
\[
Y_{t, x}(v) := \begin{cases}
2-\hat{\ell}^G_{Q_{i_x}\cup D_t\cup\setof{v}}(x) & \text{if $v\notin Q_{i_x}\cup D_t$ was discovered in the random walk}  \\ 0 & \text{otherwise}.
\end{cases}
\]
Here, $\hat{\ell}^G_{Q_{i_x}\cup D_t\cup\setof{v}}(x)$ will be a $(1+1/\rho)$-approximate estimate of $\ell^G_{Q_{i_x}\cup D_t\cup\setof{v}}(x)$ supplied by the data structure from \Cref{thm:levdeg}. Finally, our estimator for $\bar{g}_{D_t}(v)$ is given by
\[
\sum_{x \in D_t} Y_{t, x}(v).
\]

In the next lemma, we show that indeed this estimator can be implemented to be a very good choice. 

\begin{lemma}\label{lma:mwu-guarantees}
    Let $\mathcal F_{t-1}$ be all the random choices of the MWU made before iteration $t$ starts, and let $\mathcal G_t$ additionally contain the randomness used to construct $g_t$. Then, conditional on $\mathcal G_t$, the variables $Y_{t,x}(v)$ are independent over $x\in D_t$ for each fixed $v$, and satisfy
    \begin{align*}
        |Y_{t,x}(v)|&\leq\rho,\\
        \left|\sum_{x\in D_t}\E[Y_{t,x}(v)\mid\mathcal G_t]-g_t(v)\right|&\leq\delta=O(1),\\
        \sum_{x\in D_t}\E[Y_{t,x}(v)^2\mid\mathcal G_t]&\leq\nu=O(\rho^2),
    \end{align*}
    where $g_t(v)=\bar g_{D_t}(v)$. Furthermore, the feedback has at most $\Otil(|B|k)$ nonzero entries in each iteration, i.e., $|\setof{(x, v): Y_{t, x}(v) \neq 0}| = \Otil(|B|k)$.
\end{lemma}
\begin{proof}
All expectations are conditional on $\mathcal G_t$, so $D_t$ is fixed. Independence follows from the use of separate choices of $i_x$, walks, and query randomness for every $x\in D_t$. The width bound follows, as discussed before, from \Cref{lma:k_bound_ld}. Finally, again due to the fact that each $Q_i$ contains a $k$-hitting set, each walk started at $x$ reports at most $\Otil(k)$ coordinates with high probability. As $|D_t|\leq2|B|$, this proves the claim on sparsity.

Before we proceed to bound the bias and the variance, it will be useful to prove that, for every $v \not \in Q_i \cup D_t$:
\begin{equation}
    \sum_{x \in D_t} p_x(\tau_v < \tau_{Q_i}) \ell^G_{Q_i\cup D_t\cup\setof{v}}(x) \leq 3 \rho.\label{eq:useful1}
\end{equation}
We prove this by using \Cref{eq:batch_walk_identity} as follows:
\begin{align*}
& \sum_{x \in D_t} p_x(\tau_v < \tau_{Q_i}) \ell^G_{Q_i\cup D_t\cup\setof{v}}(x) = 2\sum_{x \in D_t} p_x(\tau_v < \tau_{Q_i})-g_{Q_i}(D_t;v) \\
& \leq2 \sum_{x \in D_t} p_x(\tau_v < \tau_{Q_i}) +\ell^G_{Q_i\cup\setof{v}}(v) \leq 3 \rho,
\end{align*}
where in the last inequality we used that $Q_i$ is a $k$-hitting set and \Cref{lma:k_bound_ld} to bound the sum by $\rho$.

We can now proceed to bound the bias. For every fixed $x \in D_t$, we can write
$$
\E[Y_{t, x}(v)] = \frac{1}{s} \sum_{i\in [s]:v\notin Q_i\cup D_t} p_x(\tau_v<\tau_{Q_i})
        \left(2-\hat{\ell}^G_{Q_i\cup D_t\cup\setof{v}}(x)\right).
$$
Thus,
\begin{align*}
& \left|\sum_{x\in D_t}\E[Y_{t,x}(v)\mid\mathcal G_t]-g_t(v)\right| \leq \frac{1}{s} \sum_{i\in [s]:v\notin Q_i\cup D_t} \sum_{x \in D_t}p_x(\tau_v<\tau_{Q_i})
      \left|\ell^G_{Q_i\cup D_t \cup\setof{v}}(x)-\hat{\ell}^G_{Q_i\cup D_t \cup\setof{v}}(x)\right|  \\
& \leq \frac{1}{s} \sum_{i\in [s]:v\notin Q_i\cup D_t} \sum_{x \in D_t} \frac{1}{\rho}p_x(\tau_v<\tau_{Q_i})
      \ell^G_{Q_i\cup D_t \cup\setof{v}}(x) \stackrel{\textnormal{By } (\ref{eq:useful1})}{\leq} 3.
\end{align*}

For the second moment, we calculate:
\begin{align*}
    & \sum_{x\in D_t}\E[Y_{t,x}(v)^2] = \sum_{x\in D_t} \frac{1}{s} \sum_{i\in [s]:v\notin Q_i\cup D_t} p_x(\tau_v<\tau_{Q_i})
        \left|2-\hat{\ell}^G_{Q_i\cup D_t \cup\setof{v}}(x)\right|^2 \\
    & = \frac{1}{s} \sum_{i\in [s]:v\notin Q_i\cup D_t} \sum_{x\in D_t \setminus Q_i} p_x(\tau_v<\tau_{Q_i})
        \left|2-\hat{\ell}^G_{Q_i\cup D_t \cup\setof{v}}(x)\right|^2  \\
    & \leq \frac{4\rho}{s}\sum_{i\in [s]:v\notin Q_i\cup D_t} \sum_{x \in D_t \setminus Q_i}p_x(\tau_v<\tau_{Q_i}) \ell^G_{Q_i \cup D_t \cup \setof{v}}(x) \stackrel{\textnormal{By } (\ref{eq:useful1})}{\leq} 12 \rho^2.
\end{align*}
The first inequality follows from noting that $\ell^G_{Q_i \cup D \cup \setof{v}}(x) \leq \rho$ for every $x \not \in Q_i$, because $Q_i$ contains a $k$-hitting set and we can apply \Cref{lma:k_bound_ld}. We combined this with $\hat{\ell}^G_{Q_i \cup D_t \cup \setof{v}}(x) \leq 2 \ell^G_{Q_i \cup D_t \cup \setof{v}}(x)$. In the second equality, we also used that $p_x(\tau_v < \tau_{Q_i}) = 0$ for $x \in Q_i$, which allowed us to sum only over vertices $x \in D_t \setminus Q_i$. 
\end{proof}

\paragraph{Stochastic MWU for Batch Augmentation Algorithm.}
\begin{algorithm}[t]
\caption{Stochastic MWU for Batch Augmentation}
\label{alg:batch-mwu}
\begin{algorithmic}[1]
\Require Retained terminal sets $Q_1,\ldots,Q_s$, batch $B$, data structure from \Cref{thm:levdeg} pre-initialized.

\State Choose $\eta=\Theta(\rho^{-2})$ and
$l=O\!\left(\rho^2\log(2n)\right)=\Otil(\operatorname{poly}(k))$.

\State Initialize $w_0(v)\gets 1$ (implicitly) for every $v\in V$.

\For{$t=1,\ldots,l$}
    \State Form $p_t(v)\gets w_{t-1}(v)/\sum_{u\in V} w_{t-1}(u)$.
    \State Compute $D_t$ by applying \Cref{lma:mwu_candidate_batch} to $B$ and $p_t$.

    \For{each $x\in D_t$}
        \State Independently sample $i_x\sim\operatorname{Unif}(\{1,\ldots,s\})$.
        \State Initialize $Y_{t,x}(v)\gets 0$ (implicitly) for every $v\in V$.
        \State Independently run an ordinary random walk from $x$ until it hits $Q_{i_x}$.
        \For{each first-visited $v\notin Q_{i_x}\cup D_t$}
            \State
                $\hat\ell_{t,x}(v)
                \gets
                \textsc{LeverageDegree}_{1/\rho}
                \!\left(x,Q_{i_x}\cup D_t\cup\setof{v}\right)$
             (using \Cref{thm:levdeg}).
            \State
                $Y_{t,x}(v)
                \gets
                2-\hat\ell_{t,x}(v).$
        \EndFor
    \EndFor

    \State Update every coordinate by
    \Statex \hspace{\algorithmicindent}$\displaystyle
        w_t(v)\gets w_{t-1}(v) \cdot \exp\bigl(\eta \sum_{x\in D_t}Y_{t,x}(v)\bigr).
    $
\EndFor

\State \Return a uniformly random set from $D_1,\ldots,D_l$.
\end{algorithmic}
\end{algorithm}

\paragraph{Proof of \Cref{thm:stable_single_batch}.}
Fix the given terminal sets and initialized query data, and write
$\bar b(v):=s^{-1}\sum_{i=1}^s f_{Q_i}(v)$.
We analyze  \Cref{alg:batch-mwu}.

We first analyze the runtime. Each iteration computes a candidate using
\Cref{lma:mwu_candidate_batch} in time $\Otil(|B|\poly(k))$.
It then generates at most $|D_t|\leq2|B|$ walks, each visiting at
 most $\Otil(k)$ distinct vertices. By \Cref{lma:local_rw_sample}, the list of visited vertices of such a walk can be sampled in time $\Otil(\poly(k))$. Thus, there are at most $\Otil(|B|k)$ leverage
queries per iteration, at accuracy $1/\rho = 1/\Otil(k^2)$, each costing $\Otil(\poly(k))$ by \Cref{thm:levdeg}. It follows that each iteration takes time $\Otil(|B|\poly(k))$.
As there are $\Otil(\rho^2)=\Otil(\poly(k))$ iterations, this gives the claimed runtime.

We next analyze correctness. To do so, note that combining \Cref{lma:mwu-guarantees} with \Cref{lma:stochastic-mwu} proves that, with high probability, it holds that simultaneously for every $v$
\[
    \frac1l\sum_{t=1}^l\bar g_{D_t}(v)
    \leq
    10+2\delta+O(\eta\rho^2)
    +O\left(\frac{\log(2n)}{\eta l}\right)
    =O(1).
\]

By the definition of the feedback,
\[
    \frac1s\sum_{i=1}^s f_{Q_i\cup D_t}(v)
    =
    \vecone_{\{v\notin D_t\}}\bar b(v)+\bar g_{D_t}(v)
    \leq \bar b(v)+\bar g_{D_t}(v).
\]
As the final set $D$ that is returned is sampled uniformly at random from all candidates, we can conclude that
\[
    \E_D\left[\frac1s\sum_{i=1}^s f_{Q_i\cup D}(v)\right]
    \leq \bar b(v)+\frac1l\sum_{t=1}^l\bar g_{D_t}(v) \leq \bar b(v) + O(1).
\]
Finally, every candidate contains $B$ and has size at most $2|B|$,
so these properties also hold for the returned set $D$. \qed

\paragraph{Proof of \Cref{thm:batch_terminals}}
Use \Cref{thm:init_terminals} to construct the retained family
$Q_1,\ldots,Q_s$ containing the common hitting set $S_0$.
Initialize the shared leverage-degree query data at relative accuracy
$\Theta(1/\rho)$, which also suffices for the constant-accuracy
initialization queries. The total initialization time remains
$\Otil(m\poly(k))$.

Choose an independent uniform index $I\in\setof{1,\ldots,s}$ and
initially return $T:=Q_I$. Write
$\bar b(v):=s^{-1}\sum_{i=1}^s f_{Q_i}(v)$.
By \Cref{thm:init_terminals}, $\bar b(v)=O(1)$ for every $v$.
Since $T\supseteq S_0$, it is a $k$-hitting set, and
\[
    \E_I[f_T(v)]=\bar b(v)=O(1).
\]

For a batch $B$, invoke \Cref{thm:stable_single_batch} with the collection $(Q_1, Q_2, \ldots, Q_s)$ to compute the set $D$ and return it. Each call uses the same initialized data structure from \Cref{thm:levdeg}, but is independent of the randomly sampled index $I$ as well as independent of the outputs of previous calls.
For a batch fixed independently of $I$, the list $D$ is therefore
independent of $I$ conditional on shared initialization randomness. Hence for $T' = T \cup D$
\[
    \E_{I,D}[f_{T'}(v)]
    =
    \E_D\left[\frac1s\sum_{i=1}^s f_{Q_i\cup D}(v)\right]
    \leq \bar b(v)+O(1)
    =O(1).
\]
Moreover, $B\subseteq D$ and $|D|\leq2|B|$, so
$B\cup T\subseteq T'$ and $|T'\setminus T|\leq2|B|$. Each call takes expected
time $\Otil(|B|\poly(k))$ by the runtime guarantees from \Cref{thm:stable_single_batch}. \qed

\subsection{Reduction to Single Batch \& Proof of \Cref{thm:dynamicterminals}}\label{sec:reduction_batch}
In this section, we show how we can reduce in a rather straightforward manner \Cref{thm:dynamicterminals} to \Cref{thm:init_terminals,thm:batch_terminals}. We will need the following lemma about how terminal sets compose. 

\begin{lemma}\label{lma:batch_terminal_composability}
    Let $G$ be a graph, $T_1, T_2, \ldots, T_k \subseteq V$. Then for any $v \in V$:
    $$
    \ell^G_{T_1 \cup T_2 \cup \ldots \cup T_k \cup \setof{v}}(v) \leq \sum_{i=1}^k \ell^G_{T_i \cup \setof{v}}(v)
    $$
\end{lemma}
\begin{proof}
    Fix $v \in V$. Let $T = T_1 \cup T_2 \cup \ldots \cup T_k $. Then for any pair $(v, u)$, and any $i$, we have by \Cref{fact:schurComplementPreservesQuadraticform}
    $$
    c^{SC(G, T \cup \setof{v})}(v, u) \leq c^{SC(G, T_i \cup \setof{v})}(v, u).
    $$
    Consequently, 
    \begin{align*}
        \ell^G_{T \cup \setof{v}}(v) = \sum_{u \in T} c^{SC(G, T \cup \setof{v})}(v, u) \Reff(v, u) \leq \sum_{i=1}^k \sum_{u \in T_i} c^{SC(G, T_i \cup \setof{v})}(v, u) \Reff(v, u) = \sum_{i=1}^k \ell^G_{T_i \cup \setof{v}}(v).
    \end{align*}
\end{proof}

Given this lemma and \Cref{thm:batch_terminals}, we can now prove the main theorem.

\begin{algorithm}[t]
\caption{Maintain Stable Terminals}
\label{alg:stable-terminals}
\begin{algorithmic}[1]

\Procedure{Init}{$G,k$}
    \State $L\gets O(\log n)$.
    \State Initialize Data Structure from \Cref{thm:batch_terminals} with parameter $k$. 
    \State Let $T^{(0)}$ be the initial set from \Cref{thm:batch_terminals}.
    \State $D_0, D_1, \ldots, D_L \gets \emptyset$; $B_0, B_1, \ldots, B_L \gets \emptyset$.
\EndProcedure

\Statex
\Procedure{Update}{$v_t$}
    \State $j\gets\max\{i\in\{0,\ldots,L\}:2^i\mid t\}$.
    \State $B\gets\{v_t\}\cup\bigcup_{i=0}^{j-1}B_i$.
    \State $D \gets \textsc{InsertVertices}(B)$. \Comment{Operation from \Cref{thm:batch_terminals}}
    \For{$i=0,\ldots,j$}
        \State $B_i\gets\emptyset$; $D_i\gets\emptyset$.
    \EndFor
    \State $(B_j,D_j)\gets(B,D)$.
    \State \Return $T^{(t)} = T^{(0)}\cup\bigcup_{i=0}^{L} D_i$.
\EndProcedure
\end{algorithmic}
\end{algorithm}

\begin{proof}[Proof of \Cref{thm:dynamicterminals}]
We show that a standard batching scheme turns the batch updates from \Cref{thm:batch_terminals} into a full proof of \Cref{thm:dynamicterminals}. See \Cref{alg:stable-terminals} for pseudo code. 

Let $L=O(\log n)$. We maintain buckets
$(B_i,D_i)$, indexed by $i=0,\ldots,L$, initially empty. Once the $t$'th vertex $v_t$ has to be processed, we let $j=\max\{i:2^i\mid t\}$ be the largest integer $i$ such that $2^i$ divides $t$ , and form the batch
\[
    B=\{v_t\}\cup\bigcup_{i=0}^{j-1}B_i.
\]
We then call $\textsc{InsertVertices}(B)$ from \Cref{thm:batch_terminals} to obtain $D\supseteq B$ with
$|D|\leq2|B|$. Additionally we reset the buckets $(B_i, D_i) \gets (\emptyset, \emptyset)$ for $i = 0,\ldots,j-1$ and set $(B_j,D_j)=(B,D)$. The terminal set at time $t$ which we output is then given by
\[
    T^{(t)}=T^{(0)}\cup\bigcup_{i=0}^{L}D_i.
\]
Note that at all times, we have that $v_1, v_2, \ldots, v_t \subseteq \bigcup_{i=0}^L B_i$, and thus also $v_1, v_2, \ldots, v_t \subseteq T^{(t)}$. Moreover, every nonempty bucket satisfies
$|D_i|\leq2^{i+1}$.

We next bound the expected insertion mass. For every fixed $v\in V$ and every $D_i$, we have by the guarantees of \Cref{thm:batch_terminals} that
\[
    \E\bigl[f_{T^{(0)} \cup D_i}(v)\bigr]=O(1).
\]

Consider an update rebuilding level $j$, and write
\[
    A=T^{(0)}\cup\bigcup_{i=j+1}^{L}D_i
\]
for the terminals retained from before the update. Thus,
$A\subseteq T^{(t-1)}$ and $T^{(t)}=A\cup D$. We next show that the expected insertion cost at time $t$ can be bounded as
\begin{equation}\label{eq:binary-bucket-mass}   
\E \left[\sum_{v \in T^{(t)} \setminus T^{(t-1)}} \ell^G_{T^{(t)}}(v)\right] = \Otil(|D|).
\end{equation}
To do so, we start by noting that by \Cref{lma:batch_terminal_composability} as well as Foster's identity (\Cref{lma:foster}):
\begin{align*}
    &\sum_{v\in T^{(t)}\setminus T^{(t-1)}}
        \ell^G_{T^{(t)}}(v)
    \leq
    \sum_{v\in D\setminus A}\ell^G_{A\cup D}(v)\\
    &\leq
    \sum_{v\in D}\ell^G_D(v)
    +\sum_{v\in D}f_{T^{(0)}}(v)
    +\sum_{v\in D}\sum_{i=j+1}^{L}
        f_{T^{(0)}\cup D_i}(v)\\
    &\leq
    2(|D|-1)
    +\sum_{v\in D}f_{T^{(0)}}(v)
    +\sum_{v\in D}\sum_{i=j+1}^{L}
        f_{T^{(0)}\cup D_i}(v).
\end{align*}
Thus:
\[
  \E \left[\sum_{v \in T^{(t)} \setminus T^{(t-1)}} \ell^G_{T^{(t)}}(v)\right] \leq 2(|D|-1) + \sum_{v\in D}\E[f_{T^{(0)}}(v)] + \sum_{v \in D} \sum_{i=j+1}^L \E [f_{T^{(0)} \cup D_i}(v)] \leq O(L) \cdot |D|,
\]
where we used that for every $i$ and $v$ we have that $\E [f_{T^{(0)} \cup D_i}(v)] = O(1)$ by \Cref{thm:batch_terminals}, as well as that $T^{(0)}$ is terminal robust. Thus, \Cref{eq:binary-bucket-mass} follows.

The same estimate also bounds the deletion mass. Let $D^- = \bigcup_{i=0}^{j-1} D_i$ be the discarded vertices at this update. With $A$ as above, we have
\[
    T^{(t-1)}=A\cup D^-,
    \qquad
    T^{(t-1)}\setminus T^{(t)}\subseteq D^-\setminus A.
\]
Conditional on the shared preprocessing, the discarded outputs are independent of the surviving outputs and the sampled index defining $T^{(0)}$. Thus, the preceding insertion-cost
argument applies with $D^-$ in place of $D$, giving
\[
    \E\left[
        \sum_{v\in T^{(t-1)}\setminus T^{(t)}}
            \ell^G_{T^{(t-1)}}(v)
    \right]
    \leq
    \E\left[
        \sum_{v\in D^-\setminus A}\ell^G_{A\cup D^-}(v)
    \right]
    \leq O(L)\E[|D^-|].
\]

Each generated batch output is discarded at most once, and we can charge it upon its insertion. Thus, we may just bound the total expected insertion mass. 

To finish doing so, let $T = \Otil(m/k)$ be the total number of updates. Note that a batch of size $2^i$ is processed at most
$\Otil(m / (k2^i))$ many times. As, by \Cref{eq:binary-bucket-mass}, the expected insertion mass by such a bucket can be bounded as $\Otil(2^i)$, we can conclude, summing over all $L = O(\log n)$ possible bucket sizes, that the total insertion mass over the entire update sequence must be bounded as $\Otil(m/k)$, as desired. For recourse, the exact same argument bounds $\sum_t |T^{(t)} \Delta T^{(t-1)}|$ as $\Otil(m/k)$. 

Finally, initialization takes $\Otil(m\poly(k))$ time by \Cref{thm:batch_terminals}, and as the total size of all batches can be bounded by $\Otil(m/k)$, all
single-batch calls to $\textsc{InsertVertices}$ of \Cref{thm:batch_terminals} together take
$\Otil(m \poly(k))$ time. 
\end{proof}

%\subsection{Multiplicative Weights Lemmas}

%\begin{corollary}
%\label{cor:stochastic-mwu-constant}
%Under the assumptions of \Cref{lma:stochastic-mwu}, suppose
%$\alpha=O(1)$, $\delta=O(1)$, and choose $%\eta
    %=
    %O\left(
     %   \frac{1}{\nu+\rho^2}
    %\right)$ small enough. Then for
%$
 %   T
  %  =
   % O\left(
    %    \frac{\log n}{\eta}
    %\right),
%$
%we have, w.h.p for every fixed $v$:
%\[
 %   \frac1T\sum_{t=1}^Tg_t(v)
  %  =O(1).
%\]
%\end{corollary}

\section{Leverage Degree Query Data Structure}\label{sec:lev_deg_query}
In this section, we show how to implement the leverage degree data structure that was extensively used in \Cref{sec:init_terminal}. Formally, we prove the following theorem.
\begin{theorem}\label{thm:levdeg}
Let $G=(V,E, c)$ be a graph with (quasi-)polynomially bounded capacity ratio, let $0<\epsilon\leq 1$ be an accuracy parameter, and let $S_0$ be a $k$-hitting set of size $\tilde{O}(m/k)$. There is a data structure that supports queries of the form:
\begin{itemize}
    \item $\textsc{LeverageDegree}_{\epsilon}(v, U)$, where $S_0 \subseteq U \subseteq V$, $v \in U \setminus S_0$, and $U$ is passed as a pointer to a membership oracle. The operation returns an estimate $\hat{\ell}^G_U(v)$ satisfying
    $$\ell_U^G(v) \leq \hat{\ell}^G_U(v) \leq (1+\epsilon) \cdot \ell_U^G(v).$$
\end{itemize}
The data structure takes time $\Otil(m \cdot \poly(k,\epsilon^{-1}))$ to initialize. Subsequently, every query takes time $\Otil(\poly(k,\epsilon^{-1}))$. The algorithm works for polynomially many queries against an adaptive adversary and is correct with high probability.
\end{theorem}

Before we start proving this theorem, we introduce some additional definitions in relation to random walks on graphs and relate them to certain algebraic quantities. 

\subsection{Additional Preliminaries}

We introduce the notation $\tau_{v^+}$ to be the first time a random walk starting at $v$ returns to $v$. For a stopping time $\tau_S$ and a vertex $u$, we additionally define $N_u(\tau_S) := |\setof{t \leq \tau_S: u_t = u}|$ as the total number of times that vertex $u$ is visited before the set $S$ is first reached. The quantity $\E_v[{N_u(\tau_S)}]$ then denotes the expected number of times that vertex $u$ is visited for a random walk that starts at $v$ and stops once it reaches the set $S$.

For $S$ being a strict subset of the vertex set $V$ of a graph, we call the matrix $\LL_{S, S}$ a grounded Laplacian. For $G$ a connected graph, the grounded Laplacians $\LL_{S, S}$ are always invertible matrices and, furthermore, satisfy that $\LL_{S, S}^{-1} \geq 0$, i.e., they are non-negative matrices. 

One can relate the entries of the inverse $\LL_{\bar{S}, \bar{S}}^{-1}$ of a grounded Laplacian to terminal-free random walks. Proofs of the statements below can be found, for example, in \cite{Bollobas1998Modern}.

\begin{lemma}\label{lma:grounded_properties}
    Let $G$ be a graph and $S \subseteq V$. Let $\KK = \LL_{\bar{S}, \bar{S}}^{-1}$. Then the following statements are true:
    \begin{itemize}
        \item $\KK_{vv} = \Reff(v, S)$\footnote{We define the effective resistance to a set as the minimum electrical energy required to route one unit of flow from $v$ to the set $S$.} for every $v \in \bar{S}$.
        \item ${\KK_{uv}} / {\KK_{vv}} = p_u(\tau_v < \tau_{S})$ for every $u, v \in \bar{S}$.
        \item $1 / (\KK_{vv} d_v) = p_v(\tau_{S} < \tau_{v^+})$ for every $v \in \bar{S}$.
        \item $\KK_{vu} = \E_v[N_u(\tau_{S})] / d_u$ for every $u, v \in \bar{S}$.
    \end{itemize}
\end{lemma}
We conclude this section by showing the following lemma. It essentially tells us that for an SDDM matrix $\MM$ and a \emph{positive} vector $\bb$, we can find a somewhat non-standard notion of an approximate solution $\aa$ to the system $\MM \xx = \bb$ quickly. Namely, it solves a system $\MM \aa = \Tilde{\bb}$ \emph{exactly}, however, only for a multiplicatively approximate RHS $1/2 \bb \leq \Tilde{\bb} \leq 2 \bb$.

\begin{lemma}\label{lma:additive_grounded_solve}
    Let $\MM \in \R^{n \times n}$ be a full-rank symmetric diagonally dominant matrix. Let $\bb \in \R^n_{> 0}$ be a positive vector with (quasi-)polynomially bounded bit complexity. Then one can compute vectors $\aa, \Tilde{\bb} \in \R^n$ such that \begin{enumerate}
        \item $\frac{1}{2} \bb \leq \Tilde{\bb} \leq 2 \bb$.
        \item $\MM\aa = \Tilde{\bb}$.
    \end{enumerate}
    The algorithm takes time $\Otil(\nnz(\MM) \cdot \log \kappa(\MM))$, where $\kappa(\MM)$ denotes the condition number of $\MM$.
\end{lemma}
\begin{proof}
Since $\MM$ is full rank and symmetric diagonally dominant, it is
positive definite. Let
\[
    \xx=\MM^{-1}\bb,
    \qquad
    b_{\min}=\min_i b_i,\qquad b_{\max}=\max_i b_i,
    \qquad
    \epsilon=
    \frac{b_{\min}}{2\sqrt{\kappa(\MM)}\,\|\bb\|_2}.
\]
Use the nearly-linear-time SDD solver from \Cref{thm:sdd_solver} to compute $\aa$ satisfying
\[
    \|\aa-\xx\|_{\MM}\leq\epsilon\|\xx\|_{\MM},
\]
and set $\tilde{\bb}=\MM\aa$. The required equality holds by
construction. Moreover,
\begin{align*}
    \|\tilde{\bb}-\bb\|_\infty
    &\leq \|\MM(\aa-\xx)\|_2 \\
    &\leq \sqrt{\lambda_{\max}(\MM)}\,\|\aa-\xx\|_{\MM} \\
    &\leq \epsilon\sqrt{\lambda_{\max}(\MM)}\,\|\xx\|_{\MM} \\
    &\leq \epsilon\sqrt{\kappa(\MM)}\,\|\bb\|_2
     =\frac{b_{\min}}2,
\end{align*}
where the last inequality uses
$\|\xx\|_{\MM}^2=\bb^\top \MM^{-1}\bb
\leq\|\bb\|_2^2/\lambda_{\min}(\MM)$.
Thus, coordinatewise,
\[
    \frac12\bb\leq\tilde{\bb}\leq\frac32\bb\leq2\bb.
\]

The solver takes time
$\Otil(\nnz(\MM)\log(1/\epsilon))$, and computing
$\tilde{\bb}$ takes $O(\nnz(\MM))$ additional time. Since
\[
    \log(1/\epsilon)
    =O\left(
        \log(2\kappa(\MM))+\log n+
        \log\frac{b_{\max}}{b_{\min}}
    \right),
\]
the assumed bound on $b_{\max}/b_{\min}$ gives the claimed
expected running time
$\Otil(\nnz(\MM)\log(2\kappa(\MM)))$.
\end{proof}

\subsection{Initialization}
In this section, we show how to initialize the data structure in time $\Otil(m \poly(k, \epsilon^{-1}))$. 

We start by computing approximate effective resistances using \Cref{thm:resistance_oracle}. First, we let $\rho = \Otil(k^2)$ be a bound on $\Gamma_{S_0}(v) = \sum_{u\in V\setminus S_0}p_u(\tau_v<\tau_{S_0})\deg(u)$ for every $v\notin S_0$; this bound exists by definition of $S_0$ being a $k$-hitting set. We then set $\delta:=\epsilon/(16(\rho+3))$.
To initialize, we will use the data structure from \Cref{thm:resistance_oracle} with accuracy parameter $\delta$ to compute, for every edge $e = (u, v) \in E$, estimates satisfying
$$\Reff(u, v) \leq \hatReff(u, v) \leq (1 + \delta) \Reff(u, v).$$
This takes time $\Otil(m\poly(k,\epsilon^{-1}))$. Using these estimates, we compute \emph{over-estimates} of the initial leverage-degrees and excesses of every vertex $v$ as 
$$\hat{\ell}^G(v) = \sum_{e = (u, v) \in E} c(e) \hatReff(u, v) \qquad \text{   and   } \qquad\hat{q}^G(v) := \hat{\ell}^G(v) - 2.$$
Thus, we have that $q^G(v) \leq \hat{q}^G(v)$ as well as $|\hat{q}^G(v) - q^G(v)| \leq \delta \ell^G(v) \leq \delta \deg(v)$.

For the rest of this section, we define $\KK \in \R^{\bar{S}_0 \times \bar{S}_0}$ as the matrix
$$
\KK = \LL_{\bar{S}_0, \bar{S}_0}^{-1}.
$$
We remind the reader that $\KK \geq 0$. During initialization, we compute estimates $\hat{\KK}_{vv}$ satisfying $1/(1 + \delta) \KK_{vv} \leq \hat{\KK}_{vv} \leq \KK_{vv}$. We can do this again using \Cref{thm:resistance_oracle} on the graph $G / S_0$, where $S_0$ is contracted into a single super-vertex, because from \Cref{lma:grounded_properties} we know that $\KK_{vv} = \Reff(v, S_0)$. 

Let $\boldsymbol{\deg} \in \R^{\bar{S}_0}$ be the (combinatorial) degree vector of every vertex $v \in \bar{S}_0$. It will also be useful to compute vectors $\aa, \bb \in \R^{\bar{S}_0}$ which satisfy the following properties:
\begin{align}
& \frac{1}{2} \cdot \boldsymbol{\deg} \leq \bb \leq 2 \cdot \boldsymbol{\deg} \\
& \LL_{\bar{S}_0, \bar{S}_0}\aa = \bb. 
\end{align}

We can compute such vectors by a Laplacian solve as shown in \Cref{lma:additive_grounded_solve}, where we note that $\LL_{\bar{S}_0, \bar{S}_0}$ has (quasi-)polynomially bounded condition number by assumption of \Cref{thm:levdeg}.

The main identity we will use is the following. For the remainder of this proof, let $v \in U \supseteq S_0$ and $v \not \in S_0$. Then
\begin{equation}
\ell_U^G(v) = 2 + \sum_{u \in V \setminus S_0} p_u(\tau_v < \tau_{U \setminus \setof{v}}) q^G(u).\label{eq:levdeg_5}
\end{equation}

This is a slightly rewritten form of the identity from \Cref{eq:levdeg_block}.

%To follow the rest of this section, it will be useful to keep in mind the connection between the matrix $\KK$ and the quantities $p_u(\tau_v < \tau_{S_0})$ stated in \Cref{lma:grounded_properties}:
%\begin{align*}
%& p_u(\tau_v < \tau_{S_0}) = \frac{\KK_{uv}}{\KK_{vv}} && \frac{\E_v[{N_u(\tau_{S_0})}]}{d_u} = \KK_{vu}.
%\end{align*}

\subsection{Case $U = S_0 \cup \setof{v}$}
We start with the simple case in which $U$ can be written as $U = S_0 \cup \setof{v}$. We will then re-use the main insights from this case to also handle a general query set $U$. 

Remember that we defined $\KK = \LL_{\bar{S}_0, \bar{S}_0}^{-1}$. The main technical ingredient of this section will be to show how we can sample a random vertex $u \in \bar{S}_0$ such that 
\begin{equation}
\Pr[u] = \frac{\KK_{vu} \bb_u}{\aa_v}, \label{eq:marginals}
\end{equation}
where $\aa, \bb \in \R^{\bar{S}_0}$ are the vectors satisfying the relationships $\frac{1}{2}\boldsymbol{\deg} \leq \bb \leq 2 \boldsymbol{\deg}$ and $\LL_{\bar{S}_0, \bar{S}_0} \aa = \bb$ that we precomputed during initialization. 

In the following lemma, we show how being able to sample from such a distribution yields the desired estimator. Our starting point is \Cref{eq:levdeg_5}, which allows us to write for $U = S_0 \cup \setof{v}$ and $v \not \in S_0$:
\begin{equation}
    \ell^G_U(v) = 2 + \sum_{u \in V \setminus S_0} q^G(u) p_u(\tau_v < \tau_{S_0}) = 2 + \frac{1}{\KK_{vv}}\sum_{u \in V \setminus S_0} q^G(u) \KK_{vu}\label{eq:levdeg1}. 
\end{equation}
Our goal will be to estimate $\ell_U^G(v)$ using just $\Otil(\poly(k,\epsilon^{-1}))$ independent random samples that are (almost) unbiased estimators. The expression on the right in \Cref{eq:levdeg1} suggests that in order to estimate the sum using just a few random samples, we should probably sample a summand with probability proportional to its absolute value $|q^G(u) \KK_{v u}|$, which is simply standard \emph{importance sampling}. As usual, it is difficult to sample from this exact distribution, and the distribution from \Cref{eq:marginals} serves as an alternative that will still yield low-variance estimators. We formalize this intuition in the next lemma.

\begin{lemma}\label{lma:estimate_from_samples}
    Let $U = S_0 \cup \setof{v}$ and $v \not \in S_0$. Assume that we can sample a vertex $u \in \bar{S}_0$ such that
    $$
    \Pr[u] = \frac{\KK_{vu} \bb_u}{\aa_v}
    $$
    in time $\Otil(\poly(k))$. Then, in time $\Otil(\poly(k,\epsilon^{-1}))$, we can return an estimate $\hat{\ell}^G_{U}(v)$ satisfying, with high probability,
    $$
    \ell^G_{U}(v) \leq \hat{\ell}^G_{U}(v) \leq (1+\epsilon) \ell^G_{U}(v).
    $$
\end{lemma}
\begin{proof}
    The idea of the proof will be to show that we can, using a sample from the given distribution, construct a random variable $Z := 2 + \frac{\aa_v}{\hat{\KK}_{vv}}\frac{\hat{q}^G(u)}{\bb_u}$ for which $\E[Z] \approx_{\epsilon} \ell_U^G(v)$ and $|Z| \leq \Otil(k^2)$. The bound on the magnitude of $Z$ is important as it allows us to apply Hoeffding's inequality (\Cref{thm:hoeffding}). 

    So let $u_1, u_2, \ldots, u_t$ be independent samples from the given distribution, where $t = \Otil(k^4\epsilon^{-2})$. Set 
    $$
    \hat{\ell}^G_{U}(v) = 2 + \frac{1}{t}\frac{\aa_v}{\hat{\KK}_{vv}} \sum_{i=1}^t \frac{\hat{q}^G(u_i)}{\bb_{u_i}}.
    $$
    Then, we have that
    $$
    \E[\hat{\ell}^G_{U}(v)] = 2 + \frac{1}{\hat{\KK}_{vv}} \sum_{u \in V \setminus S_0} \KK_{vu} \hat{q}^G(u) = 2 + \frac{\KK_{vv}}{\hat{\KK}_{vv}} \sum_{u \in V \setminus S_0} p_u(\tau_v < \tau_{S_0}) \hat{q}^G(u),
    $$
    where we used that $\KK_{vu} / \KK_{vv} = p_u(\tau_v < \tau_{S_0})$, as was stated in \Cref{lma:grounded_properties}.
    
    Now, we can use that during initialization we precomputed estimates satisfying $1/(1+\delta)\KK_{vv} \leq \hat{\KK}_{vv} \leq \KK_{vv}$,  $q^G(u) \leq \hat{q}^G(u)$ as well as $ \hat{q}^G(u) - q^G(u) \leq \delta \deg(u)$. 
    
    %Taking expectations yields that
    %\begin{align*}
     %   \E\left[\hat{\ell}^G_{U}(v)\right] = 2+\frac{\KK_{vv}}{\hat{\KK}_{vv}} \sum_{u \in V \setminus S_0} p_u(\tau_v <\tau_{S_0}) \hat{q}^G(u).
    %\end{align*}
    This allows us to calculate that
    \begin{align*}
        & \left|\E\left[\hat{\ell}^G_{U}(v)\right]-\ell^G_U(v)\right| = \left|\frac{\KK_{vv}}{\hat{\KK}_{vv}} \sum_{u \in V \setminus S_0} p_u(\tau_v <\tau_{S_0}) \hat{q}^G(u) -  \sum_{u \in V \setminus S_0} p_u(\tau_v <\tau_{S_0}) q^G(u)\right| \\
        & \leq \left|1-\frac{\KK_{vv}}{\hat{\KK}_{vv}}\right| \cdot \left|\sum_{u \in V \setminus S_0} p_u(\tau_v <\tau_{S_0}) q^G(u)\right| + \frac{\KK_{vv}}{\hat{\KK}_{vv}} \cdot \sum_{u \in V \setminus S_0} p_u(\tau_v <\tau_{S_0}) \left|\hat{q}^G(u) - q^G(u)\right| \\
        & \leq 3\delta \ell_U^G(v) + \delta(1+\delta) \sum_{u \in V \setminus S_0} p_u(\tau_v <\tau_{S_0}) \deg(u) \leq \frac{\epsilon}{8} \ell_U^G(v),
    \end{align*}
    where we first used the approximation guarantees from $\hat{\KK}_{vv}$ and $\hat{q}^G(u)$, then used that $\sum_{u \in V \setminus S_0} p_u(\tau_v <\tau_{S_0}) \deg(u) \leq \rho=\Otil(k^2)$ by definition of $S_0$ being a $k$-hitting set, and finally used that $\ell_U^G(v) \geq 1$. We conclude from this calculation that the expectation of our estimate is highly accurate.
    
    We now finish the proof by showing that our estimator concentrates around its expectation. To do so, we will employ a standard Hoeffding bound (\Cref{thm:hoeffding}). Note first that trivially we have that $1 \leq \ell_U^G(v)$. As we are taking the average of $\Otil(k^4\epsilon^{-2})$ many samples, it thus now suffices to show that our single estimates are always bounded by $\Otil(k^2)$. This we can do by calculating:
    $$\left|\frac{\aa_v}{\hat{\KK}_{vv}} \frac{\hat{q}^G(u_i)}{\bb_{u_i}}\right| \leq \Otil(k^2),$$
    where we used that $|\hat{q}^G(u_i)| \leq 2 \deg(u_i) \leq 4 \bb_{u_i}$, and that (see \Cref{lma:bounded_a})
    $$
    \frac{\aa_v}{\hat{\KK}_{vv}} \leq 2 \frac{\aa_v}{\KK_{vv}} = 2\sum_{u \in V \setminus S_0} \frac{\KK_{uv}}{\KK_{vv}} \bb_u \leq \Otil(k^2).
    $$
    Hence, by Hoeffding's inequality and $t=\Otil(k^4\epsilon^{-2})$,
    $$
    \left|\hat{\ell}^G_U(v)-\E[\hat{\ell}^G_U(v)]\right| \leq \epsilon/8
    $$
    with high probability. Together with the bound on the expectation above and $\ell_U^G(v)\geq 1$, this gives
    $$
    (1-\epsilon/4)\ell_U^G(v) \leq \hat{\ell}^G_U(v) \leq (1+\epsilon/4)\ell_U^G(v).
    $$
    Finally, divide this estimate by $1-\epsilon/4$ before returning it. This gives the stated one-sided guarantee, since $(1+\epsilon/4)/(1-\epsilon/4)\leq1+\epsilon$.
\end{proof}
\begin{lemma}\label{lma:bounded_a}
    For every $v \in V \setminus S_0$, we have that
    $$
    \frac{\aa_v}{\KK_{vv}} \leq \Otil(k^2).
    $$
\end{lemma}
\begin{proof}
    Using $\aa=\KK\bb$, $\bb\leq 2\boldsymbol{\deg}$, and $\KK\geq 0$, we have
    $$
    \frac{\aa_v}{\KK_{vv}}
    = \sum_{u\in V\setminus S_0}\frac{\KK_{uv}}{\KK_{vv}}\bb_u
    \leq 2\sum_{u\in V\setminus S_0}p_u(\tau_v<\tau_{S_0})\deg(u)
    \leq \Otil(k^2),
    $$
    where the last inequality follows from the fact that $S_0$ is a $k$-hitting set (see \Cref{def:hittingSet}).
\end{proof}
\subsubsection{Sampling from the distribution}
It thus remains to discuss how to sample from such a distribution efficiently. To do so, we will consider the Doob $h$-transform \cite{levin2026markov}, in particular a version of it that works with superharmonic functions, as already studied in \cite{EVANS20191622}.

We start by constructing a Markov chain $Q$ on state space $\bar{S}_0 \cup \setof{\Box}$, where $\Box$ is a special termination state. We will want the Markov chain to satisfy for any $u \in \bar{S}_0$ that 
$$
p_v^{Q}(u, \Box) = \frac{\KK_{vu} \bb_u}{\aa_v},
$$
where $p_v^{Q}(u, \Box)$ denotes the probability that when we start the Markov chain at $v$, the terminal state $\Box$ is reached from vertex $u$. We can then sample from the distribution from \Cref{eq:marginals} by running this Markov chain from $v$ and returning the last vertex visited before the terminal state $\Box$ is reached.

We specify the transition probabilities of the Markov chain as follows:
\[
Q(y,x) =
\begin{cases}
\dfrac{c_{yx}}{d_y}\dfrac{\aa_x}{\aa_y},
    & y,x \in \bar{S}_0, \\[6pt]
\dfrac{\bb_y}{d_y \aa_y},
    & \; y \in \bar{S}_0, x = \Box,\\[6pt]
1,
    & x = y = \Box,\\[6pt]
0,
    & \text{otherwise}.
\end{cases}
\]
We now verify that this indeed specifies a valid Markov chain. Since $\aa=\KK\bb$, $\KK\geq 0$, $\bb>0$, and $\KK_{xx}>0$, we have $\aa_x\geq\KK_{xx}\bb_x>0$ for every $x\in\bar{S}_0$, so all specified transition probabilities are nonnegative. For the row sums, note that for any $x \in \bar{S}_0$ we have that
$$
\sum_{y \in V \setminus S_0} \frac{c_{xy}}{d_x} \frac{\aa_y}{\aa_x} = \frac{1}{d_x \aa_x} (-(\LL_{\bar{S}_0, \bar{S}_0} \aa)(x) + d_x \aa_x) = \frac{1}{d_x \aa_x} (-\bb_x + d_x \aa_x) = 1 - \frac{\bb_x}{d_x \aa_x}.
$$
Consequently it is indeed the case that $Q$ is a Markov chain. Next, notice that for any walk $P$ written as $v = u_0, u_1, \ldots, u_t = u$ in $Q$, we have that
\begin{equation}
p^Q(P) = \frac{\aa_{u}}{\aa_v} \cdot \prod_{i=0}^{t-1} \frac{c_{u_i u_{i+1}}}{d_{u_i}} = \frac{\aa_u}{\aa_v}p^G(P), \label{eq:doob_walk_probs}
\end{equation}
i.e., for any walk $P$ in $Q$, the probability of observing this walk is exactly the same as in $G$, up to a factor $\frac{\aa_u}{\aa_v}$ that depends only on the starting vertex $v$ and the last vertex $u$! Notice here also that if $u = v$, then the probability of the walk is unchanged.

Next, notice that the set of all $v$-$u$ walks in $Q$ is in bijection with the set of all $v$-$u$ walks in $G$ that avoid the set $S_0$. Using this together with \Cref{eq:doob_walk_probs}, we can conclude that 
\begin{align*}
p_v^{Q}(u,\Box)
&=
\frac{\aa_u}{\aa_v} \cdot 
\left(
\sum_{t\geq 0}
\ \sum_{\substack{
u_0=v,\;u_t=u\\
u_0,\ldots,u_t\notin S_0
}}
\prod_{i=0}^{t-1}
\frac{c_{u_i u_{i+1}}}{d_{u_i}}
\right)
\frac{\bb_u}{d_u\aa_u} \\
&=
\frac{\aa_u}{\aa_v} \cdot 
\E_v\!\left[N_u(\tau_{S_0})\right]
\frac{\bb_u}{d_u\aa_u} \\
&=
\frac{\bb_u}{\aa_v}\KK_{vu}.
\end{align*}
where in the last equality we used that $\E_v{N_u(\tau_{S_0})} / d_u = \KK_{vu}$ (see \Cref{lma:grounded_properties}). 

We now claim that the terminal state $\Box$ is reached after $\Otil(\poly(k))$ many distinct vertices are visited, with high probability. Let $M_u:=\aa_u/\KK_{uu}$. From the endpoint law above (\Cref{eq:doob_walk_probs}) and \Cref{lma:grounded_properties}, the probability that a walk in $Q$ started at $v$ ever visits $u$ is
$$
p_v^Q[\tau_u<\tau_{\Box}] = \frac{\aa_u}{\aa_v} \cdot p_v(\tau_u < \tau_{S_0}) = \frac{\aa_u}{\aa_v} \cdot \frac{\KK_{vu}}{\KK_{uu}} = \frac{\KK_{vu}M_u}{\aa_v}.
$$
Consequently, using \Cref{lma:bounded_a} and $\bb_x\geq \deg(x)/2\geq 1/2$, the expected number of distinct vertices visited before reaching $\Box$ is at most
$$
\sum_{u\in V\setminus S_0}p_v^Q[\tau_u<\tau_{\Box}]
\leq \frac{\Otil(k^2)}{\aa_v}\sum_u \KK_{vu}
\leq \frac{\Otil(k^2)}{\aa_v}\sum_u 2\KK_{vu}\bb_u
= \Otil(k^2) \cdot \frac{2\aa_v}{\aa_v} = \Otil(k^2).
$$
By Markov's inequality, starting from any state, the probability of visiting more than a sufficiently large constant times $\Otil(k^2)$ additional distinct vertices before reaching $\Box$ is at most $1/2$. Applying the strong Markov property whenever this many new vertices have been discovered gives an exponential tail. Hence, with high probability, only $\Otil(k^2)$ distinct vertices are visited before $\Box$ is reached.

This observation will now allow us to argue about sampling from the chain efficiently, by invoking \Cref{lma:local_rw_sample}. As the graph associated with the Markov chain $Q$ has maximum out-degree $\Otil(k)$ due to property $3$ of \Cref{def:hittingSet}, and we know that with high probability we only need to produce a sample from the first $\Otil(k^2)$ distinct vertices of the chain $Q$, and \Cref{lma:local_rw_sample} also returns the edge by which $\Box$ is visited, the guarantees from \Cref{lma:local_rw_sample} directly yield that we can produce a sample in time $\Otil(\poly(k))$. 

\subsection{Arbitrary $U$}
We now proceed to the case for which $U$ is arbitrary. We can again use the equality
$$
\ell_U^G(v) = 2 + \sum_{u \in V \setminus S_0} p_u(\tau_v < \tau_{U \setminus \setof{v}}) q^G(u).
$$
However, notice that the set $U$ is now larger than the set $S_0$, so that we only know that $p_u(\tau_v < \tau_{U \setminus \setof{v}}) \leq p_u(\tau_v < \tau_{S_0})$. In the previous section, we have shown how to estimate a similar sum using a Markov chain $Q$ we constructed, that has state space $\bar{S}_0 \cup \setof{\Box}$. This suggests that we could try to re-use the chain, but discard samples that end up in the set $U \setminus (S_0 \cup \setof{v})$. We will now proceed to argue how to achieve this.

Let $(u_t)$ be a random walk according to transition probabilities from $Q$ when starting at $v$. Define $\tau_{\Box} := \inf \setof{t: u_t = \Box}$ to be the time when the terminal state $\Box$ is first reached. Previously, we sampled a vertex $u \in \bar{S}_0$ by returning the vertex $u_{\tau_{\Box}-1}$. Now, this vertex could be in the set $U \setminus (S_0 \cup \setof{v})$, in which case we do not want to use it inside our estimator.

To resolve this issue, define additionally the time $\tau^v := \sup \setof{t < \tau_{\Box} : u_t = v}$ as the last time that vertex $v$ was visited before reaching the absorbing state $\Box$. We now define a relevant event
$$
\cA := \setof{u_{\tau_{\Box}-1} \in V \setminus (U \setminus \setof{v})} \cap \setof{\forall t \in (\tau^v,\tau_{\Box}): u_t \not \in U}
$$
for which \emph{both} the final vertex is not in $U \setminus \setof{v}$ \emph{and} for which, since the last visit to $v$ the set $U \setminus \setof{v}$ was avoided by the random walk. We remark that it is crucial that we allow vertices in $U \setminus S_0$ to be visited by the Markov chain as long as, since the last visit to $v$ they have not been encountered. Otherwise, we could almost never sample a vertex $u \in V \setminus U$, leading to an inefficient and high variance estimator.

The next lemma shows that when taking the event $\mathcal{A}$ into account, we obtain the required joint law of the endpoint and the event $\mathcal{A}$. 

\begin{lemma}
    For any $u \in V \setminus S_0$, we have that
    $$
    \Pr^Q[u_{\tau_{\Box}-1} = u \land \cA] = \frac{\KK_{vv}\bb_u}{\aa_v} p_u(\tau_v < \tau_{U \setminus \setof{v}}),
    $$
    where for $u=v$ we interpret $p_v(\tau_v < \tau_{U \setminus \setof{v}})=1$.
\end{lemma}
\begin{proof}
    If $u=v$, then $\cA$ always holds whenever the absorbing state is reached from $v$, and \Cref{eq:marginals} gives
    $$
    \Pr^Q[u_{\tau_{\Box}-1}=v \land \cA] = \frac{\KK_{vv}\bb_v}{\aa_v},
    $$
    which is the desired identity. If $u\in U\setminus\setof{v}$, then both sides are zero. It therefore remains to consider $u\in V\setminus U$.

    Let $P = u_0 u_1 \ldots u_t, u_{t+1} = \Box$ be a walk in $Q$ with $u_0 = v$, $u_t = u$ and $u_i \in V \setminus U$ for all $i > 0$. Then the probability of observing such a walk is given by
    $$
    \frac{\aa_u}{\aa_v} \cdot \left(\prod_{i=0}^{t-1} \frac{c_{u_i u_{i+1}}}{d_{u_i}}\right) \cdot \frac{\bb_u}{d_u \aa_u},
    $$
    where we again used \Cref{eq:doob_walk_probs}. We can re-write this as 
$$
\frac{\bb_u}{\aa_v d_v} \prod_{i=1}^t \frac{c_{u_i u_{i-1}}}{d_{u_i}}.
$$
Note that the product is equal to the probability of observing the walk $u_t, u_{t-1}, \ldots, u_0$ in $G$ when starting at vertex $u = u_t$. Consequently, we have that the sum of the probabilities of all such walks in $Q$ is equal to
$$
\frac{\bb_u}{\aa_v d_v} p_u(\tau_v < \tau_{U \setminus \setof{v}}). 
$$
But now note that $\Pr^Q[u_{\tau_{\Box}-1} = u \land \cA]$ may be larger than this probability, as we allow the walk to return to vertex $v$ and then get another try. So define $\rho_v^Q := p_v^Q(\tau_{v^+} < \tau_{\Box})$ as the probability that a random walk in $Q$ started at $v$ returns to $v$ before hitting the terminal state $\Box$, where $\tau_{v^+} := \inf \setof{t \geq 1 : u_t = v}$. 

Then, by the strong Markov property, it follows that
$$
\Pr^Q[u_{\tau_{\Box}-1} = u \land \cA] = \frac{1}{1-\rho_v^Q} \cdot \frac{\bb_u}{\aa_v d_v} p_u(\tau_v < \tau_{U \setminus \setof{v}}).
$$
It remains to calculate the quantity $\rho_v^Q$. Here again we can observe that in $Q$, any first-return walk $u_0 = v, u_1, \ldots, u_t = v$ with $u_i\neq v$ for $0<i<t$ has probability
$$
\prod_{i=0}^{t-1} \frac{c_{u_i u_{i+1}}}{d_{u_i}}. 
$$
So such walks have the same probability in $Q$ as they have in $G$. As these walks are precisely the first-return $v$-$v$ walks in $G$ whose interior avoids the set $S_0$, the sum of their probabilities is exactly equal to
$$
p_v(\tau_{v^+} < \tau_{S_0}).
$$
Consequently, it must be the case that $1-\rho_v^Q = 1- p_v(\tau_{v^+} < \tau_{S_0}) = p_v(\tau_{S_0} < \tau_{v^+}) = 1 / (\KK_{vv} d_v)$, where the last equality is from \Cref{lma:grounded_properties}. Putting everything together shows that
$$
\Pr^Q[u_{\tau_{\Box}-1} = u \land \cA] = d_v \KK_{vv} \cdot \frac{\bb_u}{\aa_v d_v} p_u(\tau_v < \tau_{U \setminus \setof{v}}) = \frac{\KK_{vv} \bb_u}{ \aa_v} p_u(\tau_v < \tau_{U \setminus \setof{v}}).
$$
\end{proof}
Using this lemma, the rest of the proof is rather straightforward and closely follows the proof of \Cref{lma:estimate_from_samples}. We can run the chain $Q$ starting from vertex $v$ until the cemetery state $\Box$ is hit as before, and we can let $u_1, u_2, \ldots, u_t$ again be draws from $u_{\tau_{\Box}-1}$. Additionally, we let $\vecone_{\cA_i}$ denote the indicator that the event $\cA$ occurred in the $i$-th independent run. We then let our estimator be
$$
\hat{\ell}^G_{U}(v) = 2 + \frac{1}{t}\frac{\aa_v}{\hat{\KK}_{vv}} \sum_{i=1}^t \frac{\hat{q}^G(u_i)}{\bb_{u_i}} \vecone_{\cA_i}.
$$
Similar to before this estimator is unbiased up to a $(1\pm\epsilon/8)$ factor. Moreover, we again have that $|\frac{\hat{q}^G(u_i)}{\bb_{u_i}}| \leq O(1)$, and we can also bound $\aa_v/\hat{\KK}_{vv} \leq \Otil(k^2)$, so $t = \Otil(k^4\epsilon^{-2})$ samples again suffice by an application of Hoeffding's inequality. As before, divide this estimate by $1-\epsilon/4$ before returning it to obtain the one-sided $(1+\epsilon)$ guarantee.

It remains to compute the indicator $\vecone_{\cA}$ together
with each sample. To this end, augment the chain $Q$ with a
validity bit, giving the state space
\[
    \bigl(\bar{S}_0\times\{0,1\}\bigr)\cup\{\Box\},
\]
where $1$ denotes valid and $0$ denotes invalid. Start at
$(v,1)$ and define, for $\sigma \in \setof{0, 1}$:
\[
    \Phi(\sigma,x)=
    \begin{cases}
        1, & x=v,\\
        0, & x\in U\setminus\{v\},\\
        \sigma, & x\notin U.
    \end{cases}
\]
For $y,x\in\bar{S}_0$, the augmented transition probabilities are
\[
    \widehat Q\bigl((y,\sigma),(x,\sigma')\bigr)
    =
    Q(y,x)\vecone_{\{\sigma'=\Phi(\sigma,x)\}},
    \qquad
    \widehat Q\bigl((y,\sigma),\Box\bigr)=Q(y,\Box),
\]
with $\Box$ absorbing. Projecting onto the vertex coordinate
recovers exactly the original chain $Q$.

By construction, the validity bit equals $1$ precisely when,
since the most recent visit to $v$, no vertex in
$U\setminus\{v\}$ has been visited. In particular, if
$(u,\sigma)$ is the last state before absorption, then
\[
    u=u_{\tau_{\Box}-1},
    \qquad
    \sigma=\vecone_{\cA}.
\]
Thus, sampling the last state of the augmented chain supplies
both the required vertex and its indicator.

Finally, the augmentation increases the number of distinct
visited states by at most a factor of two and preserves the
out-degree bound. The same application of
\Cref{lma:local_rw_sample} produces each augmented sample in
time $\Otil(\poly(k))$.

\section{Sparsification Hierarchy}\label{sec:hierarchy}
In this section, we give our dynamic vertex sparsifier data structure, which we use in a recursive vertex sparsification hierarchy to obtain the fast incremental algorithm in \Cref{thm:main}.

\begin{theorem}\label{thm:vertex_sparsifier}
Let $G = (V,E,c)$ be a graph with (quasi-)polynomially bounded edge capacity ratio $U$ and $S \subset V$.
Let $0 < \epsilon < 1/2$ and $1 < k < m_0$, where $m_0$ is the
initial number of edges in $G$ and $n_0=|V(G_0)|$.
Suppose throughout the updates that $G$ satisfies, for any pair of distinct vertices $u,v \in V \cap V_0$, $\Reff_G(u,v) \le 2 \cdot \Reff_{G_0}(u,v)$.
Then, there is a data structure that maintains a subset of vertices $T \subseteq V$ and a graph $H$ supported on $T$ such that, given $|S| = \Otil(m_0/k)$, the following hold:
\begin{itemize}
    \item $S \subseteq T \subseteq V$ with $|T| = \Otil(m_0/k)$,
    \item $(1-\epsilon)\SC(G,T) \preceq H \preceq (1+\epsilon)\SC(G,T)$
    \item $\Ex{}|E(H)| = \Otil(\epsilon^{-2}m_0/k)$
    \item The edge capacity ratio $U_H = \Otil(U\epsilon^{-4}m_0^3n_0^2)$
\end{itemize}
The data structure supports batch updates, consisting of vertex insertion and deletion on $V$ with the requirement that no vertex in $S$ is deleted, edge insertions and deletions, and terminal insertion on $S$, each counting as one update operation.

The algorithm is correct with high probability against an oblivious adversary over $m_0/2k$ total update operations, and the expected total recourse and expected total work including initialization are
\[
    \Otil\left(\epsilon^{-2}m_0/k\right), \quad
    \Otil\left(m_0 (k^{\conout} + k^4 \epsilon^{-4}) \right)
\]
for a fixed constant $\conout > 1$.
\end{theorem}

Throughout this section, we denote by $N$ the number of vertices in the original input graph, distinguished from local size bounds below.
We note again that high probability guarantees are given with respect to $N$ instead of the local size $n$ and $\Otil$ also hides $\polylog(N)$ factors.

In the rest of this section, we first prove \Cref{thm:main} using our data structure.
We then give two dynamic data structures we use in our algorithm: a low-recourse spectral sparsifier assuming bounded changes in leverage scores, and a crude dynamic approximate Schur complement data structure.
Lastly, we prove \Cref{thm:vertex_sparsifier} using the two subroutines and $k$-hitting sets.

%-------------------------------------------------------------------------------
\subsection{Proof of Theorem 1.1}

We start by proving our main theorem, \Cref{thm:main}, using our recursive vertex sparsifier.
Our construction closely follows that of \cite{ChenGHPS20}.

% \yibin{There are a few problems with the proof. (1) disconnected graph is not properly dealt with. (2) The sparsifier size changed to expected, which means the high prob boosting should be modified}
\begin{proof}[Proof of \Cref{thm:main}]
We follow the recursive construction of~\cite{ChenGHPS20}: maintain a vertex sparsifier,
pass its changes to a smaller instance of the same problem, and answer
queries only on the last graph.

\paragraph{Connectivity augmentation.}
We may assume $\eps\ge 1/n$, since otherwise exact solves already fit the claimed running time.
Let $\widehat{G}$ denote the input graph restricted to vertices incident to inserted edges.
A feasible demand vector must have $0$ demand on every omitted vertex.
% Before the first insertion, every query therefore returns zero.
Let $c_*$ be the first inserted edge conductance.
We maintain a connected graph $G=\widehat{G}+S$, where $S$ is a star rooted at an arbitrary endpoint of the first inserted edge, with all other edges having conductance $\delta=\eps c_*/(16Un^3)$.
% Each vertex joins the star when it first appears, in the same batch as its first incident edge.
A vertex is joined to the star when it receives its first incident edge. 
This adds $O(1)$ vertex and edge insertions per input insertion and requires no initialization on the unused vertices.
The capacity ratio of $G$ is at most $16U^2n^3/\eps$, which is polynomial.

Every componentwise feasible demand satisfies
\begin{equation}\label{eq:pf_main_aux_energy}
    (1-\eps/16)\dd^\top \LL_{\widehat{G}}^\dag \dd
    \le \dd^\top \LL_G^\dag \dd \le 
    \dd^\top \LL_{\widehat{G}}^\dag \dd.
\end{equation}
For the lower bound, set $\xx=\LL_{\widehat{G}}^\dagger\dd$.
Since $\xx$ sums to zero on each component, a spanning tree path bound gives $\|\xx\|_2^2\le (n^2U/c_*)\dd^\top \LL_{\widehat{G}}^\dag \dd$.
Also, $\xx^\top\LL_S\xx\le n\delta\|\xx\|_2^2\le (\eps/16)\dd^\top \LL_{\widehat{G}}^\dag \dd$.
% Evaluating the variational formula for $\dd^\top \LL_G^\dag \dd$ at $\xx$ proves the lower bound; 
The upper bound follows by routing the original optimal electric flow in $G$.
Throughout the rest of the proof, we let $G$ denote this connected augmented graph and $U$ its capacity ratio.

\paragraph{The algorithm.}
Our algorithm recursively applies the dynamic vertex sparsifier algorithm from \Cref{thm:vertex_sparsifier}.
We set $\ell = \ceil{\sqrt{\log_2 n}}$ as the total number of levels of recursion and fix a reduction factor $k = (\ell/\eps)^{C\ell}$ for all instances of the recursive data structures.
Here $C$ is some sufficiently large constant.
Let $G_i$ be the maintained vertex sparsifier at level $i$, with $G_0 = G$.
Denote by $V_i$ the set of vertices of $G_i$.
Note that one need not apply all $\ell$ levels of recursion.
If the graph $G_i$ contains fewer than $2k^2$ edges, no further recursion is required.
Note that we start the next level when the size of $G_i$ exceeds $4k^2$.
We always stop at depth $\ell$, even if that copy's last graph is larger than the size threshold.
For ease of analysis, we extend it so that the graphs $G_i$ through $G_{\ell}$ are the same.
In expectation, the last vertex sparsifier $G_{\ell}$ is sufficiently small so that one can answer a sparse demand query by solving a Laplacian linear system on $\LL_{G_{\ell}}$.
Since the size guarantee in \Cref{thm:vertex_sparsifier} is in expectation, we first analyze one complete hierarchy in expectation and boost the whole hierarchy at the end.

Each $G_i$ receives batches of updates from the preceding level.
A query with a demand $\dd$ is performed by first inserting each vertex in $\supp(\dd)$ as a terminal in the set $S$ of the data structure that maintains $G_1$.
These terminals will also be inserted into the set $S$ in all subsequent levels.
After all the updates on subsequent levels are processed, the algorithm computes $\dd^\top \LL_{G_{\ell}}^\dag \dd$ by solving on $G_{\ell}$.
Each $G_i$ needs to be periodically reinitialized after updates.
In particular, when $G_i$ receives a batch of updates from $G_{i-1}$ with more updates than it can handle, this forces a rebuild of $G_i$ using the latest $G_{i-1}$.
The algorithm tracks the set $S$ of protected terminals and inserts them into $G_i$ after it finishes its initialization.
Each time $G_i$ is rebuilt, all its descendants $G_{i+1}, \ldots, G_{\ell}$ are rebuilt too.
Once a query is complete, the set $S$ shall be reset to empty.
This does not trigger an automatic rebuild on any data structure.
It is merely that during a rebuild, the vertices in the previous set $S$ and not the current one would be discarded.
We always reserve a constant fraction of the update budget of each $G_i$ for reinserting the current $S$.
This is sufficient since $|S|\le k/8$ for sufficiently large $N$, while a recursive instance starts with more than $2k^2$ edges.

To obtain the high probability guarantee, we run $r=\Theta(\log N)$ independent complete copies of this hierarchy.
We log the entire set of operations on the data structure and, for each copy of the hierarchy, we keep a log of the total work so far and the current state of the hierarchy so that it can continue its updates from any state using the log of the given operations.

For $M_0$ total operations, where each vertex or edge insertion counts as 1 and each query with demand $\dd$ contributes $|\supp(\dd)|$ operations, we fix a work budget of $C_w f M_0$ and set $f=(\ell/\eps)^{C'\ell}$ for sufficiently large constants $C_w,C'$.
The budget is cumulative for each copy and excludes the final query solve, which we analyze separately.
Each time the data structure receives a new update, we run each copy from its current state until it either finishes or it exhausts the allocated work budget.
For a query, if there is a copy that finishes all the updates, and the size of the last level $G_{\ell}$ satisfies $|E(G_{\ell})|\le C_w(k^2+|\supp(\dd)|)\log^{C_w}(2N)$, we compute the query using an exact solver (e.g., Gaussian elimination) on this copy alone.
We show at the end of the proof that with high probability in $N$, for each stage of the updates, there always exists one copy that has finished all of its updates and has the required small $G_{\ell}$ for answering queries.

\paragraph{Spectral approximation and query estimations.}
Suppose all preceding levels satisfy all the guarantees in \Cref{thm:vertex_sparsifier}. 
Then, at level $i$, we have
\[
    \left(1-\frac{\eps}{100\ell}\right)\SC(G_i,V_{i+1})
    \preceq G_{i+1} \preceq
    \left(1+\frac{\eps}{100\ell}\right)\SC(G_i,V_{i+1}).
\]
By induction and conditioning on the success of all levels, $G_{\ell}$ is bounded below and above spectrally by $(1-\eps/(100\ell))^{\ell} \ge 1-\frac{\eps}{8}$ and $(1+\eps/(100\ell))^{\ell} \le 1+\frac{\eps}{8}$ times $\SC(G,V_{\ell})$, giving
\[
    \left(1-\frac{\eps}{8}\right)\SC(G,V_{\ell})
    \preceq G_{\ell} \preceq
    \left(1+\frac{\eps}{8}\right)\SC(G,V_{\ell})
\]
as required.
Since the algorithm ensures $V_{\ell} \supseteq \supp(\dd)$ by inserting each vertex in $\supp(\dd)$ into the terminal set at all levels, \Cref{fact:sc_energy_preserve} of \Cref{fact:schurComplementPreservesQuadraticform} and an exact solver give, together with \eqref{eq:pf_main_aux_energy},
\[
    \frac{1-\eps/16}{1+\eps/8}\dd^\top \LL_{\widehat{G}}^\dag \dd
    \le \dd^\top \LL_{G_{\ell}}^\dag \dd \le
    \frac{1}{1-\eps/8}\dd^\top \LL_{\widehat{G}}^\dag \dd.
\]
These bounds lie within $(1\pm\eps)\dd^\top \LL_{\widehat{G}}^\dag \dd$, as required.
Here $\dd$ is feasible on each connected component of $\widehat{G}$, as required in \Cref{thm:main}, and hence also in $G$.
Under the Schur complement, $\dd$ remains feasible on the connected components of $\SC(G,V_{\ell})$.
Since $\eps < 1$, we are guaranteed that these components in the Schur complement are preserved.
We also give the size of the graphs that appear in the data structure.

We leave the high probability argument until the end of the proof and assume that all instances of the data structure in \Cref{thm:vertex_sparsifier} succeed if the input conditions are satisfied.
Given that the input graph $G_0$ has an edge capacity ratio $U$ that is quasi-polynomial in $n$ and is incremental (i.e., no edge deletion), we prove that all graphs $G_i$ have quasi-polynomially bounded edge weight ratios and the effective resistance between any pair of vertices does not increase by much throughout updates.

\paragraph{Bounded effective resistance increment.}
Since $G_0$ only receives edge and vertex insertions and is connected after each batch, effective resistances between vertices present at both times can only decrease.
It remains to show why deletions in the subsequent levels cause no problem.

Let $\eps' = \eps/(100\ell)$.
% We prove this inductively.
We have, by the spectral approximation guarantee, that for a graph at level $i$, the effective resistance
between any pair of currently existing vertices in $G_i$ must satisfy
\[
    \exp(-2i\eps') \Reff_{G_0}(u,v) \le \Reff_{G_i}(u,v) \le \exp(2i\eps')
    \Reff_{G_0}(u,v)
\]
We note that for each batch of updates the algorithm of \Cref{thm:vertex_sparsifier} receives, the entire batch is processed before a single batch of updates is sent to the next level.
This prevents any in-between states of a graph $G_i$ for some $i > 1$ where the inequality above can be invalid.
% \yibin{TODO: include this in thm 6.1}
Writing $[G_0]_s$ and $[G_0]_t$ for the graphs after completed batches at times $s<t$, we have $\Reff_{[G_0]_s}(u,v) \ge \Reff_{[G_0]_t}(u,v)$ for vertices present at both times.
Thus, at any times $s < t$ of the entire update sequence to $G_0$, for any pair
of vertices $u,v$ both in $[G_i]_s$ and $[G_i]_t$, we have
\[
    \Reff_{[G_i]_t}(u,v) \le \exp(2i\eps')\Reff_{[G_0]_t}(u,v) \le
    \exp(2i\eps')\Reff_{[G_0]_s}(u,v) \le \exp(4i\eps') \Reff_{[G_i]_s}(u,v).
\]
Substituting in $\eps' = \eps/(100\ell)$, we get for all $i \le \ell$ and times
$s < t$ that $\Reff_{[G_i]_t}(u,v) \le 2\Reff_{[G_i]_s}(u,v)$ for any pair of
vertices that exist at both times in $G_i$ as required.

\paragraph{Graph size bounds.}
Let $S$ be the set inserted as terminals to the top level at a query.
At every completed update and for all $i$, conditional on the randomness of the preceding levels, we have
% \begin{equation} \label{eq:pf_main_size}
\[
\Ex{i-1}|E(G_i)| \le \frac{|E(G_{i-1})|}{\sqrt{k}} + \Otil \left( k^2 + |S| \right)
% |V(G_i)| = O\left( \frac{|E(G_0)}{k^{i/2}} + k^2 + |S| \right)
\]
% \end{equation} 
% where $|E(G_{i-1})|$ is the current number of edges in $G_{i-1}$.
where we used $\Otil((\ell/\eps)^2)/k \leq 1/\sqrt{k}$.
For the number of vertices, we have, without expectation, that 
\[
|V(G_i)| \le \max\left\{ \Otil\left(\frac{|E(G_{i-1})|}{k}\right), k^2 + |S| \right\}
\]
The additional size $|S|$ comes from the requirement that the set $S$ is protected across all levels.
The other term $k^2$ comes from our stopping condition.
By chaining the expectations, we have
\begin{equation} \label{eq:pf_main_size}
\Ex{}|E(G_i)| \le \frac{|E(G_{0})|}{k^{i/2}} + \Otil \left( k^2 + |S| \right)
,
\quad
\Ex{}|V(G_i)| \le \Otil\left(\frac{|E(G_{0})|}{k^{(i+1)/2}} + k^2 + |S|\right)
\end{equation} 

It remains to justify the number of levels $\ell = O(\sqrt{\log n}).$
For $k = (\ell/\eps)^{C\ell}$, we have
\[
k^{\ell/2} = (\ell/\eps)^{C\ell^2 / 2} \ge 2^{C\ell^2 / 2} \ge \Omega(n^{C/2}).
\]
For a polynomial sequence of edge insertions and queries, the input graph satisfies $|E(G_0)| = \poly(n)$.
For a sufficiently large $C$, we can get $\frac{|E(G_0)|}{k^{\ell/2}} \le 1$ and $\Otil(\frac{|E(G_0)|}{k^{(\ell+1)/2}}) \le 1$, which means that the stopping condition at $2k^2$ is valid for our choice of $\ell$.

\paragraph{Edge capacity ratio bound}
% Let $L_G,R_G$ be the smallest and largest capacities of edges in the graph $G$ so far and let $U = \frac{R_G}{L_G}$.
Let $U$ be the edge capacity ratio of the graph $G_0$ throughout all updates.
% Suppose $U$ is quasi-polynomial in $n$, i.e., $\log U = (\log n)^{O(1)}$.
We show in the following using \Cref{thm:vertex_sparsifier} that every edge capacity ratio at level $i$ is bounded by $U \cdot n^{O(i)}$.
Then, the largest possible capacity ratio in any graph that appears in the data structure can be bounded by that of the last graph, which satisfies
\[
U_{G_{\ell}} \le U n^{O(\ell)}, \qquad 
\log U_{G_{\ell}} \le \log U + O((\log n)^{3/2}) = (\log n)^{O(1)},
\]
for any quasi-polynomially bounded $U$.
To see the bound for each level, note that $|V_i|\le N$ and every stored recursive vertex sparsifier has $|E_i| \le O(M_0 f) = M_0 k^{O(1)} = \poly(N)$ edges, where we note that $f = k^{O(1)}$.
If recursion is used, then $k^2\le\poly(N)$, so $f$ and $(\eps')^{-1}$ are polynomial in $N$; otherwise only the input graph is stored.
Thus \Cref{thm:vertex_sparsifier} gives inductively the bound $U\cdot N^{O(i-1)}\cdot N^{O(1)}=U\cdot N^{O(i)}$.

\paragraph{Total work.}
We start by bounding the expected total recourse throughout the hierarchy.
As observed in \cite{ChenGHPS20}, while the total work bound for each level can exceed the recourse bound by a large multiplicative overhead, such a factor only needs to be applied once throughout the entire hierarchy.
We reproduce this analysis after giving the recourse bound.

When counting the expected total recourse, we also include the size of the graph $G_i$ at initialization.
For simplicity, we omit ``expected'' below while noting that all bounds given below are in expectation.

% Consider a sequence of updates to $G_0$ where $G_0$ has $m_0$ edges before the sequence.
% We assume also that $M_0 \ge m_0$ and let $M = m_0+M_0$ which is an upper bound on the number of edges in $G_0$.
Let $M_0$ be the total number of updates to $G_0$. 
Note that $M_0$ is an upper bound on the number of edges in $G_0$.

For each level $i$, we separate its recourse $M_i$ into two categories: recourse from updates $M^u_i$, which includes rebuilding $G_i$ caused by batch updates from the preceding level; recourse from rebuilds triggered by rebuilds of its preceding level, $M^b_i$.

Consider the first category $M^u_i$.
% By \Cref{thm:vertex_sparsifier} and the graph size bound from \eqref{eq:pf_main_size}, $M^u_i$ can be bounded by $M^u_{i-1} \cdot \Otil((\eps')^{-2}) \le M^u_{i-1} \cdot (\ell/\eps)^O(1)$.
We shall bound it in terms of the total $M_{i-1}$, so that parent initialization is also available to pay for the case where $G_i$ is rebuilt well before exhausting its update budget.
A data structure for $G_i$ starting with $m_0$ edges has expected recourse $\Otil((\eps')^{-2}m_0/k)$ and supports $\Theta(m_0/k)$ updates.
Its starting edge count is at most the initial size of $G_{i-1}$ plus the number of edge insertions before the current rebuild of $G_i$. 
If $G_i$ is forced to rebuild due to exceeding its total number of supported updates, we charge the cost towards the total number of updates it receives, including the batch which causes the rebuild.
Between two rebuilds of $G_{i-1}$, only the last rebuild of $G_i$ can have an unfinished update budget.
Overall, it suffices to show
\[
M_i^u\le \Otil((\eps')^{-2})M_{i-1} \le M_{i-1} \cdot (\ell/\eps)^{O(1)}.
\]

Now consider $M_i^b$.
% For $M^b$, \Cref{thm:vertex_sparsifier} also gives that $M^b_i \le M_{i-1} \Otil((\eps')^{-2}) \le M_{i-1} \cdot (\ell/\eps)^O(1)$ where we very loosely used the full $M_{i-1}$.
Discarding the old $G_i$ and initializing its replacement costs, in expectation, at most $\Otil((\eps')^{-2})$ times the size of $G_{i-1}$, by \Cref{thm:vertex_sparsifier}.
The size of $G_{i-1}$ is always accounted for in $M_{i-1}$.
Summing over parent rebuilds gives the bound
\[
M^b_i \le M_{i-1} \Otil((\eps')^{-2}) \le M_{i-1} \cdot (\ell/\eps)^{O(1)}.
\] 
% After combining, $M_i \le \frac{2}{\sqrt{k}} \cdot M_{i-1}$, which gives a geometric series.
Combining these bounds gives $M_i \le M_{i-1} \cdot (\ell/\eps)^{O(1)}$, where we assume $(\ell/\eps) > 100$--otherwise, $n$ is a constant and one can answer queries on $G_0$ directly.
Thus, after summing across all levels, the total recourse $M$ over all levels is bounded by 
\[
M = M_0 \cdot (\ell/\eps)^{O(\ell)} = M_0 \cdot (\eps^{-1})^{O(\sqrt{\log n} \log \log n)}.
\]

Across all levels, the expected amortized update time is $\poly(k)$ per update by \Cref{thm:vertex_sparsifier}.
Since there are $M$ total updates in this sequence, the total expected work is bounded above by 
\begin{equation} \label{eq:pf_main_update}
M \cdot \poly(k) = (M_0 \cdot (\ell/\eps)^{O(\ell)}) \cdot (\ell/\eps)^{O(\ell)} = M_0 \cdot (\ell/\eps)^{O(\ell)} = M_0 \cdot (\eps^{-1})^{O(\sqrt{\log n} \log \log n)} \le M_0 f,
\end{equation}
for sufficiently large $C'$.
We remark that, for the overall total work, not in expectation, our work budget of $C_w M_0 f$ for each copy ensures that the total work is always bounded by $O(M_0 f r) = M_0 \cdot (\eps^{-1})^{O(\sqrt{\log n} \log \log n)}$ regardless of the expected work of each copy.
The expectation above would be useful in proving the existence of a copy that finishes all given updates.

% The query time consists of updating the data structure with $s = |\supp(\dd)|$ terminals and solving a linear system on $\LL_{G_\ell}$.
% The first part runs in time $s \cdot (\eps^{-1})^{O(\sqrt{\log n} \log \log n)}$ and count towards the total work in updates and measured against the given work budget. 

For solving the inverse quadratic function given a query, the solving part itself does not contribute to the update budget while the terminal insertions associated with the query are counted above.
Since we only solve on a copy with $|E_{\ell}| = \Otil(k^2 + s)$ and the edge capacity ratios are quasi-polynomial, a solver therefore gives $\poly(k,s)$ total work, which is at most $f$ for $s=\Otil(1)$ and sufficiently large $C'$.

\paragraph{High probability guarantee.}
% AI analysis: high probability work and correctness for the construction above.

We separate the analysis into two parts: correctness of all copies of the hierarchy throughout a polynomial number of updates, and, given the total work budget, the existence of at least one copy that has finished all the updates so far and has a small vertex sparsifier at level $\ell$.

For the correctness part, since we are budgeting the total work each copy processes, over $\poly(N)$ updates, the total number of updates ever received over all copies is $\poly(N) \cdot O(f) = \poly(N)$.
Since each data structure from \Cref{thm:vertex_sparsifier} succeeds with high probability in $N$ over at least $1$ update, a union bound over $\ell = O(\sqrt{\log N})$ levels, $O(\log N)$ copies, and $\poly(N)$ updates gives a high probability guarantee for correctness for all copies over the entire update sequence, given that we choose a sufficiently large exponent in the high probability bound of \Cref{thm:vertex_sparsifier}.
Note that for a copy that has not finished all the updates, we only track its correctness in terms of the finished ones so far.

Finally, we consider the work budget and show the existence of a ``good'' copy at every update.
For a fixed total of $M_0$ operations, Markov's inequality and \eqref{eq:pf_main_update} bound the probability of using more than $C_w f M_0$ work by $\frac{1}{C_w}$.
We also have by \eqref{eq:pf_main_size} and Markov's inequality that after completing all updates, the size $|E(G_{\ell})|$ satisfies the required upper bound with probability at least $\frac{7}{8}$ for a sufficiently large $C_w$.
Then, a union bound gives that a copy finishes and produces a vertex sparsifier with $|E(G_{\ell})| \le \Otil(k^2+s)$ with probability at least $\frac{1}{2}$.
By independence between all copies, the probability that all fail is at most $2^{-r}$.
Taking $r$ to be a sufficiently large multiple of $\log N$ and applying a union bound over polynomially many stages of updates gives the existence of a ``good'' copy at every query with high probability.
This completes the proof.
\end{proof}

%-------------------------------------------------------------------------------
\subsection{Dynamic spectral sparsifier with bounded leverage score changes}

In this subsection, we give a dynamic spectral sparsification algorithm that maintains a sparsifier with low recourse, assuming bounded leverage score changes throughout its updates.
This data structure is useful in turning a potentially high recourse vertex sparsifier into a low recourse one. 

\begin{proposition} \label{prop:dynspecspar}
Let $G = (V,E,c)$ be a weighted undirected graph that is a subgraph of $G' = (V',E',c')$ where $V \subseteq V', E \subseteq E'$ and $c = c_E'$.
Let $0 < \eps < 1/2$ and $n$ be an upper bound on the number of non-trivial vertices in $G$.
Let $m_0 = |E(G_0)|$.
Suppose $\Rtil$ is a fixed effective resistance estimation of $G'$ for all pairs of
vertices that ever appear in $V$ that satisfies, for the initial graph $G_0$, $\sum_{e \in G_0} c_e \Rtil(e) \le B$, and $\Rtil$ remains an over-estimation throughout the updates.
There is a data structure that maintains a reweighted subgraph $H$ of $G$
with $O(\eps^{-2}(B+\Delta)\log((m_0+M)N) + \log N)$ edges such that
\[
    \LL_G - \eps \LL_{G'} \pe \LL_H \pe \LL_G + \eps \LL_{G'},
\] 
with edge capacity satisfying $\min_{e \in H} [c_H]_e \ge \min_{e \in G} c_e$ and $\max_{e \in H} [c_H]_e \le 2(m_0+M+1) \cdot \max_{e \in G} c_e$.
The data structure supports batch updates, with operations consisting of vertex or edge
insertions/deletions, where each such operation counts as one update.

The algorithm is correct with high probability against an oblivious adversary with total leverage score insertion mass
\[
    \sum_{t} \sum_{e \textnormal{ inserted in batch } t} c_e \Rtil(e) \le \Delta
\]
over at most $\poly(N)$ updates.
It initializes in time $\Otil(m+n)$ and updates in $O(1)$ time per update, and
the expected total recourse including initialization is $\Otil(\eps^{-2}(B+\Delta)+1)$.
\end{proposition}

The simple dynamic spectral sparsification algorithm is given in
Algorithm~\ref{algo:dynspecspar}.
\begin{algorithm}[!ht]
\caption{$\textsc{DynamicSpectralSparsifier}(G,\Rtil,\eps,M)$}
\label{algo:dynspecspar} 
\begin{algorithmic}[1]
%
% \State $\rho \gets \tbd$
\State Set $\rho \gets \Theta(\eps^{-2}\log((m_0+M)N))$, and $L \gets \ceil{\log_2(m_0+M+1)}$
\State Sample each edge with probability $p_e$, obtained by
rounding $\min\{1,\max\{\rho c_e\Rtil(e),2^{-L}\}\}$ up to the nearest power
of $1/2$, and reweight by $\frac{c_e}{p_e}$ if sampled
\For{each batch of updates}
    \State Remove an existing edge in $H$ if it is removed from $G$
    \State Sample each new edge with probability $p_e$ as above
    % \State Mark all changes as a single batch update in $H$
\EndFor
\end{algorithmic}
\end{algorithm}

\begin{proof}[Proof of \Cref{prop:dynspecspar}]
    Since the updates are oblivious, at every stage of the graph $G$ after a
    batch update or at initialization, the sparsifier is produced by the
    standard leverage score sampling due to Spielman and Srivastava (\Cref{thm:spielman-srivastava}).
    By our choice of $\rho = \Theta(\eps^{-2} \log((m_0+M)N))$, and the assumption that $\Rtil$ remains an
    effective resistance over-estimation, \Cref{thm:spielman-srivastava} gives with high probability over a sequence of polynomially many updates that the spectral error between $H$ and $G$ is bounded by $\eps \LL_{G'}$ as required.
    Note here that we could take $p_e = 1$ for all edges in $E'\setminus E$.
    
    Here, we use a union bound over all batch updates, where each has failure probability $\frac{1}{MN^c}$ by our choice of $\rho$.

    Consider then the running time of the algorithm.
    At initialization, the algorithm independently compresses each existing edge
    in $G$, giving a running time of exactly $O(m)$.
    As each single edge and vertex update counts as one update, and the
    data structure either removes an edge from $H$ for a deleted edge or
    compresses an added edge for each inserted edge, the algorithm runs in
    $O(1)$ time per update.
    % Sampling with probability $2^{-\ell}$ takes one $L$-bit random word by checking whether its first $\ell$ bits are zero.

    We analyze the total recourse and the size of the maintained sparsifier in conjunction.
    For recourse, we track (1) a vertex insertion/deletion, and (2) an edge
    insertion/deletion as one unit of recourse.
    By convention, a vertex deletion must be accompanied by the deletion of all
    of its incident edges.
    % Only endpoints of sampled edges are stored in $H$.  % Thus, vertex deletions are charged to incident sampled edge deletions.
    Similarly, vertex insertions are charged to incident sampled edge insertions, with at most two vertex changes per edge change.
    This allows us to focus on deriving the recourse bound on edges exclusively.

    For a batch update at time $t$ with $q_t$ updates, the expected
    edge recourse can be bounded by
    \[
        2\rho\left(
        \sum_{e \text{ deleted}} c_e\Rtil(e)
        + \sum_{e \text{ inserted}} c_e\Rtil(e)\right)+q_t2^{-L},
    \]
    since $p_e\le 2\rho c_e\Rtil(e)+2^{-L}$.
    Across all batch updates, the total sum of the second term for inserted
    edges can be derived directly from our assumption, giving a value of
    $O(\rho\Delta+1)$.
    For deletion, notice that an edge deleted at time $t$ must be present before
    time $t$.
    It could either be an edge that is present in $H$ after initialization, or
    an edge that was added in a previous update.
    Each sampled edge is deleted at most once during its lifetime. 
    Hence, the number of deletions is bounded by the number of initial edges plus sampled insertions before taking expectations.
    The expected number of initial edges is $O(\rho B+1)$.
    Here, lower bounding the probability by $2^{-L}$ only gives at most $(m_0+M)2^{-L} \le 1$ additional edges over initialization and all updates.
    Thus, the total expected recourse from edge deletion is bounded by the sum of
    the total recourse from edge insertion and the expected number of edges
    initially in $H$, giving a bound of
    $O(\rho(B+\Delta)+1)$.
    When combined, the total expected recourse is $\Otil(\eps^{-2}(B+\Delta)+1)$.
    The recourse bound also trivially gives the size of the sparsifier, which is $\Otil(\eps^{-2}(B+\Delta)+1)$ in expectation.

    To obtain a high probability bound, we use a martingale concentration bound.
    Let $X_i$ be the random indicator for sampling the $i$th edge that appears in the order of updates with probability $p_i$.
    Set $\mu=\sum_i p_i=O(\rho(B+\Delta)+1)$.
    Since the updates are oblivious, $Y_j=\sum_{i\le j}(X_i-p_i)$ is a
    martingale with $|X_i - p_i| \le 1$ and predictable quadratic variation $\sum_{i} \E_i[(X_i-p_i)^2] \le \mu$.
    Freedman's inequality (\Cref{thm:freedman}) gives
    \[
        \Pr[Y_M\ge s]\le \exp\left(-\frac{s^2}{2(\mu+s/3)}\right).
    \]
    Taking $s=\mu+O(\log(N))$ gives with high probability that, at every stage,
    \[
        |E(H)|\le\sum_i X_i=O(\rho(B+\Delta)+\log N).
    \]

    Finally, we consider the lower and upper bounds on the edge capacities of the sparsifier.
    For at most $M$ updates, at most $m_0+M$ edges are sampled, including initialization.
    Since the sampling rule uses at most $L$ levels of half sparsification, every retained edge satisfies
    \[
        c_e\le[c_H]_e=c_e/p_e\le 2^Lc_e\le 2(m_0+M+1)c_e.
    \]
    This proves both weight bounds. 
\end{proof}

%-------------------------------------------------------------------------------
\subsection{Dynamic approximate Schur complement}

In this subsection, we give a dynamic data structure for maintaining an approximate Schur complement under terminal insertions and deletions.
The algorithm is almost identical to that of \cite{DurfeeGGP19}.
The key difference here is that, instead of supporting only terminal insertions, our algorithm supports also terminal deletions under the condition that such a deleted terminal is not a terminal at initialization.

\begin{proposition} \label{prop:dggp_schur}
There is an algorithm that, given as input a weighted undirected graph $G=(V,E,c)$ with $m$ edges, and an initial $k$-hitting set $T=T_0$ for $1 \le k < m$, and $0 < \eps < 1$, maintains a data structure that gives a graph $H$ supported on $T$ such that
\begin{itemize}
    \item $(1-\eps)\SC(G,T) \preceq H \preceq (1+\eps)\SC(G,T)$
    \item $H - G[T]$ is a graph with non-negative edge weights and satisfies
    \[
        (1-\eps)\SC(G-G[T],T) \preceq H-G[T]
        \preceq (1+\eps)\SC(G-G[T],T).
    \]
    \item edge weights are bounded by $\min_{e \in H} [c_H]_e \ge \min_{e \in G} c_e/\Otil(\eps^{-2} m n)$ and $\max_{e \in H} [c_H]_e \le \max_{e \in G} c_e$.
\end{itemize}
The data structure supports the following operations:
\begin{itemize}
    \item \textit{Initialization}: initialize in time $\Otil(m k^4 \eps^{-4})$
    % \item \textit{Terminal insertion}: insert a new terminal to $T$
    % \item \textit{Terminal deletion}: delete a terminal $t$ from $T$ given that $t \notin T_0$ 
    \item \textit{Terminal updates}: insert a new terminal $t$ or delete a terminal $v$ from $T$ given that $v \notin T_0$ with expected amortized recourse $\Otil(\eps^{-2} k^2)$ and update time $\Otil(\eps^{-2} k^3)$.
    % \item \textit{Terminal Insertions}: inserting a new terminal to $T$ in total update time $\Otil(m k^4 \eps^{-4})$ and total recourse $\Otil(m k \eps^{-2})$.
    % \item \textit{Edge updates}: edge insertions and deletions between any pair of vertices in $T$ in $O(1)$ recourse and update time.
    % \yibin{No other edge updates here, since terminal deletion can cause problems} 
    % \gernot{maybe call the terminals by $v$ here?}
\end{itemize}
The algorithm succeeds with high probability over $\poly(N)$ oblivious terminal updates.
\end{proposition}

The key ingredient of the algorithm is terminal random walks. For a graph $G$ and a terminal set $T$, a terminal random walk from $u$ is a random walk that stops upon hitting a vertex in $T$.
A set of $\rho$ terminal random walks is a collection of such terminal random walks, where for each edge $e=(u,v)$ in the graph $G$, we sample independently $\rho$ pairs of terminal random walks from $u,v$.
\cite{DurfeeGGP19} proved it suffices to use $\rho = \Otil(\eps^{-2})$ terminal random walks to compute an $\eps$-approximate Schur complement onto $T$.

% \begin{definition}
%     Let $G$ be a weighted undirected graph and let $0 < k < m$ be a parameter. 
%     A set of $\rho > 1$ terminal random walks is a collection of randomly
%     sampled walks generated as follows:
%     for each edge $e \in E$, generate $\rho$ random walks from its endpoint
%     until it hitting a vertex in $T$.
% \end{definition}

\begin{theorem}[\cite{DurfeeGGP19}] \label{thm:schurapprox}
    Let $G=(V,E,c)$ be an undirected graph with conductance $c$ and $T \subseteq V$ be a set of terminals.
    Sample a set of $\rho$ terminal random walks.
    For each pair of terminal random walks for an edge $e=(u,v) \in G$ where the hitting vertices $x_u,x_v$ are distinct, let $f_e = (x_u,x_v)$ be a multi-edge with conductance
    \[
    c_{f_e} = \frac{1}{\rho} \cdot \frac{1}{(1/c_e) + \sum_{f \text{ traversed in terminal walks}} \frac{1}{c_f}}
    \]
    where an edge $f$ can be traversed multiple times.
    There exists $\rho = O(\eps^{-2} \log (mN))$ such that the resulting graph $H$ satisfies that $\E[H] = \SC(G,T)$ and with high probability
    \[
        (1-\eps)\SC(G,T) \preceq H \preceq (1+\eps)\SC(G,T).
    \]
\end{theorem}

In the following, we show how such terminal random walks can be sampled and maintained efficiently for a terminal set that is a $k$-hitting set.
We start by bounding the length of such terminal random walks in terms of the number of unique vertices in them.

\begin{lemma} \label{lem:termwalk_len}
For a weighted undirected graph $G$, and for $0 < k < m$, let $T$ be a $k$-hitting set of $G$.
A set of terminal random walks to $T$ with $\rho\ge1$ copies starting from the endpoint of each edge satisfies with high probability that each terminates after visiting at most $O(k \log(m\rho N))$ distinct vertices.
\end{lemma}
% \yibin{This is the longest length, but I think the total length should suffice for claiming a total recourse}
\begin{proof}
There are $2m\rho$ independent walks in total.
We show that for each walk, the length measured in distinct vertices is bounded
by $O(k \log(m\rho N))$ with probability at least $1 - \frac{1}{2m\rho N^c}$.
A union bound then gives the desired high probability claim.

By the first item in the definition of a $k$-hitting set and by Markov's
inequality, with probability at least $\frac{1}{2}$, a terminal random walk
starting from any vertex reaches a terminal by visiting at most $2k$ distinct
vertices.
Conditional on its not having reached a terminal, the probability that the random
walk terminates after visiting $2k$ new distinct vertices is at least
$\frac{1}{2}$.
Note that, within the second segment, there could be more than $2k$ distinct
vertices--the probability only increases as more vertices are visited.
By chaining such conditional probabilities, we get that a terminal random walk
visits at most $2k\ceil{\log_2(2m\rho N^c)} = O(k \log(m\rho N))$ distinct vertices
with the claimed probability.
\end{proof}

With bounded length in the number of vertices, approximate samples of such terminal random walks can be sampled efficiently.
\begin{lemma}[\cite{DurfeeGGP19} Section 4.3 and Appendix C] \label{lem:termwalk_sample}
There is an algorithm that, given a weighted undirected graph $G$ with $m$ edges and quasi-polynomially bounded edge weight ratio, and a $k$-hitting set $T$ for $0 < k < m$ and for parameters $\rho \ge 1$, $\eta \in (0,1)$, returns a set of $\rho$ approximate terminal random walks for each edge in the graph.
With high probability, the algorithm returns $(1+\eta)$-approximate resistance length estimations of all terminal random walks at each first appearance of a visited vertex in time $\Otil(m\rho k^4 \eta^{-2})$.
\end{lemma}
% \yibin{let me know if you'd prefer me to switch it to the one in appendix}
\Cref{lem:termwalk_sample} follows from combining the algorithm from Section 4.3 of \cite{DurfeeGGP19} for generating the sequence of unique vertices that appear in a terminal random walk with the exact distribution with the weight sampling algorithm from Appendix C of \cite{DurfeeGGP19} to compute the approximate terminal walk resistance length given a sequence of vertex visits.
The main modification is that, instead of using the length guarantee in terms of the number of unique vertices given by $\beta$-shorted walks, we replace it with the length guarantee from \Cref{lem:termwalk_len} associated with using $k$-hitting sets.
We note also that extending from polynomial edge weight to quasi-polynomial is valid due to a polylogarithmic dependency on the edge weight ratio in running time.

The following lemma is useful in bounding the edge weight ratio in the resulting approximate Schur complement.
\begin{lemma} \label{lem:termwalk_weight}
In the setting of \Cref{lem:termwalk_sample}, except that $T$ can be any non-empty set of vertices, the terminal random walks also satisfy with high probability that the approximate resistance length of each walk is bounded by $O(\frac{mn\log(m\rho N)}{\min_{e \in E} c_e})$. 
\end{lemma}
\begin{proof}
    Since $\eta < 1$, it suffices to prove the true resistance length of each walk is bounded.

    Let the minimum and maximum edge weights be $L = \min_{e \in E} c_e$, $R = \max_{e \in E} c_e$.
    We define the hitting resistance length vector $\hh$ on the vertices such that, for a vertex $v \in V$,
    \[
        \hh(v) = \Ex{}\left( \sum_{t = 0}^{\tau_T - 1} \frac{1}{c_{X_t X_{t+1}}} \vert X_0 = v \right)
    \] 
    where $\tau_T$ is the hitting time to $T$ and $X_t$ is the current vertex of the walk at time $t$.
    For $v \in T$, $\hh(v) = 0$ by default.
    Let $F = V \setminus T$.
    We write $\deg_v$ for the combinatorial degree of $v$.
    Then, we can express $\hh$ recursively using a one-step random walk by
    \[
    \hh(v) = \sum_{u \sim v} \frac{c_{uv}}{d_v}(\frac{1}{c_{uv}} + \hh(u)) =
    \frac{\deg_v}{d_v} + \sum_{u \in F: u \sim v} \frac{c_{uv}}{d_v} \hh(u),
    \]
    for all $v \in F$, which gives
    \[
    \hh_F = \LL_{FF}^{-1} \ddeg_F.
    \]
    The total combinatorial degree is always bounded by $2m$.
    All that is left is to bound the entries of $\LL_{FF}^{-1}$.

    Suppose we contract all vertices in $T$ into a single vertex $t$.
    Then, we can express the Laplacian of the new graph $G'$ by
    \[
    \LL_{G'} = \begin{pmatrix}
    \LL_{FF} & -c(t,F) \\
    -c(t,F) & c(T,F)
    \end{pmatrix}
    \]
    and its pseudoinverse by
    \[
    \LL_{G'}^\dag = 
    \PPi_{F \cup \{t\}}
    \begin{pmatrix}
        \LL_{FF}^{-1} & 0 \\
        0 & 0
    \end{pmatrix}
    \PPi_{F \cup \{t\}},
    \]
    where $\PPi_{F \cup \{t\}} = \II_{F \cup \{t\}} - \frac{1}{|F|+1} \vone_{F \cup \{t\}} \vone_{F \cup \{t\}}^\top$.
    Then, the effective resistance between any vertex $u$ and $t$ is $\bb_{ut}^\top \LL_{G'}^\dag \bb_{ut} = \vone_u^\top \LL_{FF}^{-1} \vone_u$.
    Since the maximum resistance is at most $1/L$, the effective resistance between any $u$ and $t$ is bounded by $\frac{n}{L}$.
    This gives $[\LL_{FF}^{-1}]_{uu} \le \frac{n}{L}$ for all $u \in F$.
    Since $\LL_{FF}^{-1}$ is PSD, we also have for any distinct $u,v \in F$,
    $|[\LL_{FF}^{-1}]_{uv}| \le \sqrt{[\LL_{FF}^{-1}]_{uu}[\LL_{FF}^{-1}]_{vv}} \le \frac{n}{L}$.
    After combining with the total combinatorial degree bound of $2m$, we have
    \[ \hh(v) \le \frac{2mn}{L}, \quad \text{for all } v \in F. \]

    To obtain a high probability bound on the resistance, we use an argument similar to that in the proof of \Cref{lem:termwalk_len}.
    Markov's inequality gives that with probability $\frac{1}{2}$, a terminal random walk terminates with length at most $\frac{4mn}{L}$.
    Then, by chaining conditional failure for $O(\log(m\rho N))$ segments and using a union bound over all walks, we get that all walks terminate with high probability in length $O(\frac{mn \log(m\rho N)}{L})$.
\end{proof}

We note that for each pair of terminal random walk samples, the total resistance length, including the originating edge, is at least $\frac{1}{\max_{e \in E} c_e}$.

We now have all the ingredients to prove \Cref{prop:dggp_schur}.
\begin{proof}[Proof of \Cref{prop:dggp_schur}]
    The algorithm follows almost the same structure as the algorithm from \cite{DurfeeGGP19}.
    It initializes by sampling $\rho$ terminal random walks from each endpoint of each edge.
    The two terminating vertices of a pair of terminal random walks then give a multiedge in the approximate Schur complement, with the weight given by the inverse of the approximate total resistance length of the joint walk scaled by a factor of $\frac{1}{\rho}$.
    Since for any later terminal set $T$, we are guaranteed $T \supseteq T_0$, the terminal random walks can be updated by changing the truncation location to the first hit of set $T$.
    This allows us to perform not only terminal insertions but also deletions.

    % We recall that the algorithm, at initialization, compute $\rho$ terminal random walks starting from each endpoint of each edge. 
    For each terminal random walk, it suffices to record the first appearance of each vertex in the walk and the resistance length estimation of each walk up to each such first appearance.
    This is given by \Cref{lem:termwalk_sample} with resistance estimation factor $\eta = \frac{1}{4}\eps$, which suffices for a $\frac{1}{2}\eps$ approximation for the edge weights.
    Each edge in the approximate Schur complement is given by one copy of the two terminal random walks starting from the endpoints of one of the $\rho$ copies of an edge $e$ in $G$. 
    The weight/conductance of the edge is the inverse of the total resistance length of the two terminal walks and the resistance of the edge, scaled by $1/\rho$.
    The weight lower bound of $\min_{e \in H} [c_H]_e = \min_{e \in G} c_e / \Otil(\eps^{-2} m n)$ is given by \Cref{lem:termwalk_weight} and the choice of $\rho = \Theta(\eps^{-2} \log(m N))$ with a sufficiently large hidden constant ensures that the graph $H^{\mathrm{true}}$ obtained using true terminal-walk resistance lengths satisfies
    \[
        \left(1-\frac{\eps}{2}\right)\SC(G,T)
        \preceq H^{\mathrm{true}} \preceq
        \left(1+\frac{\eps}{2}\right)\SC(G,T)
    \]
    by \Cref{thm:schurapprox}.
    Combining this with the edge weight approximation gives
    \[
        (1-\eps)\SC(G,T) \preceq H \preceq (1+\eps)\SC(G,T).
    \]
    Since terminal random walks are still valid under truncation and all approximation factors hold, these guarantees are given over all updates.

    Since for any edge $e \in G[T]$, its terminal random walks take exactly $0$ steps, we also get
    \[
        (1-\eps)\SC(G-G[T],T) \preceq H-G[T]
        \preceq (1+\eps)\SC(G-G[T],T).
    \]
    A union bound over the polynomially many oblivious terminal updates gives this guarantee throughout the sequence.

    We now focus on the recourse and update time of terminal updates.
    In either case, the algorithm searches for all terminal random walks that visit the terminal $t$ in the original samples to $T_0$.
    For insertion, it then truncates each such walk at the first visit of $t$ if the current terminating vertex is later than $t$.
    For a deletion, since $t \notin T_0$, we instead remove the truncation for those walks and update them to terminate in $T \setminus t$. 
    In either case, the recourse is bounded by the number of distinct walks that visit $t$, which can be bounded by the second item in \Cref{def:hittingSet}.

    Let $Q(v)$ be the total number of distinct terminal random walks that pass through $v$.
    For each vertex $u \notin T_0$, the algorithm samples $\rho \deg_u$ terminal random walks starting from $u$.
    Then, 
    \[
        \Ex{}(Q(v)) = \rho \cdot \Gamma_{T_0}(v) \le \Otil(\eps^{-2}k^2)
    \]
    given our choice of $\rho = \Otil(\eps^{-2})$, which gives the expected recourse per update.
    By \Cref{lem:termwalk_len}, each walk has $\Otil(k)$ distinct vertices, so scanning each affected walk gives an expected update time of $\Otil(\eps^{-2}k^3)$.
\end{proof}

%-------------------------------------------------------------------------------
\subsection{Dynamic low recourse vertex sparsifier}
% \gernot{maybe we should give this subsection a different name?}
% \subsubsection{Proof of \Cref{thm:vertex_sparsifier}}
% \begin{proof}[Proof of \Cref{thm:vertex_sparsifier}]

\begin{algorithm}[!t]
\caption{$\textsc{DynamicVertexSparsifier}(G, k, \eps, S)$} \label{algo:dynsc}
\begin{algorithmic}[1]
\State Compute a 2-approximate all-pairs ER over-estimation $\Rtil$ for $G_0$
\State Initialize a copy of \Cref{thm:dynamicterminals}, insert $S_0=S$, and let $C_0'$ be its current terminal set. Discard this copy
\State Let $C_0 = C_0' \cup S_0$ and $T_0 = C_0$
\State Initialize a fresh independent copy of \Cref{thm:dynamicterminals} and insert $C_0$. Let $C$ be its current terminal set and set $T=C$
\State Initialize $\Ktil_b$ on $C_0$ using \Cref{prop:dggp_schur} with approximation factor $\frac{\eps}{4}$, then insert $C\setminus C_0$.
\State Set edge sets $I$ and $D$ to empty sets.
% \State $H_2 \gets$ empty graph
\State Initialize $\Htil_b$ on $\Ktil_b - G_D$ using \Cref{prop:dynspecspar} with approximation factor $\frac{\eps}{4}$, $4\Rtil$, and an upper bound of $W = \Otil(\eps^{-2}m_0^2n_0)$ for the number of supported updates.
\State The output graph is $H = \Htil_b + G_I$.
\For{each batch of updates not exceeding the total number of supported updates}
    \State Update $I$ and $D$ with the inserted edges and deleted edges. If an edge in $I$ is deleted from $G$ in the batch, we delete it from $I$ instead. Perform the same check on $D$
    \State Collect all vertices $O$ involved in the batch updates
    \State For $O \cap V_0$, do terminal insertions to the $k$-hitting set $C$
    \State Update $T$ to $T = (C \cap V) \cup (V \setminus V_0)$
    \State Update $\Ktil_b$ with the new hitting set $C$
    \State Update $\Htil_b$ by all edge changes in $\Ktil_b - G_D$
    \State Collect all updates to $H$ and $T$ and send them as a batch update 
\EndFor
\end{algorithmic}
\end{algorithm}

We state the full algorithm below.
There are three layers of data structures that the algorithm maintains.

The first layer is the $k$-hitting set algorithm from \Cref{thm:dynamicterminals} that takes the initial graph $G_0$ and maintains a $k$-hitting set $C \subseteq V_0$ on $G_0$ under terminal additions to $V_0$.
Note that the data structure crudely does not change the input graph and only performs terminal insertions.
The terminal set $T$ is taken always as $(C \cap V) \cup (V \setminus V_0)$.
Note that $V_0 \setminus V$ can be non-empty.

The second layer is a dynamic approximate Schur complement algorithm from \Cref{prop:dggp_schur}, modified from \cite{DurfeeGGP19}, which is maintained using terminal random walks.
The graph $G$ satisfies the decomposition $G = G_0 + G_I - G_D$, where $G_I$ corresponds to inserted edges while $G_D$ corresponds to deleted edges.
The edge sets $I$ and $D$ are always disjoint.
The approximate Schur complement $\Ktil_b$ is maintained to satisfy
\[
    \left(1-\frac{\eps}{4}\right)K_b \preceq \Ktil_b
    \preceq \left(1+\frac{\eps}{4}\right)K_b,
    \qquad K_b=\SC(G_0,C).
\]
We show in \Cref{lem:kb_equiv} that the true Schur complement $K = \SC(G,T) = K_b - G_D + G_I$.
Let $H_b = K_b - G_D$ be its subgraph without inserted edges and let the corresponding approximation be $\Hhat_b = \Ktil_b - G_D$.

The last layer is a dynamic spectral sparsifier maintained by the data structure in \Cref{prop:dynspecspar} that takes edge updates from $\Hhat_b$ and produces a graph $\Htil_b$ that approximates $\Hhat_b$ with small spectral error when measured in the overall Schur complement $K$.

Given $G_0$ and $S$, we first run \Cref{thm:dynamicterminals} with set $S_0=S$, obtain $C_0'$, and discard this copy.
We set $C_0=C_0'\cup S_0$ and insert $C_0$ into a fresh independent copy and let $C$ be the resulting $k$-hitting set.
This step ensures that $C_0\subseteq C$ throughout all later updates.
Conditioned on $C_0$, the second copy's complete insertion sequence is oblivious and has $\Otil(m_0/k)$ requests, including those made during initialization.
For the terminal walks, we use $C_0$ as the fixed terminal set initially.
We then insert $C\setminus C_0$ into the approximate Schur complement before initializing the final sampler.

% With $T_0 \subseteq V_0$, we compute a set of $\Otil(\eps^{-2})$ terminal random walks with resistance weight approximation factor $\eta = \tbd$.

Given a batch of updates, consisting of vertex/edge insertions/deletions and terminal insertions, the algorithm processes them as follows.
The algorithm first updates the disjoint sets $I$ and $D$, which are maintained exactly as the sets of edges inserted/deleted so far in $G$.

We then update the $k$-hitting set $C$ while keeping the input graph $G_0$ fixed.
The inserted terminals are exactly all the vertices involved in the batch updates $O$ that overlap with $V_0$, i.e., $O \cap V_0$.
To be more specific, for an edge insertion/deletion, both incident vertices are included in $O$.
The output terminal set $T$ is updated accordingly.
% In particular, for all deleted vertices in $V_0$, since all of their incident edges must also be deleted, the algorithm adds their incident vertices as terminal insertions to the $k$-hitting set.
% The algorithm also treats vertex insertions and terminal insertions as terminal insertions to the hitting set data structure.
% For an edge insertion, the algorithm inserts the two endpoints of the edge as terminals.

The terminal changes to $C$ are sent as updates to the approximate Schur complement $\Ktil_b$.
Since $C \supseteq C_0$, the terminal random walks are valid and can be updated by changing the short-cutting locations.
After all changes to $\Ktil_b$ are processed by the data structure from \Cref{prop:dggp_schur}, these updates are sent to the data structure from \Cref{prop:dynspecspar} to obtain the final low recourse sparse Schur complement.
For each batch, we pass only the change from the old edge to the final edge for each sampled pair of terminal random walks.
We send the net edge changes of $\Hhat_b=\Ktil_b-G_D$ after subtracting $G_D$ so that deleted vertices are isolated before updates can reach the final dynamic sparsifier.
Then, the sparsifier uses the fixed effective resistance estimates $4\Rtil$, whose validity is given in \Cref{lem:vspar_1}.

\begin{lemma} \label{lem:kb_equiv}
In the setting of \Cref{thm:vertex_sparsifier}, Algorithm~\ref{algo:dynsc} ensures that
the induced Schur complement satisfies $K = \SC(G,T) = (K_b + G_I - G_D)[T]$, and $H_b = K_b - G_D$ is a subgraph with edges supported on $C \cap V$.
\end{lemma}
\begin{proof}
Let $\widehat T=C\cup(V\setminus V_0)$ and retain deleted vertices as singletons.
Both $G_I$ and $G_D$ are supported on $\widehat T$.
Thus, linear algebraically, 
\[
    \SC(\LL_G,\widehat T)
    =\SC(\LL_{G_0},\widehat T)+\LL_{G_I}-\LL_{G_D}
    =\LL_{K_b}+\LL_{G_I}-\LL_{G_D}.
\]
Restricting to $T$ drops only the singletons in $\widehat T\setminus T$, giving the claimed equality.
Since all vertices in $V_0 \setminus V$ must be singletons in $G$, it must be the case that $K$ has $V_0 \setminus V$ as singletons.
There can only be more singletons in $H_b$ than in $K$, as $H_b$ is a subgraph of $K$ by definition.
Thus, $H_b$ is supported on $C \cap V$.
\end{proof}

% \begin{lemma} \label{lem:k1_equiv}
% Under the assumptions of \Cref{thm:vertex_sparsifier}, Algorithm~\ref{algo:dynsc} satisfies for the graph $G_1 = G[V \cap V_0]$
% the induced Schur complement $K_1 = \SC(G,T)[T_{\text{org}}]$ is a Schur complement of $G_1$, i.e., $K_1 = \SC(G_1,T_{\text{org}})$.
% \end{lemma}
% \begin{proof}
% The graphs $K_1$ and $K_2$ satisfies $K_1 + K_2 = \SC(G,T)$ by construction.
% Let $G_2$ be edge disjoint from $G_1$ such that $G = G_1 + G_2$.
% We claim that $G_2 = K_2$.
% Notice that the additional terminal set $T_{\text{add}} = T \setminus V_0$ always.
% For each edge in $G_2$, it must be incident to $T_{\text{add}}$.
% Furthermore, our algorithm ensures that for each such edge, both endpoints of the edge are included in the terminal set.
% Thus, each edge in $G_2$ is supported on $T$ and that $K_2 = G_2$.
% 
% Then, $\SC(G,T) = \SC(G_1 + G_2, T) = \SC(G_1,T) + G_2 = \SC(G_1,T_{\text{org}}) + K_2$, where the equality of $\SC(G,T) = \SC(G_1, T_{\text{org}})$ follows since $T \cap (V \cap V_0) = T_{\text{org}}$ giving us the desired relation $K_1 = \SC(G_1,T_{\text{org}})$.
% \end{proof}

\begin{lemma} \label{lem:vspar_1}
Under the assumptions of \Cref{thm:vertex_sparsifier},
let $L,R$ be the minimum and maximum edge weights of $G$.
Algorithm~\ref{algo:dynsc} ensures that with high probability throughout all updates, the graphs $\Hhat_b,\Khat$ have the following properties:
\begin{enumerate}
    % \item $\Ktil_b$ is a $\frac{\eps}{4}$-spectral approximation of $K_b = \SC(G_0,C)$.
    \item $\Hhat_b = \Ktil_b - G_D$ has no negative edge weights and is supported on $C \cap V$, and satisfies
    \[
        \left(1-\frac{\eps}{4}\right)H_b \preceq \Hhat_b
        \preceq \left(1+\frac{\eps}{4}\right)H_b.
    \]
    \item the edge weights in $\Hhat_b$ are bounded by 
    \[
        \min_{e \in \Hhat_b}[c_{\Hhat_b}]_e \ge L / \Otil(\eps^{-2}m_0 n_0) \quad
        \max_{e \in \Hhat_b}[c_{\Hhat_b}]_e \le R,
    \]
    \item the total expected recourse of $\Hhat_b$ is $\Otil(\eps^{-2}m_0 k)$.
    \item $4\Rtil_e$ is a valid effective resistance over-estimation on $\Khat = \Hhat_b + G_I$ for vertices in $T \cap V_0$,
    \item the total expected leverage score insertion mass to the data structure for $\Htil_b$ is
    \[
    \Ex{}\rbrack{\sum_{t} \sum_{e \textnormal{ inserted into } (\Hhat_b)_t} c_e \cdot 4\Rtil(e)} \le \Otil(m_0/k).
    \]
\end{enumerate}
\end{lemma}
\begin{proof}
The validity of the graph $\Hhat_b=\Ktil_b-G_D$ and the inequalities
\[
    \left(1-\frac{\eps}{4}\right)H_b \preceq \Hhat_b
    \preceq \left(1+\frac{\eps}{4}\right)H_b
\]
follow from \Cref{prop:dggp_schur} and \Cref{lem:kb_equiv}.
Indeed, $G_D\subseteq G_0[C]$, and the exact contribution
$G_0[C]-G_D$ is non-negative, so item 2 of \Cref{prop:dggp_schur} applies.
The edge weight conditions are also given directly by \Cref{prop:dggp_schur}.

\Cref{prop:dggp_schur} also gives the total recourse $\Otil(\eps^{-2}m_0k)$ of $\Hhat_b$, where we note that the total recourse to the set $C$ is bounded by $\Otil(m_0/k)$ as given by item 3 in \Cref{thm:dynamicterminals}.
Note that the initial insertions of $C\setminus C_0$ also only contributed $\Otil(m_0/k)$, so their recourse is covered by the same bound.

By $2$-approximation, $\Rtil$ satisfies initially that for any pair of vertices $u,v \in V_0$, $\Reff_{G_0}(u,v) \le \Rtil(u,v) \le 2\Reff_{G_0}(u,v)$.
Since
\[
    \left(1-\frac{\eps}{4}\right)H_b \preceq \Hhat_b
    \preceq \left(1+\frac{\eps}{4}\right)H_b,
\]
adding $G_I$ gives
\[
    \left(1-\frac{\eps}{4}\right)K
    \preceq \Khat=\Hhat_b+G_I
    \preceq \left(1+\frac{\eps}{4}\right)K,
\]
where $K=H_b+G_I$.
Then, $\Reff_{\Khat}(u,v) \le 2 \Reff_K(u,v) = 2\Reff_G(u,v)$ for any pair of distinct vertices $u,v$ in $T$, since $\eps < 1$ and $K = \SC(G,T)$.
We have by the assumption of \Cref{thm:vertex_sparsifier} that $\Reff_G(u,v) \le 2 \Reff_{G_0}(u,v)$ for distinct $u,v \in V \cap V_0$.
Combining all inequalities above, we get
\[
\Reff_{\Khat}(u,v) \le 2\Reff_{G}(u,v) \le 4\Reff_{G_0}(u,v) \le 4\Rtil(u,v) 
\]
for all distinct $u,v \in T\cap V_0$, as required.

All that is left to show is the leverage score insertion mass bound.
Firstly, we observe that deleting an edge of $G_D$ restores an original edge in $\Hhat_b$.
Each restoration contributes at most $4c_e\Rtil(e)\le8c_e\Reff_{G_0}(e)\le8$. 
Thus, these changes contribute $O(m_0/k)$ insertion mass in total.
The rest of the leverage insertion mass is given by \Cref{thm:dynamicterminals}.
We index the terminal sets from $C_1$, the set after initialization, and each later request changes $C_{t-1}$ to $C_t$ for $t\ge2$.
% The rest of the insertions masses are accounted for these later changes.

We ignore the resistance length approximation for now and consider using true resistance length when sampling the approximate Schur complement as in \Cref{thm:schurapprox}.
All the analysis here is conditioned on $C_0$.
Note that, since $C_0$ is produced using \Cref{thm:dynamicterminals}, conditional on the success of the algorithm, the set $C_0$ is a $k$-hitting set of the graph $G_0$. 
% We first condition on $C_0$.
The rest of the analysis is conditional on $C_0$.
% The reset of the terminal insertions are independent of the sampled walks once $C_0$ is fixed.
With true resistance lengths, the expected sampled Schur complement then equals the exact Schur complement.
% For simplicity, we assume that the resistance lengths are given exactly and bound the total edge leverage score insertion mass using these true lengths.

Consider edges inserted into the approximate Schur complement that are incident to $C_t \setminus C_{t-1}$.
The total expected insertion mass of such edges is at most
\[
\sum_{v \in C_t \setminus C_{t-1}} \ell_{C_t}^{G_0}(v).
\]

Otherwise, an inserted edge $f_t$ must have both endpoints in $U = C_{t-1} \cap C_t$.
% Consider otherwise and let $F$ be the set inserted edges.
Let $F$ be the set of such edges.
At time $t-1$, at least one of the two terminating vertices of the pair of terminal random walks corresponding to $f_t$ must be in $C_{t-1} \setminus C_t$.
We first consider only deleting $C_{t-1} \setminus C_t$, so that the resulting terminal set is $U$.
With the same sampled terminal random walks, every edge in $F$ is also created by this update, with the same endpoints and true resistance length.
Note that since both endpoints after the original update are in $U$, both walks reach $U$ without visiting any vertex in $C_t \setminus C_{t-1}$.
However, deleting terminals without inserting $C_t \setminus C_{t-1}$ can create additional edges.
Taking the expectation of the edges created by this deletion-only update therefore gives
\[
\Ex{}[\LL_F] \pe \SC(G_0, U) - \SC(G_0,C_{t-1})[U],
\]
where $\SC(G_0,C_{t-1})[U]$ is the Schur complement induced on $U$.
Then, the expected insertion mass of $F$ can be bounded by
\begin{align*}
&\Ex{} \sum_{f \in F}c_f \Reff_{G_0}(f)
\\
\le& \sum_{f \in \SC(G_0,U)} c_f \Reff_{G_0}(f)
- \sum_{\substack{f \in \SC(G_0,C_{t-1}):\\ f \in U \times U}} c_f \Reff_{G_0}(f)
\\
=& \sum_{f \in \SC(G_0,U)} c_f \Reff_{\SC(G_0,U)}(f) 
- \sum_{f \in \SC(G_0,C_{t-1})} c_f \Reff_{\SC(G_0,C_{t-1})}(f) 
+ \sum_{\substack{f \in \SC(G_0,C_{t-1}):\\ f \ni C_{t-1}\setminus C_t}} c_f \Reff_{G_0}(f)
\\
\le& \sum_{v \in C_{t-1}\setminus C_t} \ell_{C_{t-1}}^{G_0}(v)
\end{align*}
Here we use resistance preservation (\Cref{fact:schurComplementPreservesQuadraticform}) and Foster's identity (\Cref{lma:foster}) componentwise. 

After combining both parts, the expected leverage score insertion mass using true resistance length over all steps is 
\[
\Ex{} \sum_t \left(\sum_{v \in C_t\setminus C_{t-1}} \ell_{C_t}^{G_0}(v) + \sum_{v \in C_{t-1}\setminus C_t} \ell_{C_{t-1}}^{G_0}(v)\right)
\le 
\Otil(m_0/k)
\]
by item 2 of \Cref{thm:dynamicterminals}.
The approximate resistance lengths change the bound by at most a factor of $2$ and $4\Rtil(e) \le 8\Reff_{G_0}(e)$ for any edge in $V_0$ as we established before.
Thus,
\[
\Ex{} \left( \sum_t \sum_{e \text{ inserted into } (\Hhat_b)_t} c_e \cdot 4 \Rtil(e) \right)
= \Otil(m_0/k).
\]

There are at most $m_0$ input batches and $2n_0$ terminal changes per batch, hence at most $2n_0(m_0+1)$ terminal updates, including the initial change from $C_0$ to $C$.
There are $2m_0\rho$ sampled terminal random walks, where $\rho=\Otil(\eps^{-2})$, and each terminal change causes at most $2m_0\rho$ edge updates.
Including the changes from $G_D$, the total is $\Otil(\eps^{-2}m_0^2n_0)$ and fits the supported number of updates $W$.
A union bound gives the required correctness throughout the sequence with high probability.
\end{proof}

% \begin{lemma} \label{lem:vspar_2}
% Assume all assumptions of \Cref{thm:vertex_sparsifier}. 
% Let $L,R$ be the minimum and maximum edge weights of $G$.
% Algorithm~\ref{algo:dynsc} satisfies that with high probability throughout all updates that the graphs $\Htil_b,H_2$ has the following properties
% \begin{enumerate}
%     \item $H = \Htil_b+G_I$ is a $\frac{\eps}{4}$-spectral approximation to $\Khat = \Hhat_b + G_I$, 
%     \item the edge weights in $\Htil_b$ are bounded by $\min_{e \in H_1}[c_{H_1}]_e \ge \min_{e \in G} c_e \ge L / \tbd$ and $\max_{e \in H_1}[c_{H_1}]_e \le R \cdot \tbd$
%     \item $\Htil_b$ has $\tbd$ number of edges
%     \item $\Htil_b$ has expected total recourse $\tbd.$
% \end{enumerate}
% \end{lemma}
\begin{proof}[Proof of \Cref{thm:vertex_sparsifier}]
By the high probability guarantees in \Cref{lem:vspar_1,prop:dynspecspar}, a union bound over the entire sequence gives the required high probability bound for \Cref{thm:vertex_sparsifier} as well.

For the spectral and capacity bounds, we condition on the success of the $k$-hitting set terminals and the guarantees in \Cref{lem:vspar_1}.
% For expected bounds, we condition on the input to each data structure and then average.
For simplicity, we omit the subscript in $m_0$ and just use $m$.
This is valid since the total number of edges in the graph is bounded by $O(m)$ over only $m_0 / 2k$ total updates.

Then, the size of the terminal set $C$ is bounded by $\Otil(m/k)$ using \Cref{thm:dynamicterminals}.
Since there are a total of $\Otil(m/k)$ updates to the data structure, and each update can only add at most $O(1)$ vertices to $V \setminus V_0$, we also have $|T| \le |C| + |V \setminus V_0| \le \Otil(m/k)$.
Similarly, $|I|,|D| \le \Otil(m/k)$.

We now show that
\[
    (1-\eps)\SC(G,T) \preceq H \preceq (1+\eps)\SC(G,T).
\]
It suffices to prove
\[
    \left(1-\frac{\eps}{4}\right)\Khat \preceq H
    \preceq \left(1+\frac{\eps}{4}\right)\Khat.
\]
Indeed, $\Khat=\Hhat_b+G_I$ and $K=H_b+G_I$, so the inequalities
\[
    \left(1-\frac{\eps}{4}\right)H_b \preceq \Hhat_b
    \preceq \left(1+\frac{\eps}{4}\right)H_b
\]
give
\[
    \left(1-\frac{\eps}{4}\right)K \preceq \Khat
    \preceq \left(1+\frac{\eps}{4}\right)K.
\]
Combining these bounds yields
\begin{align*}
    (1-\eps)K &\preceq \left(1-\frac{\eps}{4}\right)^2K \preceq H,\\
    H &\preceq \left(1+\frac{\eps}{4}\right)^2K \preceq (1+\eps)K,
\end{align*}
where $K=\SC(G,T)$ and $0<\eps<1/2$.

It remains to prove the claimed bounds on $H$ relative to $\Khat$.
By \Cref{lem:vspar_1}, $4\Rtil$ is an effective resistance over-estimation of $\Khat = \Hhat_b + G_I$ on $T \cap V_0$.
Applying \Cref{prop:dynspecspar} to $\Hhat_b$ with ambient graph $\Khat$ gives
\[
    \LL_{\Hhat_b}-\frac{\eps}{4}\LL_{\Khat}
    \preceq \LL_{\Htil_b}
    \preceq \LL_{\Hhat_b}+\frac{\eps}{4}\LL_{\Khat}.
\]
Adding $G_I$ and using $H=\Htil_b+G_I$ gives
\[
    \left(1-\frac{\eps}{4}\right)\Khat \preceq H
    \preceq \left(1+\frac{\eps}{4}\right)\Khat,
\]
as required.

Consider the number of edges in $H$.
Conditional on the input batches to the final dynamic spectral sparsifier, \Cref{prop:dynspecspar} gives the expected size of the sparsifier.
The initial mass is $O(|C|)$ at sampler initialization, by resistance preservation (\Cref{fact:schurComplementPreservesQuadraticform}), spectral approximation (\Cref{prop:dggp_schur}), and Foster's identity (\Cref{lma:foster}).
\Cref{lem:vspar_1} and $|C|=\Otil(m/k)$ then give $\Ex{}|E(\Htil_b)|=\Otil(\eps^{-2}m/k)$.
Since $|I|=\Otil(m/k)$, the same expected size bound holds for $H$.

For the edge weight ratio, let $L_H$ be the minimum edge weight in $H$ and $R_H$ the maximum.
Then, we get from \Cref{lem:vspar_1} and \Cref{prop:dynspecspar} that throughout the updates, the lower and upper bounds are $L_H \ge L_G / \Otil(\eps^{-2}mn_0)$ and $R_H \le R_G \cdot \Otil(\eps^{-2}m^2n_0)$.
For the upper bound, the sparsifier starts with at most $m\rho$ edges and receives at most $W=\Otil(\eps^{-2}m^2n_0)$ updates as proven above.
Then, the overall edge weight ratio is $U_H = U \cdot \Otil(\eps^{-4}m^3n_0^2)$.

Consider the total recourse of $H$ and $T$.
The total recourse of $T$, including initialization, is $\Otil(m/k)$ by the size and recourse bounds on $C$ and the number of vertex updates.
Recall again that the total recourse on $G_I$ is bounded by $\Otil(m/k)$.
The total expected recourse of $\Htil_b$ is bounded using \Cref{prop:dynspecspar} with the size $|C| \le \Otil(m/k)$ and the total leverage insertion mass given by \Cref{lem:vspar_1}, yielding a total expected recourse of $\Otil(\eps^{-2}m/k)$.

The two hitting-set copies take $\Otil(mk^{\conout})$ total work.
The initial insertions of $C\setminus C_0$ into the Schur complement take $\Otil(\eps^{-2}mk^2)$ time.
Together with constructing the walk samples (\Cref{lem:termwalk_sample}), the final sampler (\Cref{prop:dynspecspar}), and the resistance estimates (\Cref{thm:resistance_oracle}), initialization takes $\Otil(m(k^{\conout}+k^4\eps^{-4}))$ time.

Finally, we analyze the total update time.
For the terminal set $C$, the total update time $\Otil(m \cdot k^c)$ is given by \Cref{thm:dynamicterminals}, for some universal constant $c$.
The total update time of $\Ktil_b$ or $\Hhat_b$ follows by applying the total recourse $\Otil(m/k)$ of $C$, given by \Cref{thm:dynamicterminals}, to \Cref{prop:dggp_schur}, giving us an update time of $\Otil(\eps^{-2} m k^2)$.
Lastly, on $\Htil_b$, the expected total update time follows from the expected recourse bound on $\Hhat_b$ of $\Otil(\eps^{-2} m k)$ from \Cref{lem:vspar_1} and \Cref{prop:dynspecspar}, giving us $\Otil(\eps^{-2} m k)$.
After combining everything together, the expected total update time is bounded by $\Otil(m(k^c + k^2 \eps^{-2}))$.
This completes the proof.
\end{proof}

\paragraph{AI Disclosure.}
OpenAI's ChatGPT (versions 5.4, 5.5, 5.6, and 6) was used during the development of this work.
The authors independently formulated the problem in \Cref{thm:dynamicterminals} and observed that a data structure satisfying its requirements would yield the main result via the reduction described in \Cref{sec:hierarchy}.
Subsequent iterative discussions with ChatGPT contributed to identifying the leverage-degree query data structure of \Cref{thm:levdeg} as a key ingredient.
Given a formulation of this data-structure problem by the authors, ChatGPT 5.6 produced a preliminary solution, which the authors subsequently simplified and refined.

The authors further observed that, by applying a standard batching reduction for dynamic data structures, it suffices to prove \Cref{thm:init_terminals} and \Cref{thm:batch_terminals} separately.
These two subproblems, together with the leverage-degree query data structure and additional insights developed throughout the project, were then presented to ChatGPT 6 Astra, which in a back and forth conversation with the authors produced preliminary proofs for both.
The authors subsequently refined and combined these proofs to establish \Cref{thm:dynamicterminals}.

The authors take full responsibility for the correctness of all results and proofs presented in this paper.

% \input{Human Write-up/stable_terminals_draft}
%\newpage
%\input{Human Write-up/query_datastructure_overview}

\newpage
\printbibliography 
\newpage
\appendix

\section{Appendix}

We need the following slightly modified lemma from \cite{DurfeeGGP19}. While there it was only proven for undirected graph, it is easy to see that similar arguments work for directed graphs.
\begin{lemma}\label{lma:local_rw_sample}[See \cite{DurfeeGGP19}]
    Let $G = (V, E, c)$ be a (directed) graph with (quasi-)polynomially bounded capacity ratio, and suppose that it has maximum (combinatorial) out-degree $\Delta$. Let $t\geq 1$ be an integer, let $v\in V$, and let
    $\Box\in V$ be a designated stopping vertex. Assume that a conductance-weighted random walk started at $v$ almost surely either visits $t$ distinct vertices or reaches $\Box$. Then there is an algorithm that samples exactly the ordered sequence $(v = v_1, v_2, \ldots, v_t)$, where $v_i$ is the $i$-th distinct vertex visited by a conductance-weighted random walk started at $v$. The algorithm can also return, for each $i\geq 2$, the edge traversed when $v_i$ is first reached. The algorithm runs in time $\Otil(\poly(\Delta, t))$.
\end{lemma}

\subsection{Proof of MWU lemma}\label{sec:mwu_proof}

\begin{proof}[Proof of \Cref{lma:stochastic-mwu}]
Let $\mathcal F_t$ denote the history after round $t$, so that
$\mathcal F_{t-1}\subseteq\mathcal G_t\subseteq\mathcal F_t$.
The sample count $N_t$ is determined before sampling and is included
in $\mathcal G_t$. We assume $0<\eta\leq1/[2(\rho+\delta)]$.
Write
\[
    R:=\rho+\delta,\qquad
    S_t(v):=\sum_{i=1}^{N_t}Y_{t,i}(v),\qquad
    m_t(v):=\sum_{i=1}^{N_t}\E[Y_{t,i}(v)\mid\mathcal G_t],
    \qquad Z_t:=\sum_vw_t(v).
\]
The bias assumption implies
\[
    |m_t(v)-g_t(v)|\leq\delta,
    \qquad |m_t(v)|\leq R,
    \qquad \sum_vp_t(v)m_t(v)\leq\alpha+\delta.
\]
So also $m_t(v)$ - the expectation of our \emph{biased} stochastic feedback - satisfies both a width bound ($|m_t(v)| \leq R$), as well as an average case bound ($\sum_v p_t(v) m_t(v) \leq \alpha + \delta$), losing just the additional bias term $\delta$ in comparison to the exact feedback vector $g_t$.

We first establish a conditional exponential-moment bound for a batch.
For either sign $s\in\{-1,1\}$, the inequality $e^x\leq1+x+x^2$
for $|x|\leq1/2$, together with $|\eta Y_{t,i}(v)|\leq1/2$, gives
\begin{align*}
    \E[e^{s\eta Y_{t,i}(v)}\mid\mathcal G_t]
    &\leq1+s\eta\E[Y_{t,i}(v)\mid\mathcal G_t]
               +\eta^2\E[Y_{t,i}(v)^2\mid\mathcal G_t]\\
    &\leq\exp\left(
        s\eta\E[Y_{t,i}(v)\mid\mathcal G_t]
        +\eta^2\E[Y_{t,i}(v)^2\mid\mathcal G_t]
    \right).
\end{align*}
Conditional independence within the batch and the second-moment
assumption therefore imply
\begin{align}
    &\E[e^{s\eta S_t(v)}\mid\mathcal G_t]
    =\prod_{i=1}^{N_t}
      \E[e^{s\eta Y_{t,i}(v)}\mid\mathcal G_t]\notag\\
    &\leq \exp\left(s\eta \sum_{i=1}^{N_t} \E[Y_{t, i}(v) | \mathcal{G}_t] +\eta^2 \sum_{i=1}^{N_t} \E[Y_{t, i}(v)^2 | \mathcal{G}_t]\right) \leq \exp\left(s\eta m_t(v)+\eta^2\nu\right).
    \label{eq:full-stochastic-mwu-batch-mgf}
\end{align}

We next bound the total weight. The update rule gives
\[
    Z_t=\sum_v w_{t-1}(v) e^{\eta S_t(v)} = Z_{t-1}\sum_vp_t(v)e^{\eta S_t(v)}.
\]
Using \eqref{eq:full-stochastic-mwu-batch-mgf} with $s=1$, followed by
$|\eta m_t(v)|\leq\eta R\leq1/2$, we obtain
\begin{align*}
    \E[Z_t\mid\mathcal G_t]
    &\leq Z_{t-1}e^{\eta^2\nu}\sum_vp_t(v)e^{\eta m_t(v)}\\
    &\leq Z_{t-1}e^{\eta^2\nu}
       \left(1+\eta\sum_vp_t(v)m_t(v)
                   +\eta^2\sum_vp_t(v)m_t(v)^2\right)\\
    &\leq Z_{t-1}e^{\eta^2\nu}
       \left(1+\eta(\alpha+\delta)+\eta^2R^2\right)\\
    &\leq Z_{t-1}
       \exp\left(\eta(\alpha+\delta)+\eta^2(\nu+R^2)\right).
\end{align*}
Since $Z_{t-1}$ is $\mathcal F_{t-1}$-measurable, the tower property
and $Z_0=n$ imply
\[
    \E[Z_T] \leq n\exp\left(
        \eta T(\alpha+\delta)+\eta^2T(\nu+R^2)
    \right).
\]
By Markov's inequality, with probability at least $1-\gamma/2$,
\begin{equation}
    \log Z_T
    \leq\eta T(\alpha+\delta)+\eta^2T(\nu+R^2)
         +\log\frac{2n}{\gamma}.
    \label{eq:full-stochastic-mwu-total-tail}
\end{equation}

To control the feedback error of each coordinate, apply
\eqref{eq:full-stochastic-mwu-batch-mgf} with $s=-1$:
\begin{align*}
    \E[e^{\eta(g_t(v)-S_t(v))}\mid\mathcal G_t]
    &\leq\exp\left(\eta(g_t(v)-m_t(v))+\eta^2\nu\right)\\
    &\leq\exp\left(\eta\delta+\eta^2\nu\right).
\end{align*}
For each $v$, define the nonnegative process
\[
    H_t(v):=\exp\left(
        \eta\sum_{j=1}^t(g_j(v)-S_j(v))
        -t\eta\delta-t\eta^2\nu
    \right),\qquad H_0(v)=1.
\]
The preceding bound shows that
$\E[H_t(v)\mid\mathcal G_t]\leq H_{t-1}(v)$.
Since $H_{t-1}(v)$ is $\mathcal F_{t-1}$-measurable, conditioning
again on $\mathcal F_{t-1}$ shows that $H_t(v)$ is a nonnegative
supermartingale. In particular, $\E [H_T(v)] \leq1$.
Markov's inequality gives
\[
    \Pr\left[H_T(v)>\frac{2n}{\gamma}\right]
    \leq\frac{\gamma}{2n}.
\]
Taking a union bound over the $n$ coordinates, with probability at
least $1-\gamma/2$, simultaneously for every $v$,
\begin{equation}
    \eta\sum_{t=1}^Tg_t(v)
    \leq\eta\sum_{t=1}^TS_t(v)
        +\eta T\delta+\eta^2T\nu+\log\frac{2n}{\gamma}.
    \label{eq:full-stochastic-mwu-error-tail}
\end{equation}

All weights are positive. The exponential update and $w_0(v)=1$
give
\[
    \eta\sum_{t=1}^TS_t(v)=\log w_T(v)\leq\log Z_T.
\]
On the intersection of the events in
\eqref{eq:full-stochastic-mwu-total-tail} and
\eqref{eq:full-stochastic-mwu-error-tail}, which has probability at
least $1-\gamma$, we therefore have simultaneously for every $v$,
\[
    \eta\sum_{t=1}^Tg_t(v)
    \leq\eta T(\alpha+2\delta)
        +\eta^2T(2\nu+R^2)+2\log\frac{2n}{\gamma}.
\]
Dividing by $\eta T$ and substituting $R=\rho+\delta$ yields
\[
    \frac1T\sum_{t=1}^Tg_t(v)
    \leq\alpha+2\delta
        +\eta\left(2\nu+(\rho+\delta)^2\right)
        +\frac{2\log(2n/\gamma)}{\eta T},
\]
as claimed. The proof establishes the bound simultaneously for all
coordinates, and hence also for every fixed coordinate.
\end{proof}

\subsection{Proof of \Cref{lma:excess_transport}}
\label{sec:excess_transport_proof}

In this section, we prove \Cref{lma:excess_transport}.
Our main tool is a coupling between random spanning trees of
$G$ and $\SC(G,V\setminus\{v\})$ that preserves all tree edges
not incident to $v$.

For a weighted graph $J$, write
$\tau(J)=\sum_R c_J(R)$ for its total spanning-tree weight,
where the sum ranges over all spanning trees of $J$.
We write $\mathrm{UST}(J)$ for the distribution assigning
probability $c_J(R)/\tau(J)$ to each spanning tree $R$.
We assume without loss of generality that $G$ does not
contain parallel edges.

We next introduce the definition of a product clique. These are simply the fill-in graphs that are added to the remaining vertices of a graph $G$ after a vertex is eliminated using Gaussian elimination. 

\begin{definition}[Product clique]
Given a nonempty set $V$ and a function
$a:V\rightarrow(0,\infty)$, define
$\operatorname{ProductClique}(V,a)$ to be the graph on
vertex set $V$ with capacity $a(u)a(w)$ between every
pair of distinct vertices $u,w\in V$.
\end{definition}

We collect some lemmas about Uniform Spanning Trees of a product clique. For the details on how Prüfer sequences relate to spanning trees of a vertex set $V$, we refer the reader to e.g. \cite{gross2018graph}.
\begin{lemma}[UST of a product clique]
\label{lma:product_clique_ust}
Let
\[
    P=\operatorname{ProductClique}(\{1,\ldots,k\},(a_i)_{i=1}^k),
    \qquad A=\sum_{i=1}^k a_i,
\]
where $k\geq1$ and every $a_i>0$.
Then the following statements hold:
\begin{enumerate}
    \item The total spanning-tree weight is
    \[
        \tau(P)=A^{k-2}\prod_{i=1}^k a_i.
    \]
    Consequently, every spanning tree $R$ of $P$ satisfies
    \[
        \Pr_{\mathcal{R}\sim\mathrm{UST}(P)}[\mathcal{R}=R]
        =\frac{\prod_{i=1}^k a_i^{\deg_R(i)-1}}{A^{k-2}}.
    \]

    \item For $k\geq2$, a sample from $\mathrm{UST}(P)$
    can be generated by decoding a Pr\"ufer word
    $I_1,\ldots,I_{k-2}$ whose entries are independent and
    satisfy $\Pr[I_t=i]=a_i/A$.

    \item For every $i\in\{1,\ldots,k\}$,
    \[
        \E_{\mathcal{R}\sim\mathrm{UST}(P)}
            [\deg_{\mathcal{R}}(i)]
        =1+(k-2)\frac{a_i}{A}.
    \]
\end{enumerate}
\end{lemma}

\begin{proof}
For $k=1$, the unique spanning tree is empty, and the claimed
formulas hold.

Suppose $k\geq2$. The Pr\"ufer encoding bijectively associates
each spanning tree $R$ with a word $I_1,\ldots,I_{k-2}$.
Since $\deg_R(i)$ is one plus the number of occurrences
of $i$ in this word,
\[
    c_P(R)
    =\prod_{i=1}^k a_i^{\deg_R(i)}
    =\left(\prod_{i=1}^k a_i\right)
      \prod_{t=1}^{k-2}a_{I_t}.
\]
Summing over all words gives
$\tau(P)=(\prod_i a_i)A^{k-2}$.
After normalization, the probability of a word is
$\prod_{t=1}^{k-2}(a_{I_t}/A)$, proving the sampling rule.
The expected-degree formula follows by counting occurrences
of each label.
\end{proof}

\begin{lemma}[UST elimination]
\label{lma:ust_elimination}
Let $G$ be a connected weighted graph with at least two
vertices, let $v\in V$, and let $T\sim\mathrm{UST}(G)$.
Then the output of \Cref{alg:ust-elimination} satisfies
\[
    \textsc{EliminateVertex}(G,T,v)
    \sim\mathrm{UST}(\SC(G,V\setminus\{v\})).
\]
\end{lemma}
Before we prove this lemma, we show how to use this coupling to prove the excess-transport identity.
\begin{proof}[Proof of \Cref{lma:excess_transport}]
Let $U=V\setminus\{v\}$ and $H=\SC(G,U)$. Sample
$T\sim\mathrm{UST}(G)$ and obtain $T'$ using
\Cref{alg:ust-elimination}. By \Cref{lma:ust_elimination},
$T'\sim\mathrm{UST}(H)$.

Condition on $F=T[U]$, with components $C_1,\ldots,C_k$,
where $k=\deg_T(v)$. Fix $u\in C_i$ and write
$a_i=\sum_{x\in C_i}c_{vx}$.
The unique edge joining $v$ to $C_i$ in $T$ has endpoint
$u$ with probability $c_{vu}/a_i$. In the output tree,
each incidence of the component tree at $i$ chooses its
endpoint according to the same distribution. Thus,
\[
    \E[\deg_{T'}(u)-\deg_T(u)\mid F]
    =
    \frac{c_{vu}}{a_i}
    \left(\E[\deg_{\mathcal{R}}(i)\mid F]-1\right).
\]
By \Cref{lma:product_clique_ust}, this equals
$(k-2)c_{vu}/d_v$, including $k=1$ when $\mathcal{R}$
is interpreted as the singleton tree.

Taking expectations and using \Cref{lma:foster}, we obtain
\begin{align*}
    q^G_U(u)-q^G(u)
    &=\ell^H(u)-\ell^G(u)\\
    &=\E[\deg_{T'}(u)-\deg_T(u)]\\
    &=\frac{c_{vu}}{d_v}\E[\deg_T(v)-2]\\
    &=\frac{c_{vu}}{d_v}\bigl(\ell^G(v)-2\bigr)
     =\frac{c_{vu}}{d_v}q^G(v),
\end{align*}
which is the desired identity.
\end{proof}

\begin{proof}[Proof of \Cref{lma:ust_elimination}]
Let $U=V\setminus\{v\}$ and $H=\SC(G,U)$. We will view $H$ as a multi-graph that keeps the edges of $G[U]$ as old edges, and has separate
fill edges $\{x,y\}$ of capacity $c_{vx}c_{vy}/d_v$. Merging parallel edges afterwards recovers \Cref{def:sc}. Note that in particular, we will thus view a uniform spanning tree of $H$ as a collection of edges. We will identify the edges added in Line 12 of \Cref{alg:ust-elimination} with the fill-edges of $H$.

Fix a uniform spanning tree $T$ of $G$, let $F=T[U]$, with components
$C_1,\ldots,C_k$, and put $a_i=\sum_{u\in C_i}c_{vu}$. Every extension of $F$ to a spanning tree of $G$ joins $v$
to exactly one vertex of each component. Consequently,
\[
    \Pr[T[U]=F]
    =\frac{c_G(F)\prod_{i=1}^k a_i}{\tau(G)}.
\]
In particular, every $a_i$ is positive and $\sum_i a_i=d_v$.

Let
$P=\operatorname{ProductClique}(\{1,\ldots,k\},(a_i)_{i=1}^k)$.
By \Cref{lma:product_clique_ust},
\[
    \tau(P)=d_v^{k-2}\prod_{i=1}^k a_i.
\]
For $k=1$, regard the algorithm's component tree
$\mathcal{R}$ as the singleton tree.

Fix a spanning tree $t'$ of $H$, and let $F$ be its set of edges that were already present in $G$. Denote the set of edges of $t'$ that are fill-edges by $Q$. Note that $Q$ may be empty. Contracting the
components of $F$ gives a unique component tree
$\mathcal{R}$. For each edge $e=\{i,j\}$ of this tree, let $x_e\in C_i$ and $y_e\in C_j$ be its endpoints in $Q$.
The sampling rules give
\begin{align*}
    \Pr[T'=t'\mid T[U] = F]
    &=
    \frac{c_P(\mathcal{R})}{\tau(P)}
    \prod_{e=\{i,j\}\in E(\mathcal{R})}
        \frac{c_{v x_e}}{a_i}\frac{c_{v y_e}}{a_j}\\
    &=
    \frac{\prod_{\{x,y\}\in Q}c_{vx}c_{vy}}
         {d_v^{k-2}\prod_i a_i}
     =\frac{d_v\,c_H(Q)}{\prod_i a_i}.
\end{align*}
This also covers $k=1$, with empty products interpreted as $1$.

Every spanning tree $t'$ of the labelled multigraph $H$
has a unique old-edge part $F$. Therefore,
\[
    \Pr[T'=t']
    = \Pr[T[U]=F] \cdot \Pr[T'=t'\mid F] = 
    \frac{c_G(F)\prod_i a_i}{\tau(G)} \cdot 
    \frac{d_v\,c_H(Q)}{\prod_i a_i}
    =
    \frac{d_v\,c_H(t')}{\tau(G)}.
\]
Summing over all spanning trees of $H$
yields $\tau(G)=d_v\tau(H)$, and hence
\[
    \Pr[T'=t']=\frac{c_H(t')}{\tau(H)}.
\]
\end{proof}

\begin{algorithm}[t]
\caption{\textsc{EliminateVertex}($G,T,v$)}
\label{alg:ust-elimination}
\begin{algorithmic}[1]
    \State $F\gets T[V\setminus\{v\}]$; $T'\gets F$.
    \State Let $C_1,\ldots,C_k$ be the connected components of $F$.
    \For{$i=1,\ldots,k$}
        \State $a_i\gets\sum_{u\in C_i}c_{vu}$.
    \EndFor
    \If{$k=1$}
        \State \Return $T'$.
    \EndIf
    \State $d_v\gets\sum_{i=1}^k a_i$.
    \State Sample $\mathcal{R}\sim\mathrm{UST}\bigl(
        \operatorname{ProductClique}
        (\{1,\ldots,k\},(a_i)_{i=1}^k)\bigr)$.
    \For{each edge $e=\{i,j\}$ of $\mathcal{R}$}
        \State Independently sample $x_e\in C_i$
            with $\Pr[x_e=u]=c_{vu}/a_i$.
        \State Independently sample $y_e\in C_j$
            with $\Pr[y_e=u]=c_{vu}/a_j$.
        \State Add to $T'$ a fill edge $\{x_e,y_e\}$. \label{alg:ust-eliminatino:fill_edges}
    \EndFor
    \State \Return $T'$.
\end{algorithmic}
\end{algorithm}
\end{document}